\documentclass[%
 reprint,
superscriptaddress,
 amsmath,amssymb,
 aps,
]{revtex4-2}

\usepackage[utf8]{inputenc}
\usepackage{graphicx}
\usepackage{algorithm}
\usepackage{algorithmic}
\usepackage{color}
\usepackage{physics}
\usepackage{braket}
\usepackage{comment}
\usepackage{mathrsfs}
\usepackage{enumerate}

\usepackage{mathtools}

\usepackage{tikz}
\usetikzlibrary{arrows.meta}

\usepackage[version=4]{mhchem}
\usepackage[breaklinks=true]{hyperref}
\usepackage{lipsum}

\newcommand{\mr}[1]{\mathrm{#1}}

\newcommand{\mcl}[1]{\mathcal{#1}}
\newcommand{\bbC}{\mathbb{C}}
\newcommand{\bbR}{\mathbb{R}}

\newcommand{\bbN}{\mathbb{N}}
\newcommand{\bbE}{\mathbb{E}}

\newcommand{\ii}{\mathrm{i}}

\newcommand{\wh}[1]{\widehat{#1}}
\newcommand{\calH}{\mathcal{H}}

\newcommand{\Otilde}[1]{\tilde{\mathcal{O}} \left( #1 \right)}
\date{\today}
\usepackage{amsthm}
\theoremstyle{definition}
\newtheorem{theorem}{Theorem}[]
\newtheorem{definition}[theorem]{Definition}
\newtheorem{proposition}[theorem]{Proposition}
\newtheorem{lemma}[theorem]{Lemma}
\newtheorem{corollary}[theorem]{Corollary}

\theoremstyle{remark}

\newtheorem*{theorem*}{Theorem}
\newtheorem*{lemma*}{Lemma}
\newtheorem*{corollary*}{Corollary}
\newtheorem*{proposition*}{Proposition}

\begin{document}
\title{Query-optimal quantum algorithm for dissipative linear ordinary differential equations}
\title{Optimal quantum dissipative linear ordinary differential equation solver}

\author{Yohji Chin}
\email{chin@qi.t.u-tokyo.ac.jp}
\affiliation{Department of Applied Physics, Graduate School of Engineering, The University of Tokyo, Hongo 7-3-1, Bunkyo, Tokyo 113-8656, Japan}

\author{Guo Naixu}
\affiliation{Centre for Quantum Technologies, National University of Singapore, 117543, Singapore}

\author{Shiro Tamiya}
\affiliation{Department of Applied Physics, Graduate School of Engineering, The University of Tokyo, Hongo 7-3-1, Bunkyo, Tokyo 113-8656, Japan}
\affiliation{Photon Science Center, Graduate School of Engineering, The University of Tokyo, Hongo 7-3-1, Bunkyo, Tokyo 113-8656, Japan}

\author{Kaoru Mizuta}
\affiliation{Center for Quantum Information and Quantum Biology, The University of Osaka, 1-2 Machikaneyama, Toyonaka, Osaka 560-0043, Japan}
\affiliation{Department of Applied Physics, Graduate School of Engineering, The University of Tokyo, Hongo 7-3-1, Bunkyo, Tokyo 113-8656, Japan}
\affiliation{RIKEN Center for Quantum Computing (RQC), Hirosawa 2-1, Wako, Saitama 351-0198, Japan}

\begin{abstract}
Simulating dissipative linear ordinary differential equations is an important application of quantum computing across classical and quantum dynamical systems.
Given block-encodings of a Hamiltonian and a factor of a positive-semidefinite dissipation operator, Hamiltonian evolution alone requires queries linear in time, while dissipation alone admits square-root-time fast-forwarding.
A central question is whether a quantum algorithm can achieve both scalings together without assuming the Hamiltonian and the dissipation operator commute.
We resolve this problem by constructing a transducer-based quantum algorithm that independently controls queries to the two block-encodings. 
Our algorithm uses a number of queries to each block-encoding that is optimal in evolution time and target precision, while completely decoupling the query count for each block-encoding.
Furthermore, by combining our transducer-based algorithm with iterative amplitude amplification, we also achieve optimal query complexities for preparing the time-evolved state.
These results accelerate quantum simulations of  dissipative dynamics and offer a strategy for optimizing quantum algorithms across noncommuting inputs with distinct structures.
\end{abstract}
\maketitle

\section{Introduction}\label{sec:intro}

Simulating a large dynamical system obeying a linear ordinary differential equation (ODE) is a fundamental task in science, and one of the most promising applications of quantum computers.
For instance, it includes Hamiltonian simulation, i.e., the simulation of the Schr\"odinger equation, in which quantum computation is believed to have super-polynomial speedup over classical computation in the worst case as long as BPP $\neq$ BQP.
Various quantum algorithms have been developed for Hamiltonian simulation in the past several decades, such as product formulas \cite{Lloyd1996-ko,childs2021-trotter}, linear combination of unitaries (LCU) \cite{Berry_2015}, and quantum singular-value transformations (QSVT) \cite{Low_2019,Gily_n_2019}.

More recently, the simulation of general dissipative linear ODEs has attracted considerable attention in quantum computing~\cite{Berry_2014,Berry_2017,Childs_2020_spectral,Krovi_2023,Fang_2023_time_marching,Berry_2024_Dyson,An_lchs_prep_2023,An_2025,An_2026-fast-forwarding,Shang_2024_Lindbladian,jin2025schrodingerization,Li_2025_dilation,low2025optimalquantumsimulationlinear,hu2026_amplitude_phase_sep}.
Such ODEs take the form
\begin{equation}
    \dv{t}\ket{\psi(t)}=-A\ket{\psi(t)},\quad
    \Re[A]=\frac{A+A^\dagger}{2} \geq 0,
\end{equation}
and arise in a wide range of classical and quantum systems.
Algorithms for such ODEs also serve as fundamental building blocks for solving partial differential equations
~\cite{Childs_2021_PDE,Jin_2024_PRL,Jin_2023,An_Trivisa_2023,Novikau_2025,Chen_2026_advection}
and certain classes of nonlinear differential equations
through Carleman linearization
~\cite{Liu_2021,Krovi_2023,Liu_2023_reaction,An_Trivisa_2023,Costa_2024,Li_2026_fast_forwarding}.
The central goal in the field of quantum linear ODE solvers is to minimize the computational cost of
preparing the normalized state proportional to
$e^{-At}\ket{\psi(0)}$ within an allowable error $\varepsilon \in (0,1)$.
Among the various approaches developed to date,
the linear combination of Hamiltonian simulation (LCHS)
approach~\cite{An_lchs_prep_2023,An_2025,Huang_2025_Fourier_LCHS,low2025optimalquantumsimulationlinear,Ni_2026_optimal_LCHS,Apel_2026_optimal_LCHS} has achieved an optimal query complexity for a generic matrix $A$.
Given a block-encoding $U_A$, which is a unitary matrix embedding the information of $A$, the number of queries $Q_A$ has the form of
\begin{equation} \label{eq:intro-lchs-query}
    Q_A \in \order{u_t \alpha_A t \log (1/\varepsilon)},
\end{equation}
where $u_t$ denotes the inverse norm ratio $\norm{\ket{\psi(0)}}/\norm{\ket{\psi(t)}}$ and $\alpha_A \in \bbR$ is the normalization factor of the block encoding.
It achieves the optimal query complexity also in terms of the unitary preparing the input state $\ket{\psi(0)}$.

Although LCHS has attained the optimality for a generic matrix $A$, this does not necessarily mean that it is the optimal choice.
Any matrix giving dissipative dynamics by $\Re [A] \geq 0$ can always be written as $A = C^\dagger C + \ii H$ with a Hermitian matrix $H$.
Let us consider the case where we have access to block-encodings $U_H$ and $U_C$, respectively embedding $H$ and $C$.
Such factorized access plays a central role in spectral gap amplification~\cite{Somma_2013_spectral_gap,Chowdhury_2017_gibbs} and has recently attracted renewed interest in the context of sum-of-squares spectral amplification~\cite{Low_2025_spectral_amplification,King_2025_SoSSA,Dutkiewicz_2026_spectral}.
The block-encoding $U_A$ can be reproduced by $\order{1}$ queries to $U_H$ and $U_C$ with the factor $\alpha_A \in \Theta (\alpha_H + (\alpha_C)^2)$.
From Eq. (\ref{eq:intro-lchs-query}), the query complexities $Q_H$, $Q_C$ respectively for $U_H$ and $U_C$ result in
\begin{equation} \label{eq:intro-old-query}
    Q_H, Q_C \in \order{u_t \qty[\alpha_H +(\alpha_C)^2]\,t \log (1/\varepsilon)}.
\end{equation}
However, this seems not to offer an optimal cost.
For $C=0$, corresponding to Hamiltonian simulation, quantum singular value transformation (QSVT) achieves the optimal additive query complexity in the form of $Q_H \in \order{\alpha_Ht+\log(1/\varepsilon)}$~\cite{Low_2019,Gily_n_2019}.
On the other hand, the case with $H=0$ is known as imaginary time evolution or Gibbs sampling.
QSVT can achieve the query complexity $Q_C \in \mcl{O}(u_t\alpha_C \sqrt{t\log (1/\varepsilon)})$, which is known as fast-forwarding~\cite{Chowdhury_2017_gibbs,Gily_n_2019,gao2026freereflectionQSP}.
The query complexity by Eq.~\eqref{eq:intro-old-query} does not reduce to these scalings in the two limiting cases.
In particular, the bound obscures the square-root dependence on $t$ by fast-forwarding, and seems to excessively demand queries to the dissipative factor $C$.
A natural question toward the optimal cost is whether we can achieve the query complexity like
\begin{equation} \label{eq:intro-not-separate-opt-query}
    Q_H, Q_C \in \order{u_t [\alpha_H t + \alpha_C \sqrt{t \log (1/\varepsilon)} + \log (1/\varepsilon)]},
\end{equation}
which is raised as an open problem in Low-Somma 2025~\cite{low2025optimalquantumsimulationlinear}.
Namely, it is of central interest to establish the fastest algorithm which can simultaneously achieve the optimality in the Hamiltonian $H$ and that in the dissipative factor $C$ reflecting fast-forwarding.

In this paper, we establish an optimal quantum algorithm for simulating a dissipative linear ODE, which resolves the above open problem and further improves the query complexity beyond it.
Our strategy is based on a transducer, an operator which can apply a preferable unitary operator with the help of a catalyst~\cite{Belovs_2024}, which has succeeded in the simulation of time-dependent or dissipative dynamics for example~\cite{chen2026timedependenthamiltoniansimulationoptimal,chen2026gateefficientimplementationqueryoptimaltimedependent,wang2026queryoptimalquantumsimulationlindblad}.
The key to our transducer construction is balancing the weights of the sectors for the Hamiltonian $H$ and those for the dissipative factor $C$.
We also construct a catalyst with redistributed weights to separately query them.
Furthermore, we exploit incremental error compensations and amplitude amplifications to reduce the total query complexity by avoiding an overall factor $u_t$.  
As a result, our algorithm achieves the query complexities in the form of
\begin{eqnarray}
    Q_H &\in& \order{u_t\alpha_H t + \log (1/\varepsilon)}, \\
    Q_C &\in& \order{u_t\alpha_C\sqrt{t} +  \alpha_C \sqrt{t \log (1/\varepsilon)} + \log (1/\varepsilon) }
\end{eqnarray}
for preparing the time-evolved state.
It simultaneously recovers the optimal additive query complexity of Hamiltonian simulation and the square-root time dependence due to fast-forwarding, decoupling the contributions from the Hamiltonian $H$ and the dissipative factor $C$.
The dependence on $u_t$ is also decoupled from the error factor $\log(1/\varepsilon)$.
We also prove the lower bounds on the query complexities, indicating that our algorithm is optimal in terms of the oracle access to the matrices $H$, $C$, and the state preparation unitary, which is queried $\mcl{O}(u_t)$ times.

Our results will contribute directly to accelerating the simulation of various problems obeying linear ODEs, decoupling the contributions and minimizing the queries particularly for the dissipative factor owing to fast-forwarding.
In addition, they also indicate that we can retain the individual optimality even when multiple components appear in a noncommutative way.
They will shed light on improving various quantum query algorithms.

The rest of this paper is organized as follows.
In Section~\ref{sec:preliminaries}, we introduce notations and describe the setup of the problem.
We also briefly summarize our results.
We discuss the detailed derivation of our results in Section \ref{sec:transducer-construction-for-linear-ode}, constructing a transducer specific to the dissipative linear ODE.
We complete the algorithm and show its optimal cost in Sections \ref{sec:block-query-complexity} and \ref{sec:state_preparation}.
We conclude this paper and discuss some future directions in Section~\ref{sec:conclusion}.

\section{Preliminaries and our results} \label{sec:preliminaries}
\subsection{Notation and setup}

In this section, we introduce notations and describe the setup as follows.

\subsubsection{Notation}
A qubit is a system with the Hilbert space $\bbC^2$, whose computational basis is $\{\ket{0}, \ket{1}\}$, and we let $\ket{+} \coloneq (\ket{0} + \ket{1})/\sqrt{2}$.
The Hilbert space of $k$ qubits is $(\bbC^2)^{\otimes k}$, which we identify with $\bbC^{2^k}$, and we let $\ket{0^k} \coloneq \ket{0}^{\otimes k}$ for an integer $k \geq 0$.
We denote a vector of a finite-dimensional Hilbert space by a ket such as $\ket{x}$, which is not normalized in general, and we let $\norm{\ket{x}} \coloneq \sqrt{\langle x|x\rangle}$.
For a linear operator $X$ between such spaces, we let $\norm{X} \coloneq \sup_{\ket{x} \neq 0} \norm{X\ket{x}}/\norm{\ket{x}}$ be the operator norm.
For a linear operator $X$ on a Hilbert space, the inequality $X \geq 0$ means that $X$ is Hermitian and positive semidefinite.
The symbol $I$ denotes the identity operator, and $I_k$ denotes the identity operator on $\bbC^k$.
For Hilbert spaces $\mcl{K}_1$ and $\mcl{K}_2$, the direct sum is $\mcl{K}_1 \oplus \mcl{K}_2$, and $\ket{x_1} \oplus \ket{x_2}$ denotes the vector with the components $\ket{x_1} \in \mcl{K}_1$ and $\ket{x_2} \in \mcl{K}_2$.
We represent operators on a direct sum by block matrices with respect to its summands, and the block of an operator from one summand to another is the corresponding entry of the block matrix.
The symbol $0$ in $\ket{x} \oplus 0$ denotes the zero vector.
For $j \geq k$ or $j <0$, we denote the state $\ket{j \bmod{k}} \in \mathbb{C}^k$ simply as $\ket{j}$.

\subsubsection{Setups}

We consider an $n$-qubit system, and the Hilbert space is $\mcl{H} \coloneq (\bbC^2)^{\otimes n}$.
We aim to solve a dissipative linear ODE,
\begin{equation} \label{eq:linear-ode}
    \dv{t} \ket{\psi(t)} = - A \ket{\psi(t)},
\end{equation}
for a given matrix $A$ on the Hilbert space $\calH$ and a given normalized input state $\ket{\psi(0)} \in \calH$.
We call $A$ dissipative when the real part $\mathrm{Re}[A]=(A+A^\dagger)/2$ of $A$ is positive semidefinite, namely, $A+A^\dagger \geq 0$.
Such a matrix can always be written in the form of
\begin{equation}
    A = C^\dagger C + \ii H, \quad H=H^\dagger,
\end{equation}
where $H$ and $C$ are operators on the Hilbert space $\calH$.
The case with $C=0$ reduces to Hamiltonian simulation, where $H$ is identified as a Hamiltonian.
For an evolution time $t \geq 0$ and an allowable error $\varepsilon \in (0,1)$, quantum algorithms to solve linear ODEs aim to prepare a normalized state $\ket{\psi'}$ such that it can approximate the solution $\ket{\psi(t)}= e^{-At} \ket{\psi(0)}$ by
\begin{equation}\label{eq:state_prep}
    \norm{\ket{\psi'} - \frac{\ket{\psi(t)}}{\norm{\ket{\psi(t)}}}} \leq \frac{\varepsilon}{\norm{\ket{\psi(t)}}}.
\end{equation}
We define the inverse norm ratio $u_t$ by
\begin{equation}
    u_t = \frac{\norm{\ket{\psi(0)}}}{\norm{\ket{\psi(t)}}}.
\end{equation}
The central goal is to achieve the minimal computational cost in all the parameters such as $t$, $1/\varepsilon$, and $u_t$.

We next specify the access model.
We define an $(\alpha_A, a)$-block-encoding of a matrix $A$ by a unitary matrix $U_A$ on the Hilbert space $(\bbC^2)^{\otimes a} \otimes \calH$ together with a known isometry $P_A: \calH \to (\bbC^2)^{\otimes a} \otimes \calH$ satisfying
\begin{equation}\label{eq:block_encoding_A}
    P_A^\dagger U_A P_A = \frac{A}{\alpha_A}, \quad \alpha_A \geq \norm{A}.
\end{equation}
The embedding map $P_A$ is often fixed to $P_A = \ket{0^a} \otimes I$ by including some unitary transformation in $U_A$.
Block-encoding embeds information of a matrix in its block diagonal components, and can be constructed efficiently for several classes such as a linear combination of unitaries (LCU) and a sparse matrix \cite{Low_2019,Gily_n_2019}.
Similarly, we consider the block-encodings of the matrices, $H$, $C$, and $D=C^\dagger C$, satisfying
\begin{equation}\label{eq:block_encoding_H_C}
\begin{split}
    P_H^\dagger U_H P_H &= \frac{H}{\alpha_H}, \quad \alpha_H \geq \norm{H}, \\
    P_C^\dagger U_C P_C &= \frac{C}{\alpha_C}, \quad \alpha_C \geq \norm{C}, \\
    P_D^\dagger U_D P_D &= \frac{C^\dagger C}{\alpha_D}, \quad \alpha_D \geq \norm{C}^2,
\end{split}
\end{equation}
with some embedding maps $P_H$, $P_C$, and $P_D$, which are isometries from $\calH$ to $(\bbC^2)^{\otimes a} \otimes \calH$.
Throughout this paper, we assume access to the block-encodings $U_H$ and $U_C$, their inverses, and their controlled versions.
We count queries to $U_H$ and $U_C$ separately.
We also count the number of queries to the initial-state-preparation unitary $U_\psi$ such that $\ket{\psi(0)}=U_\psi\ket{0^n}$. 

\subsection{Transducer-based quantum algorithm}

Here, we introduce the transducer~\cite{Belovs_2024}, which will play a central role in our algorithm.
Let us consider Hilbert spaces $\mcl{H}_\mr{pub}$ and $\mcl{H}_\mr{priv}$, which are respectively called the public and private spaces.
A transducer $S$ for a target unitary $V$ on the public space $\mcl{H}_\mr{pub}$, which we call the public map of $S$, is defined by a unitary matrix on $\mcl{H}_\mr{pub} \oplus \mcl{H}_\mr{priv}$ such that, for some linear opeartor $\Gamma$,
\begin{equation}\label{eq:transducer_def}
    S(\ket{\psi} \oplus \Gamma \ket{\psi}) = V \ket{\psi} \oplus \Gamma \ket{\psi}, \quad \text{for all } \ket{\psi} \in \mcl{H}_\mr{pub},
\end{equation}
can be satisfied. 
The linear operator $\Gamma: \mcl{H}_\mr{pub} \to \mcl{H}_\mr{priv}$ and the state $\Gamma\ket{\psi}$ are respectively called a catalyst map and a catalyst.

We discuss the outline of the transducer-based quantum algorithm, while a part of the technical details will be discussed in Sections~\ref{sec:transducer-construction-for-linear-ode}-\ref{sec:block-query-complexity} for this paper to be self-contained (See also Appendix \ref{appex:review-transducer} for the detailed review).
Consider the problem of applying a target unitary $V$ to an input state $\ket{\psi}$.
For instance, Hamiltonian simulation aims at a sufficiently good approximation of the time-evolution operator $e^{-\ii Ht}$ as $V$.
The transducer-based approach gives a solution to this problem in the following way:
First, we construct the transducer $S$ satisfying Eq. (\ref{eq:transducer_def}) depending on the problem.
We use the block-encodings here.
In the algorithm, we use multiple queries to $S$ so that the target unitary $V$ can be applied without the catalyst $\Gamma \ket{\psi}$.
Indeed, one can construct a unitary $V_q[S]$, using $q$ queries to the transducer $S$, such that
\begin{equation}\label{eq:imple_wo_catalyst_review}
    V_q[S] (\ket{\psi} \oplus 0) = (V\ket{\psi} \oplus 0) + \order{\frac{\norm{\Gamma}}{\sqrt{q}}}.
\end{equation}
This implies the query complexity $q \in \Theta(\norm{\Gamma}^2/\varepsilon^2)$ in $S$ (and also in the block-encoding) to ensure the accuracy $\varepsilon$, but it is polynomially large in $1/\varepsilon$.
To resolve this problem, we can exploit LCU, given by
\begin{equation}
    V_Q^\mr{LCU}[S] = \sum_{q=0}^Q \lambda_q V_q[S], \quad \text{s.t.} \quad \sum_{q=0}^Q \lambda_q = 1.
\end{equation}
If one can find the coefficient set $\{\lambda_q\}$ such that $\norm{\lambda}_1 = \sum_{q=0}^Q |\lambda_q| \in \order{1}$ can be satisfied and the error term in Eq. (\ref{eq:imple_wo_catalyst_review}) can have exponentially faster decay, we can improve the scaling of the query complexity exponentially in $1/\varepsilon$ with the amplitude amplification \cite{Brassard_2002}.
This completes the algorithm, while whether and how we can construct such an LCU depends on the problem.

The transducer-based approach has successfully improved the computational costs of various algorithms in the past few years \cite{Jeffery_2026_ground_state,chen2026timedependenthamiltoniansimulationoptimal,chen2026gateefficientimplementationqueryoptimaltimedependent,wang2026queryoptimalquantumsimulationlindblad,Chen_2026_lindbladian,Berry_2026_root_sparsity,low2026multivariatequantumsignalprocessing,an2026transducerbasedlinearcombinationunitaries}.
Even in the context of linear ODE solvers, it achieved the optimal additive query complexity for simulating time-dependent Hamiltonian dynamics \cite{chen2026timedependenthamiltoniansimulationoptimal,chen2026gateefficientimplementationqueryoptimaltimedependent} and later for Lindbladian dynamics \cite{wang2026queryoptimalquantumsimulationlindblad,Chen_2026_lindbladian}.
It also brought a quadratic improvement for simulating dynamics under sparse matrices in terms of the sparsity \cite{Berry_2026_root_sparsity}.
The transducer-based LCU \cite{an2026transducerbasedlinearcombinationunitaries} and multivariate quantum signal processing \cite{low2026multivariatequantumsignalprocessing} enable us to achieve the optimized cost reflecting the weight of oracles when the matrix $A$ is queried by multiple oracles.

\subsection{Summary of our results}

We hereby summarize our results and contributions.
We develop a transducer-based quantum algorithm that simulates the dissipative linear ODE.
It yields the optimal cost given by the following theorem.

\begin{theorem}[Main result, informal]

Consider a dissipative linear ODE, Eq. (\ref{eq:linear-ode}), with the generator $A=C^\dagger C+iH$.
We have access to the block-encodings $U_H$ and $U_C$ satisfying Eq. (\ref{eq:block_encoding_H_C}).
There exists a quantum algorithm that prepares the solution at time $t$ within an error $\varepsilon$, whose query complexities in $U_H$ and $U_C$, respectively denoted by $Q_H$ and $Q_C$, can be
\begin{equation}\label{eq:query_result_summary}
\begin{split}
    Q_H &\in \order{u_t\alpha_H t + \frac{L_\varepsilon}{\log (e+\frac{L_\varepsilon}{\alpha_Ht} )}}, \\
    Q_C &\in \order{u_t\alpha_C\sqrt{t} +  \alpha_C \sqrt{tL_\varepsilon} + \frac{L_\varepsilon}{\log (e+\frac{L_\varepsilon}{(\alpha_C)^2t})} }, 
\end{split}
\end{equation}
with $L_\varepsilon=\log (1/\varepsilon)$ and $u_t=\norm{\ket{\psi(0)}}/\norm{\ket{\psi(t)}}$.
In addition, the query complexity in the initial-state-preparation unitary $U_\psi$ amounts to
\begin{equation}
    Q_\psi \in \order{u_t}.
\end{equation}
This also achieves the lower bound and thus there is a query-optimal state preparation algorithm for the solution state of a linear ODE  with respect to the oracles $U_H$, $U_C$ and $U_\psi$.
\end{theorem}

We summarize the above result in comparison with prior works in Table~\ref{tab:comparison}, which will be discussed in detail in Section \ref{subsec:comparison}.
Our query complexities $Q_H$ and $Q_C$ respectively reproduce the optimal scaling of Hamiltonian simulation and achieve the square-root time scaling owing to the fast-forwarding of the dissipative dynamics.
In addition, the contributions from the Hamiltonian and the dissipative factor are decoupled, and the inverse norm ratio $u_t$ is no longer an overall factor.
In this sense, our result is stronger than the expectation Eq. (\ref{eq:intro-not-separate-opt-query}). 
The query complexity $Q_H$ does not grow with the scale of the dissipation $\alpha_C$ while $Q_C$ is also independent of the Hamiltonian $H$.
We also prove that our query complexities are the minimal ones respectively for the block-encodings $U_H$ and $U_C$.

Our central contribution is the construction of a transducer that can balance the weights of the Hamiltonian $H$ and the dissipative factor $C$.
We first construct a transducer that mixes the dissipative factors from multiple environments into the Hamiltonian part.
Not only does it reproduce the dissipative dynamics, but it can also suppress the norm of the catalyst, which determines the cost of the transducer-based approach, by optimizing the weight in the mixing.
This enables us to obtain fast forwarding in the dissipative part while keeping the optimality in the Hamiltonian part.
The other contribution is decoupling the costs of the Hamiltonian and dissipative parts.
We construct a catalyst such that its weights for the two parts are balanced depending on their query complexities.
We find a linear combination of the algorithm that can make the error exponentially small even when the transducer and the catalyst have such balanced weights.
This leads to the separate query complexities like Eq. (\ref{eq:query_result_summary}), achieving simultaneous optimality.
Furthermore, by combining our transducer-based algorithm with iterative approximation error compensation and amplitude amplification, we also achieve the optimal query complexities with respect to $U_H, U_C$ and $U_\psi$ for the solution state preparation.   
The incremental error compensation at each step allows us to defer the implementation of the demanding high-accuracy parts of  the transducer-based algorithm, which leads to reducing the entire query complexities.

Our results elucidate how fast quantum computers can solve linear ODEs, and will contribute to various problems around it.
We also expect that our approach using the transducer will be a key to optimizing the costs of quantum query algorithms by exploiting structures such as fast-forwarding.

\section{Transducer for dissipative linear ODE} \label{sec:transducer-construction-for-linear-ode}

In this section, we describe an explicit construction of a transducer for a dissipative linear ODE. 
Let $m$ be a positive integer and $\tau = t / m$ with $t > 0$. 
To realize the time evolution $e^{-A t}$, we divide the whole evolution $e^{-At}$ into $m$ steps of the short time evolution $e^{-A\tau}$.
We first construct the Cayley transformation for approximately reproducing the evolution $e^{-A\tau}$ by a unitary operator.
We next construct the single-step Cayley transducer whose public map can reproduce the single-step evolution $e^{-A\tau}$ on the system space in Section \ref{sec:single-transducer}. 
In Section~\ref{sec:multi-step-cayley-transducer}, we compose the single-step Cayley transducer into an $m$-step Cayley transducer that realizes the $m$-step evolution $e^{-At}=(e^{-A\tau})^m$. 
For each step of this composition, we introduce a new environment space so that the desired operation is performed on the system space. 
Finally, in Section~\ref{sec:multi-step-cayley-separate}, we construct the Cayley transducer that can separately adjust the query numbers of the block-encodings $U_H$ and $U_C$ by attributing different sizes to the two spaces on which $U_H$ and $U_C$ act.

We begin by discussing the Cayley transformation to approximate the evolution $e^{-A\tau}$.
The Cayley transformation of $\frac{\tau}{2}A$ is defined by an operator
\begin{equation}
V_{\frac{\tau}{2}A} = \left( I - \frac{\tau}{2} A\right)\left(I + \frac{\tau}{2}A\right)^{-1}.
\end{equation}
As we can see from the Taylor series $(1-x/2)(1+x/2)^{-1} = e^{-x} + \order{x^3}$ as $x \to 0$, the operator $V_{\frac{\tau}{2}A}$ can approximate the evolution $e^{-A\tau}$ for small time $\tau$.
Indeed, we can derive the approximation error bounded by
\begin{equation}\label{eq:Cayley_error}
    \|e^{-A\tau} - V_{\frac{\tau}{2}A}\| \le \frac{\|A\|^3\tau^3}{12},
\end{equation}
which immediately follows from Taylor's theorem (See Appendix \ref{appex:explicit-transducer}).
However, the Cayley transformation $V_{\frac\tau{2}A}$ is not necessarily unitary; this means that it cannot directly be realized as a public map $V$ in Eq. (\ref{eq:transducer_def}) by a transducer. 
To circumvent this issue, we show that it can be realized by restricting a suitable unitary operator on an enlarged Hilbert space.
More specifically, let us consider the space $\calH_S \oplus \calH_E$ with $\calH_S = \calH$ and $\calH_E = \calH$, where we write the subscripts ``$S$" and ``$E$" to refer to the system space and the environment space, respectively.
We construct a Hermitian operator $J_\tau$ and its Cayley transformation on this space, which can reproduce $V_{\frac{\tau}2A}$ under the restriction to the subspace $\calH_S$, as follows.

\begin{lemma}[Cayley transformation of $A$ on the system] \label{lem:cayley-transformation-on-system}
Let $J_{\tau}: \mathcal{H}_S \oplus \mathcal{H}_E \to \mathcal{H}_S \oplus \mathcal{H}_E$ be a Hermitian operator defined by
\begin{equation}\label{eq:J_tau}
    J_{\tau} = \begin{pmatrix}
        \frac{\tau}{2} H & \sqrt{\frac{\tau}{2}} C^\dagger \\ \sqrt{\frac{\tau}{2}} C & 0
    \end{pmatrix}
\end{equation}
for a matrix $A = C^\dagger C+iH$.
The Cayley transformation $V_{\frac{\tau}2A}$ is realized by restricting to $\mathcal{H}_S$ the Cayley transformation of $\ii J_\tau$, defined by
\begin{equation}
    V_{\ii J_\tau} = \left(I-\ii J_{\tau}\right)\left(I +\ii J_{\tau}\right)^{-1}.
\end{equation}
\end{lemma}
\begin{proof}
Since $I + \ii\tau H$ is invertible for a Hermitian matrix $H$, we can apply a direct calculation with the Schur complement, which shows
\begin{equation}
\begin{split}
    (I + \ii J_{\tau})^{-1} 
    &= \begin{pmatrix}
        I + \ii\frac{\tau}{2}H & \ii \sqrt{\frac{\tau}{2}} C^\dagger \\
        \ii\sqrt{\frac{\tau}{2}} C & I
    \end{pmatrix}^{-1} \\
    &= \begin{pmatrix}
        (I + \ii\frac{\tau}{2} H + \frac{\tau}{2} C^\dagger C)^{-1} & * \\
        -\ii\sqrt{\frac{\tau}{2}}C (I + \ii \frac\tau{2} H + \frac{\tau}2 C^\dagger C)^{-1} & *
    \end{pmatrix} \\
    &= \begin{pmatrix}
        (I + \frac{\tau}{2}A)^{-1} & * \\
        -\ii\sqrt{\frac{\tau}{2}} C (I + \frac{\tau}{2}A)^{-1} & *
    \end{pmatrix}.
\end{split}
\end{equation}
Let $[\cdot]_{SS}$ denote the restriction of an operator on $\calH_S \oplus \calH_E$ to the system space $\calH_S$, i.e., the upper-left block of it.
The restriction of the Cayley transformation $V_{\ii J_\tau}$ is equal to
\begin{equation}
\begin{split}
    &[(I - \ii J_{\tau})(I + \ii J_{\tau})^{-1}]_{SS} \\
    &= \left[\begin{pmatrix}
        I - \ii\frac{\tau}{2}H & -\ii \sqrt{\frac{\tau}{2}} C^\dagger \\
        -\ii\sqrt{\frac{\tau}{2}} C & I
    \end{pmatrix} \begin{pmatrix}
        I + \ii\frac{\tau}{2}H & \ii \sqrt{\frac{\tau}{2}} C^\dagger \\
        \ii\sqrt{\frac{\tau}{2}} C & I
    \end{pmatrix}^{-1}\right]_{SS} \\
    &= \qty(I - \ii\frac{\tau}{2} H) \left(I + \frac{\tau}{2}A\right)^{-1} - \frac{\tau}{2} C^\dagger C \left(I + \frac{\tau}{2}A\right)^{-1} \\
    &= \left(I - \frac{\tau}{2}A\right) \left(I + \frac{\tau}{2}A\right)^{-1},
\end{split}
\end{equation}
which completes the proof.
\end{proof}

The operator $J_{\tau}$ can be seen as the dynamics that act jointly on the system $\mathcal{H}_S$ and on the environment $\mathcal{H}_E$ into which the system dissipates.
In the following sections, we construct a transducer so that the unitary Cayley transformation $V_{\ii J_\tau}$ can be realized as a public map.

\subsection{Single-step Cayley transducer} \label{sec:single-transducer}
We explicitly construct a transducer $S$ for the Cayley transformation $V_{\ii J_\tau} = (I- \ii J_{\tau})(I+\ii J_\tau)^{-1}$, which we call the single-step Cayley transducer.
It approximately reproduces the single-step evolution by restricting to the system space $\calH_S$ as discussed in the last section.
We construct the transducer as follows.

\begin{lemma}[Single-step Cayley transducer $S$] \label{lem:single-step-transducer}
We define the public and private spaces respectively by
\begin{equation}
    \calH_\mr{pub} = \calH_S \oplus \calH_E, \quad \calH_\mr{priv} = \calH_H \oplus \calH_C,
\end{equation}
where $\calH_H = \bbC^2 \otimes (\bbC^{2^a} \otimes \cal H)$ and $\calH_C = \bbC^2 \otimes (\bbC^{2^a} \otimes \cal H)$ denote the Hilbert spaces for the block-encodings $U_H$ and $U_C$ equipped with one additional ancilla qubit.
We construct operators $S:\calH_\mr{pub} \oplus \calH_\mr{priv} \to \calH_\mr{pub} \oplus \calH_\mr{priv}$ and $\Gamma:\calH_\mr{pub} \to \calH_\mr{priv}$ by
\begin{equation}\label{eq:single_step_S_Gamma}
    S = R(I_\text{pub} \oplus O), \quad \Gamma = (I+\ii O)F(I+\ii J_\tau)^{-1},
\end{equation}
where $I_\text{pub}$ is the identity operator on $\mathcal{H}_\text{pub}$ and the operators $O$, $F$, and $R$ are defined as follows.
The oracle $O$, which is defined as 
\begin{equation} \label{eq:oracle-decomposition}
\begin{split}
    O &= O_H \oplus O_C, \\
    O_H &= \begin{pmatrix}
        & U_H^\dagger \\ U_H &
    \end{pmatrix}, \quad O_C = \begin{pmatrix}
        & U_C^\dagger \\ U_C &
    \end{pmatrix},
\end{split}
\end{equation}
acts on the private space $\mathcal{H}_\text{priv}$.
The operator $F$ and unitary operator $R$ are defined by
\begin{equation}\label{eq:F_and_R}
\begin{aligned}
    F &= \begin{pmatrix}
        \sqrt{\frac{\tau}{2}\alpha_H} \ket{+} \otimes P_H & 0 \\
        \sqrt{\frac{\tau}{2r_c}}\alpha_C \ket{0} \otimes P_C & \sqrt{r_c} \ket{1} \otimes P_C
    \end{pmatrix}, \\
    R &= \begin{pmatrix}
        2\tilde{F} - I & -2\ii \tilde{F}F^\dagger \\
        2F\tilde{F} & \ii I - 2\ii F\tilde{F}F^\dagger
    \end{pmatrix}, \quad \tilde{F} = (I + F^\dagger F)^{-1},
\end{aligned}
\end{equation}
where $P_H$ and $P_C$ are the embedding maps of the block-encodings in Eq. (\ref{eq:block_encoding_H_C}) and $r_c > 0$ is a free parameter.
The operator $S$ is a transducer whose public map is the Cayley transformation $V_{\ii J_\tau} = (I -\ii J_{\tau})(I +\ii J_{\tau})^{-1}$ as
\begin{equation}\label{eq:single_step_transducer}
    S (\ket{u} \oplus \Gamma \ket{u}) = V_{\ii J_\tau} \ket{u} \oplus \Gamma \ket{u}
\end{equation}
for any state $\ket{u} \in \calH_\mr{pub}$.
\end{lemma}
\begin{proof}
While the above construction for the Cayley transformation is known as a Cayley transducer \cite{chen2026timedependenthamiltoniansimulationoptimal}, we prove the relation Eq. (\ref{eq:single_step_transducer}) particularly for our case so that this paper can be self-contained.
Let us denote $F^\dagger OF$ as a block matrix on $\calH_S \oplus \calH_E$ by
\begin{equation}
    F^\dagger O F = \begin{pmatrix}
        [F^\dagger O F]_{SS} & [F^\dagger O F]_{SE} \\
        [F^\dagger O F]_{ES} & [F^\dagger O F]_{EE}
    \end{pmatrix}.
\end{equation}
Substituting $O$ and $F$, we can check the relations,
\begin{equation}
\begin{split}
&[F^\dagger O F]_{SS} \\
&\quad = \frac{\alpha_H \tau}{2}  P_H^\dagger \bra{+}O_H\ket{+} P_H 
 + \frac{\alpha_C^2 \tau}{2r_c}   P_C^\dagger \bra{0} O_C \ket{0} P_C\\
 &\quad = \frac{\tau}2 H, \\
&[F^\dagger O F]_{SE} = \sqrt{\frac{\alpha_C^2\tau}{2}} P_C^\dagger \bra{0} O_C \ket{1} P_C= \sqrt{\frac{\tau}2} C^\dagger, \\
&[F^\dagger O F]_{ES} = ([F^\dagger O F]_{SE})^\dagger = \sqrt{\frac{\tau}2} C, \\
&[F^\dagger O F]_{EE} = r_c P_C^\dagger \bra{1} O_C \ket{1} P_C = 0,
\end{split}
\end{equation}
where we use the identities $\bra{+}O_H\ket{+} = (U_H + U_H^\dagger)/2$, $\bra{0} O_C \ket{1} = U_C^\dagger$, $\bra{1}O_C\ket{0} = U_C$ and $\bra{0}O_C\ket{0} = \bra{1}O_C\ket{1} = 0$.
Based on the definition of $J_\tau$ by Eq. (\ref{eq:J_tau}), these relations imply
\begin{equation}
    F^\dagger O F = J_\tau.
\end{equation}
We next substitute $O$ and $R$ into the left-hand side of Eq. (\ref{eq:single_step_transducer}), which results in
\begin{equation}
\begin{aligned}
    & R(I_\text{pub} \oplus O) \begin{pmatrix}
        \ket{u} \\ \Gamma \ket{u}
    \end{pmatrix} \\
    &= R \begin{pmatrix}
        I & 0 \\ 0 & O (I + \ii O) F (I + \ii J_\tau)^{-1} 
    \end{pmatrix} \begin{pmatrix}
        \ket{u} \\ \ket{u}
    \end{pmatrix} \\
    &= \begin{pmatrix}
        [2\tilde{F} - I -2\ii \tilde{F}F^\dagger (O + \ii I) F (I + \ii J_\tau)^{-1}]\ket{u} \\
        [2F\tilde{F} + \ii (I - 2 F\tilde{F}F^\dagger) (O + \ii I) F (I + \ii J_\tau)^{-1}]\ket{u}
    \end{pmatrix}.
\end{aligned}
\end{equation}
In the second line, we use the relation $O^2 = I$, which can be easily confirmed by its definition, Eq. (\ref{eq:oracle-decomposition}). 
Using the relation $F^\dagger OF = J_\tau$ and inserting $I = (I + \ii J_\tau) (I + \ii J_\tau)^{-1}$, we have
\begin{equation}
\begin{aligned}
    &2\tilde{F} - I - 2\ii \tilde{F}F^\dagger (O + \ii I) F (I + \ii J_\tau)^{-1} \\
    &= [(2\tilde{F} - I)(I + \ii J_\tau)  - 2\ii \tilde{F}(J_\tau + \ii F^\dagger F)](I + \ii J_\tau)^{-1} \\
    &= (2\tilde{F}(I + F^\dagger F) - I - \ii J_\tau) (I + \ii J_\tau)^{-1} \\
    &= (I - \ii J_\tau) (I + \ii J_\tau)^{-1} = V_{\ii J_\tau},
\end{aligned}
\end{equation}
giving the public map $V=V_{\ii J_\tau}$.
With a similar calculation, we can confirm that the lower component gives the catalyst map $\Gamma$ as
\begin{equation}
\begin{aligned}
    2F\tilde{F} + \ii (I - 2 F\tilde{F}F^\dagger) (O + \ii I) F (I + \ii J_\tau)^{-1} 
    &=  \Gamma.
\end{aligned}
\end{equation}
This proves the relation, Eq. (\ref{eq:single_step_transducer}).
\end{proof}

The above construction is based on the so-called Cayley transducer \cite{chen2026timedependenthamiltoniansimulationoptimal}: once one can find an operator $F$ and an oracle access $O$ such that $F^\dagger O F = J$ is satisfied, we can systematically construct a transducer and a catalyst map for the Cayley transformation of $J$ by Eq. (\ref{eq:single_step_S_Gamma}).
Our contribution lies in the explicit construction of the operators $F$ and $O$ for the dissipative linear ODE by Eqs. (\ref{eq:F_and_R}) and (\ref{eq:oracle-decomposition}).
The oracle access $O$ combines the block-encodings $U_H$ and $U_C$ with a constant number of queries to them. 
In particular, the operator $F$ has the free parameter $r_c>0$, and it can control the norm of the catalyst map $\Gamma$.
This will be a key ingredient to lower the query complexity by optimizing the free parameter $r_c$.

Before finishing this section, we discuss how the norm of the catalyst map $\Gamma$ can be controlled by the free parameter $r_c$.
To this end, we introduce the projections for the private space $\calH_\mr{priv}=\calH_H \oplus \calH_C$ by
\begin{equation}
\begin{aligned}
    \Pi_H: \mathcal{H}_{H} \oplus \mathcal{H}_{C} \to \mathcal{H}_{H}, \quad
    \Pi_C: \mathcal{H}_{H} \oplus \mathcal{H}_{C} \to \mathcal{H}_{C}. 
\end{aligned}
\end{equation}
We further denote the restrictions of the catalyst map $\Gamma$ to these spaces by $\Gamma_H$ and $\Gamma_C$, which are defined as
\begin{equation} \label{def:single-catalytic-map-each-oracle}
    \Gamma_H = \Pi_H\Gamma, \qquad 
    \Gamma_C = \Pi_C \Gamma.
\end{equation}
Using this notation, we bound the norm of the catalyst map $\Gamma$.

\begin{lemma} \label{lem:single-step-catalyst-bound}
    For the catalyst map $\Gamma = (I + \ii O)F(I + \ii J_\tau)^{-1}$, the following bound holds:
    \begin{equation}
        \|\Gamma\|^2 \le \alpha_H \tau + \frac{\alpha_C^2 \tau}{r_c} + 2r_c.
    \end{equation}
\end{lemma}

\begin{proof}
    For a normalized state $\ket{u} \in \mathcal{H}_{\text{pub}}$, we introduce two states by
    \begin{equation}
    \begin{aligned}
        \begin{pmatrix}
            \ket{h_H} \\
            \ket{h_C}
        \end{pmatrix} = \frac{I+V_{\ii J_\tau}}{2}\ket{u}.
    \end{aligned}
    \end{equation}
    The unitarity of $V_{\ii J_\tau}$ immediately implies $\norm{\ket{h_H}} \leq 1$ and $\norm{\ket{h_C}} \leq 1$.
    By the definition of the Cayley transformation $V_{\ii J_\tau}=(I-\ii J_\tau)(I+ \ii J_\tau)^{-1}$, the catalyst map $\Gamma$ can be expressed as $\Gamma = (I+\ii O) F (I+V_{\ii J_\tau})/2$.
    This leads to
    \begin{equation} \label{eq:catalyst-relation-single-step}
\begin{split}
    & \begin{pmatrix}
        \Gamma_H\ket{u} \\ \Gamma_C\ket{u}
    \end{pmatrix} \\
    &= (I + \ii O) \begin{pmatrix}
        \sqrt{\frac{\tau}{2}\alpha_H} \ket{+} \otimes P_H & 0 \\
        \sqrt{\frac{\tau}{2r_c}}\alpha_C\ket{0} \otimes P_C & \sqrt{r_c} \ket{1} \otimes P_C
    \end{pmatrix} 
    \begin{pmatrix}
        \ket{h_{H}} \\ \ket{h_{C}}
    \end{pmatrix} \\
    &= \begin{pmatrix}
        (I +\ii O_H) \sqrt{\frac{\tau}{2}\alpha_H} \ket{+} P_H \ket{h_{H}} \\
        (I + \ii O_C) \left[\sqrt{\frac{\alpha_C^2\tau}{2r_c}} \ket{0}  P_C \ket{h_{H}} + \sqrt{r_c} \ket{1} P_C \ket{h_{C}}\right]
    \end{pmatrix}.
\end{split}
\end{equation}    
Since $\|I + \ii O_H\|^2 = \|I + \ii O_C\|^2 = 2$, taking the norm on each row gives
\begin{equation}
\begin{aligned}
    \norm{\Gamma_H \ket{u}}^2 &= \alpha_H \tau \norm{\ket{h_H}}^2 \leq \alpha_H \tau,
\end{aligned}
\end{equation}
and
\begin{equation}
\begin{aligned}
    \norm{\Gamma_C\ket{u}}^2 &= \frac{\alpha_C^2\tau}{r_c} \norm{\ket{h_H}}^2 + 2r_c \norm{\ket{h_C}}^2 \leq \frac{\alpha_C^2\tau}{r_c} + 2r_c.
\end{aligned}
\end{equation}
Owing to the relation $\Gamma\ket{u} = \Gamma_H \ket{u} \oplus \Gamma_C\ket{u}$, we obtain
\begin{equation}
\begin{aligned}
    \norm{\Gamma\ket{u}}^2 &= \norm{\Gamma_H\ket{u}}^2 + \norm{\Gamma_C\ket{u}}^2 \le \alpha_H \tau + \frac{\alpha_C^2 \tau}{r_c}  + 2r_c,
\end{aligned}
\end{equation}
which concludes the proof.
\end{proof}
Lemma~\ref{lem:single-step-catalyst-bound} shows that the norm of the catalyst map $\Gamma$ can be bounded with the free parameter $r_c$.
We will use this in the next section, in which the optimization in $r_c$ leads to fast forwarding.

\subsection{$m$-step Cayley transducer}
\label{sec:multi-step-cayley-transducer}
Here, we construct a transducer $S_m$ that performs $(V_{\frac{\tau}2 A})^m$ on the system space for reproducing the $m$-step evolution $e^{-At}=(e^{-A\tau})^m$. 
Roughly speaking, the transducer $S_m$ corresponds to the $m$-step composition of the single-step transducer $S$, and thus we call it the $m$-step Cayley transducer. 
We first set the space on which $S_m$ acts: let us define $\mcl{H}^m$ as
\begin{eqnarray}
    \mcl{H}^m = \mcl{H}^m_\text{pub}
 \oplus \mcl{H}_\text{priv}^m,
\end{eqnarray}
where the public space $\mcl{H}_{\text{pub}}^m$ and the private space $\mcl{H}_{\text{priv}}^m$ are given by
\begin{equation}\label{eq:H_pub_priv_m}
\begin{aligned}
    \mathcal{H}^m_{\text{pub}} &\coloneq \mathcal{H}_{S} \oplus (\mathbb{C}^m \otimes \mathcal{H}_{E}) \\
    \mcl{H}_\text{priv}^m &\coloneq (\mathbb{C}^m \otimes \mathcal{H}_{H}) \oplus (\mathbb{C}^m \otimes \mathcal{H}_{C}).
\end{aligned}
\end{equation}
We denote the basis of $\bbC^m$ included in $\bbC^m \otimes \calH_E$, $\bbC^m \otimes \calH_H$, and $\bbC^m \otimes \calH_C$ respectively by $\{ \ket{j}_{E'} \}_{j=0}^{m-1}$, $\{ \ket{j}_{H'} \}_{j=0}^{m-1}$, and $\{ \ket{j}_{C'} \}_{j=0}^{m-1}$.
Let us define $S_m: \mcl{H}^m \to \mcl{H}^m$ as
\begin{equation}
\label{def:m-step-transducer}
    S_m = R_{m-1} R_{m-2} \cdots R_0 [I \oplus (I_m \otimes O)],
\end{equation}
where $R_j$ is a unitary operator involving $R$ [See Eq. (\ref{eq:F_and_R})] as
\begin{equation}\label{eq:m_step_R_j}
    R_j = T_j R T_j^\dagger + (I - T_j T_j^\dagger).
\end{equation}
The operator $T_j:  \mathcal{H}_{\text{pub}} \oplus  \mathcal{H}_{\text{priv}} \to \mathcal{H}^m $ is defined by
\begin{equation}
\begin{aligned}
    T_j = I_{S} \oplus (\ket{j}_{E'} \otimes I_{E}) \oplus  (\ket{j}_{H'} \otimes I_{H}) \oplus (\ket{j}_{C'} \otimes I_{C}).
\end{aligned}
\end{equation}
In contrast to the system space, the environment space is extended by $\mathbb{C}^m$ so that each $R_j$ accesses a fresh environment slot, which is motivated by the idea in Ref.~\cite{Pocrnic_2025}.
We show that, with the specific catalyst map $\Gamma_m$, $S_m$ is indeed a transducer whose action on the public system is the $m$th power of the Cayley transformation $(V_{\frac{\tau}2 A})^m$ as desired. 

\begin{lemma}
\label{lem:m-step-transducer}
Let $\ket{u_{1:m}}\in\mcl{H}_{\mr{pub}}^m$ be an arbitrary state of the form
\begin{equation}
    \ket{u_{1:m}}
    =\ket{s}\oplus
    \sum_{j=0}^{m-1}\ket{j}\ket{e_j},
\end{equation}
where $\ket{s}\in\mcl{H}_S$ and
$\ket{e_j}\in\mcl{H}_E$.
Let
\begin{equation}
    V=V_{\ii J_\tau}
    =
    \begin{pmatrix}
        V_{SS} & V_{SE}\\
        V_{ES} & V_{EE}
    \end{pmatrix}
\end{equation}
be the public map of the single-step transducer $S$ with $V_{SS}=V_{\frac{\tau}2A}$.
We recursively define
\begin{equation}
\begin{aligned}
    \ket{s^{(0)}}&=\ket{s},\quad 
    \ket{s^{(j+1)}} =
    V_{SS}\ket{s^{(j)}}+V_{SE}\ket{e_j},
\end{aligned}
\end{equation}
and set
$\ket{u^{(j)}}=\ket{s^{(j)}}\oplus\ket{e_j}$
for $j=0,\ldots,m-1$.
We define the map
$\Gamma_m:\mcl{H}_{\mr{pub}}^m
\to\mcl{H}_{\mr{priv}}^m$ by
\begin{equation}\label{eq:Gamma_m_action}
\begin{aligned}
    \Gamma_m\ket{u_{1:m}}
    &= \Gamma_{m,H} \ket{u_{1:m}} \oplus \Gamma_{m,C} \ket{u_{1:m}}, \\
    \Gamma_{m,H} \ket{u_{1:m}} &= 
    \sum_{j=0}^{m-1}
    \ket{j}_{H'}\otimes\Gamma_H\ket{u^{(j)}},
    \\
    \Gamma_{m,C} \ket{u_{1:m}} &=
    \sum_{j=0}^{m-1}
    \ket{j}_{C'}\otimes\Gamma_C\ket{u^{(j)}},
\end{aligned}
\end{equation}
where $\Gamma_H$ and $\Gamma_C$ are the two components
of the single-step catalyst map defined in
Eq.~\eqref{def:single-catalytic-map-each-oracle}.

Then, the operator $S_m$ defined by Eq. (\ref{def:m-step-transducer}) is a transducer with catalyst map $\Gamma_m$ as
\begin{equation}
\begin{aligned}
    S_m\left(
    \ket{u_{1:m}}\oplus\Gamma_m\ket{u_{1:m}}
    \right) =
    V_m\ket{u_{1:m}}\oplus\Gamma_m\ket{u_{1:m}},
\end{aligned}
\end{equation}
whose public map $V_m$ satisfies
\begin{equation}\label{eq:V_m_restriction}
    [V_m]_{SS}
    =\left(V_{\frac{\tau}{2}A}\right)^m,
\end{equation}
where $[V_m]_{SS}$ denotes the block of $V_m$ from $\calH_S$ to $\calH_S$.
\end{lemma}

\begin{proof}
By construction, we have
\begin{equation}
\begin{aligned}
    &S_m
    \begin{pmatrix}
        \ket{u_{1:m}}\\
        \Gamma_m\ket{u_{1:m}}
    \end{pmatrix}\\
    &\quad=
    R_{m-1}\cdots R_1R_0
    \begin{pmatrix}
        \ket{u_{1:m}}\\
        (I_m\otimes O)\Gamma_m\ket{u_{1:m}}
    \end{pmatrix}.
\end{aligned}
\end{equation}
Each $R_j$ acts nontrivially only on the system subspace and the $j$th environment and private subspaces.
On these subspaces, the single-step transduction relation implies
\begin{equation}
\begin{aligned}
    \begin{pmatrix}
        \ket{s^{(j)}}\oplus\ket{e_j}\\
        O\Gamma\ket{u^{(j)}}
    \end{pmatrix} \xmapsto{R_j}
    \begin{pmatrix}
        \ket{s^{(j+1)}}\oplus\ket{e_j'}\\
        \Gamma\ket{u^{(j)}}
    \end{pmatrix},
\end{aligned}
\end{equation}
where
\begin{equation}\label{eq:m-trans-recursive}
\begin{aligned}
    \ket{s^{(j+1)}}&=
    V_{SS}\ket{s^{(j)}}+V_{SE}\ket{e_j},\\
    \ket{e_j'}&=
    V_{ES}\ket{s^{(j)}}+V_{EE}\ket{e_j}.
\end{aligned}
\end{equation}
Since the environment and private subspaces associated
with distinct steps are mutually orthogonal, each
$R_j$ leaves the environment outputs and catalyst
components of all preceding steps unchanged.
Consequently, successive applications of
$R_0,\ldots,R_{m-1}$ restore the entire catalyst
$\Gamma_m\ket{u_{1:m}}$ and yield the public map
\begin{equation}\label{eq:V_m_action}
    V_m\ket{u_{1:m}}
    =\ket{s^{(m)}}\oplus
    \sum_{j=0}^{m-1}\ket{j}\ket{e_j'}.
\end{equation}
To evaluate its restriction to the space $\calH_S$, we set
$\ket{e_j}=0$ for all $j$.
Equation~\eqref{eq:m-trans-recursive} then gives $\ket{s^{(m)}}=V_{SS}^m\ket{s}$.
Using Lemma~\ref{lem:cayley-transformation-on-system},
we conclude that $[V_m]_{SS}=V_{SS}^m=\left(V_{\frac{\tau}{2}A}\right)^m$ is satisfied.
\end{proof}

As we show in Lemma~\ref{lem:m-step-transducer}, the action of the $m$-step transducer $S_m$ on the system space is equivalent to the $m$-step composition of the single-step transducer $S$ with the environment space refreshed each time. 
We also evaluate the upper bound of $\norm{\Gamma_m}$ in a similar manner to the bound of the catalyst map of the single-step transducer in Lemma~\ref{lem:single-step-catalyst-bound}.
\begin{proposition} \label{prop:bound-catalyst}
For the catalyst map $\Gamma_m$ of the $m$-step transducer $S_m$, the following bound holds.
\begin{equation} \label{eq:catalytic-map-error-bound}
\begin{aligned}
    \|\Gamma_m\|^2 
    &\leq \alpha_H t + \frac{\alpha_C^2 t}{r_c} + 2r_c.
\end{aligned}
\end{equation}
Here, $r_c > 0$ is a free parameter in Eq. (\ref{eq:F_and_R}).
\end{proposition}
\begin{proof}
Let $\ket{u_{1:m}} = \ket{s} \oplus \bigoplus_{j=0}^{m-1} \ket{e_j}$ be the input state.
The action of $\Gamma_m$ is defined by $\Gamma_m \ket{u_{1:m}} = \bigoplus_{j=0}^{m-1} \Gamma_H (\ket{s^{(j)}} \oplus \ket{e_j}) \oplus \Gamma_C (\ket{s^{(j)}} \oplus \ket{e_j})$ as shown in Eq. (\ref{eq:Gamma_m_action}). 
Following the same calculation of Eq.~\eqref{eq:catalyst-relation-single-step} in Lemma~\ref{lem:single-step-catalyst-bound}, we have
\begin{equation}
\begin{split}
    \|\Gamma_H(\ket{s^{(j)}} \oplus \ket{e_j})\|^2
    &= \alpha_H \tau \|\ket{h_{H}^{(j)}}\|^2, \\
    \|\Gamma_C(\ket{s^{(j)}} \oplus \ket{e_j})\|^2 &= \frac{ \alpha_C^2 \tau}{r_c} \|\ket{h_{H}^{(j)}}\|^2 + 2r_c \|\ket{h_{C}^{(j)}}\|^2,
\end{split}
\end{equation}
where the states $\ket{h_H^{(j)}}$ and $\ket{h_C^{(j)}}$ are given by
\begin{equation} \label{eq:midpoint-m-step-transducer}
\begin{split}
    \begin{pmatrix}
    \ket{h_H^{(j)}} \\ \ket{h_C^{(j)}}
    \end{pmatrix} &=  \frac{I+V_{\ii J_\tau}}{2}(\ket{s^{(j)}}\oplus\ket{e_j}) \\
    &= \frac12 \begin{pmatrix}
        \ket{s^{(j)}} + \ket{s^{(j+1)}} \\
        \ket{e_j} + \ket{e_j'}
    \end{pmatrix}.
\end{split}
\end{equation}
We use the recursive relation in Eq. (\ref{eq:m-trans-recursive}) as the action of the public map $V_{\ii J_\tau}$ for the second equality.
Since $\ket{u_{1:m}}$ and $V_m \ket{u_{1:m}}$ given by Eq. (\ref{eq:V_m_action}) are both normalized, we have
\begin{equation}
\begin{split}
    \norm{\ket{s^{(j)}}} \leq 1, \quad \sum_{j=0}^{m-1} \norm{\ket{e_j}}^2 \leq 1, \quad \sum_{j=0}^{m-1} \norm{\ket{e_j'}}^2 \leq 1.
\end{split}
\end{equation}
As a result, the norm of $\Gamma_m\ket{u_{1:m}}$ can be bounded by
\begin{equation}
\begin{split}
    & \|\Gamma_m\ket{u_{1:m}}\|^2 \\ 
    &= \left( \alpha_H \tau +\frac{\alpha_C^2\tau}{r_c}\right) \sum_{j=0}^{m-1} \|\ket{h_H^{(j)}}\|^2
    + 2r_c \sum_{j=0}^{m-1} \| \ket{h_C^{(j)}}\|^2 \\
    &\leq \alpha_H m\tau +\frac{\alpha_C^2m\tau}{r_c} + 2r_c.
\end{split}
\end{equation}
Using the relation $t=m\tau$, we complete the proof.
\end{proof}

Proposition \ref{prop:bound-catalyst} will be the origin of fast forwarding.
In general, the complexity of the transducer-based approach is characterized by the squared norm of the catalyst map.
We can choose the free parameter $r_c$ to make $\norm{\Gamma_m}^2$ small while retaining the role of the catalyst map.
To be concrete, we will choose it by $r_c \in \Theta(\alpha_C \sqrt{t})$, which leads to the norm,
\begin{equation}\label{eq:minimized_Gamma_m}
    \norm{\Gamma_m}^2 \in \order{\alpha_H t + \alpha_C\sqrt{t}}.
\end{equation}
While we need additional prescriptions for separating the oracles and improving the error dependency for the algorithm, this roughly explains fast forwarding under the coexistence of non-commuting contributions from $H$ and $C^\dagger C$.

\subsection{$m$-step Cayley transducer with separate oracle control}
\label{sec:multi-step-cayley-separate}

In this section, we further modulate the transducer to decouple the query complexities of the Hamiltonian $H$ and the dissipative factor $C$.
Although the transducer $S_m$ given in Lemma~\ref{lem:m-step-transducer} can realize the desired $m$-step Cayley transform on the system, it handles both oracles $O_H$ and $O_C$ through $O = O_H \oplus O_C$ as shown in Eq. (\ref{eq:oracle-decomposition}) and thus cannot control queries to $O_H$ and $O_C$ separately. 
Since we can fast-forward $C$, we expect to query $O_C$ more sparsely than $O_H$. 
To derive such separate query complexities, we adjust their access by changing the ratio $d_H:d_C$ of querying $O_H$ and $O_C$, and construct an alternative transducer $\widehat{S}_m$, which is based on $S_m$ but can control oracle accesses to $O_H$ and $O_C$ separately.
After that, we construct an operator $V_d[\wh{S}_m]$, in which we use $d$ queries to $\wh{S}_m$.
It becomes a building block of the algorithm, with which we can apply the public map $V_m$ without preparing the catalyst.

We first set the public and private spaces, respectively, as 
\begin{equation}
\label{eq:transducer-space-m-separate}
\begin{aligned}
    \wh{\calH}^m_\mr{pub} &= \calH_S \oplus (\bbC^m \otimes \mcl{H}_E) = \calH_\mr{pub}^m, \\ \quad \wh{\calH}^m_\mr{priv} &= (\bbC^{d_H} \otimes \bbC^m \otimes \mcl{H}_{H}) \oplus (\bbC^{d_C} \otimes \bbC^m \otimes \mcl{H}_{C}),
\end{aligned}
\end{equation}
where $d_H$ and $d_C$ are chosen to achieve a query complexity ratio of $d_C:d_H$ between $U_H$ and $U_C$.
We use $\{\ket{j}_{d_H}\}_{j=0}^{d_H-1}$ and $\{\ket{k}_{d_C}\}_{k=0}^{d_C-1}$ as the bases respectively for the spaces $\bbC^{d_H}$ and $\bbC^{d_C}$ in Eq.~\eqref{eq:transducer-space-m-separate}.
The spaces corresponding to $\ket{0}_{d_H}$ or $\ket{0}_{d_C}$ can be seen as the original private space for the transducer $S_m$, and the others for $\{\ket{j}_{d_H}\}_{j=1}^{d_H-1}$ and $\{\ket{k}_{d_C}\}_{k=1}^{d_C-1}$ are copies of it.
We construct a transducer $\wh{S}_m$ and a catalyst map $\wh{\Gamma}_m$ for the approximate evolution $V_m$ as follows.

\begin{lemma}\label{lem:m-step-tansducer-hat}
Let $\wh{S}_m$ and $\wh{\Gamma}_m$ respectively be operators defined by
\begin{equation}\label{eq:S_Gamma_m_hat}
\begin{split}
    \wh{S}_m &= (I \oplus C_\mr{shift}) (\wh{W}_0 S_m\wh{W}_0^\dagger + (I - \wh{W}_0 \wh{W}_0^\dagger)), \\
    \wh{\Gamma}_m &= \left[ \sum_{j=0}^{d_H-1} \ket{j}_{d_H} \otimes \Gamma_{m,H} \right] \oplus \left[ \sum_{k=0}^{d_C-1} \ket{k}_{d_C} \otimes \Gamma_{m,C} \right].
\end{split}
\end{equation}
The operators $C_\mr{shift}: \wh{\calH}_\mr{priv}^m \to \wh{\calH}_\mr{priv}^m$ and  $\wh{W}_0: \calH^m_\mr{pub} \oplus \mcl{H}^m_{\text{priv}} \to \wh{\mcl{H}}^m_{\text{pub}} \oplus \wh{\mcl{H}}^m_{\text{priv}}$ are respectively defined by
\begin{equation}\label{eq:hat_W_0}
\begin{split}
    C_\mr{shift} &= \left(\sum_{j=0}^{d_H-1} W_{H,j-1} W_{H,j}^\dagger \right) \oplus \left(\sum_{k=0}^{d_C-1} W_{C,k-1}W_{C,k}^\dagger \right), \\
    \wh{W}_0 &= I_\text{pub} \oplus W_{H,0} \oplus W_{C,0},
\end{split}
\end{equation}
where $W_{H,j}$ and $W_{C,k}$ are given by
\begin{equation}\label{eq:W_HC_jk}
    W_{H,j} = \ket{j}_{d_H} \otimes I_m \otimes I_H, \quad
    W_{C,k} = \ket{k}_{d_C} \otimes I_m \otimes I_C.
\end{equation}
The catalyst maps $\Gamma_{m,H}$ and $\Gamma_{m,C}$ are respectively given by Eq. (\ref{eq:Gamma_m_action}).
Then, we have
\begin{equation}\label{eq:m-step-transducer-hat}
\begin{aligned}
    \wh{S}_m (\ket{u} \oplus \wh{\Gamma}_m \ket{u}) &= V_m \ket{u} \oplus \wh{\Gamma}_m \ket{u},
\end{aligned}
\end{equation}
for any state $\ket{u} \in \wh{\calH}^m_\mr{pub}$.
The norm of the catalyst map $\wh{\Gamma}_m$ is bounded by
\begin{equation}\label{eq:Gamma_m_hat_bound}
    \|\wh{\Gamma}_m\|^2 \leq d_H \alpha_H t + d_C \left( \frac{\alpha_C^2t}{r_c} + 2r_c\right).
\end{equation}
\end{lemma}
\begin{proof}
The relations in Lemma \ref{lem:m-step-transducer} imply
\begin{equation}
\begin{split}
&(\wh{W}_0 S_m\wh{W}_0^\dagger+ (I - \wh{W}_0 \wh{W}_0^\dagger))\\
& \qquad \left(\ket{u} \oplus \left[ \ket{0}_{d_H}\Gamma_{m,H}\ket{u} \oplus \ket{0}_{d_C} \Gamma_{m,C} \ket{u}\right]\right) \\
& = V_m \ket{u} \oplus \left[ \ket{0}_{d_H}\Gamma_{m,H}\ket{u} \oplus \ket{0}_{d_C} \Gamma_{m,C} \ket{u}\right].
\end{split}
\end{equation}
for any state $\ket{u} \in \calH_\mr{pub}^m = \wh{\calH}_\mr{pub}^m$.
Since $C_\mr{shift}$ preserves the uniform superpositions, $\sum_j \ket{j}_{d_H}$ and $\sum_k \ket{k}_{d_C}$, we immediately obtain Eq. (\ref{eq:m-step-transducer-hat}).
The norm of the catalyst map $\wh{\Gamma}_m$ can immediately be bounded by
\begin{equation}
\begin{aligned}
    \|\wh{\Gamma}_m\|^2 &\le d_H \norm{\Gamma_{m,H}}^2 + d_C \norm{\Gamma_{m,C}}^2 \\ &\leq d_H \alpha_H t + d_C \left( \frac{\alpha_C^2t}{r_c} + 2r_c\right).
\end{aligned}
\end{equation}
This completes the proof of Lemma \ref{lem:m-step-tansducer-hat}. 
\end{proof}

The transducer $\wh{S}_m$ allows us to implement the target public map $V_m$ while controlling the ratio of the query complexities.
However, in the standard transducer-based approach \cite{Belovs_2024}, directly preparing the catalyst is challenging since $\wh{\Gamma}_m$ contains the public map $V=V_{\ii J_\tau}$ itself.
To circumvent this difficulty, we instead repeat the transducer so that the catalyst map can be deleted in the implementation (See Appendix \ref{appex:review-transducer} for a brief review).
To be precise, we construct a unitary operator $V_d[\wh{S}_m]$ on the space $(\mathbb{C}^d \otimes \widehat{\mcl{H}}^m_\text{pub}) \oplus \widehat{\mcl{H}}_\text{priv}^m$, in which we use $d=d_Hd_C$ queries to $\wh{S}_m$ as follows:
\begin{equation}\label{eq:imple_wo_catalyst_hat}
    V_d[\wh{S}_m] = ((P_\mr{clock}^\dagger \otimes I) \oplus I)\wh{S}_m^{[d-1]} \cdots \wh{S}_m^{[0]} ((P_\mr{clock} \otimes I) \oplus I).
\end{equation}
The introduced space $\mathbb{C}^d$ is called the clock register and $P_\mr{clock}$ denotes the unitary operator on this space such that
\begin{equation}
    P_\mr{clock}\ket{0}_d = \frac{1}{\sqrt{d}}\sum_{j=0}^{d-1} \ket{j}_d.
\end{equation}
The symbol $\wh{S}_m^{[d']}$ means an operator querying the transducer $\wh{S}_m$ once, defined by
\begin{equation}\label{eq:S_m_hat_controlled}
    \wh{S}_m^{[d']} = W_{d'} \wh{S}_m W_{d'}^\dagger + 1- W_{d'} W_{d'}^\dagger, \quad W_{d'} = (\ket{d'}_d \otimes I) \oplus I.
\end{equation}

According to the generic theory of the transducer \cite{Belovs_2024}, the operator $V_d[\wh{S}_m]$ can approximately reproduce its public map $V_m$ without preparing the catalyst $\wh{\Gamma}_m \ket{u}$.
To be precise, the output state without the catalyst, i.e., $V_d[\wh{S}_m] (\ket{0}_d\ket{u}\oplus 0)$, for a given input state $\ket{u} \in \wh{\calH}_\mr{pub}^m$ approximates the target state $\ket{0}_d V_m\ket{u}\oplus 0$ after the projection by $(\ket{0}\bra{0}_d \otimes I) \oplus 0$.
Introducing an embedding map $P_{\mr{pub},d}: \wh{H}_\mr{pub}^m \to (\bbC^d \otimes \wh{H}_\mr{pub}^m) \oplus \wh{H}_\mr{priv}^m$ by
\begin{equation}
    P_{\mr{pub},d} = (\ket{0}_d \otimes I) \oplus 0,
\end{equation}
its error is expressed by
\begin{equation}\label{eq:V_d_hat_error}
\begin{split}
    & P_{\mr{pub},d}^\dagger V_d[\wh{S}_m]P_{\mr{pub},d} -V_m = -\frac1{d} V_m \wh{\Gamma}_m^\dagger (I-\wh{D}_m^d) \wh{\Gamma}_m, 
\end{split}
\end{equation}
where $\wh{D}_m$ denotes the private block of the transducer $\wh{S}_m$ defined as
\begin{equation}\label{eq:S_m_hat_block}
    \wh{S}_m = \begin{pmatrix}
       \ast & \ast \\
       \ast & \wh{D}_m
    \end{pmatrix}.
\end{equation}
Using the contractivity of $\wh{D}_m$, we can upper-bound the error by $2\|\wh{\Gamma}_m\|^2/d$ when the input $\ket{u}$ is normalized (See Lemma \ref{lem:imple_wo_catalyst} in Appendix \ref{appex:review-transducer}).
This means that, as the number $d$ increases, we can accurately realize the target state $V_m \ket{u}$ whose restriction to the system space $\calH_S$ approximates $e^{-At} \ket{\psi(0)}$, without the catalyst.
We note that the operator $V_d[\wh{S}_m]$ alone is insufficient for achieving the optimal query complexities, since $d$ becomes polynomially large in $1/\varepsilon$ to achieve an error within $\varepsilon$.
We will address this problem in Sections~\ref{sec:block-query-complexity} and~\ref{sec:state_preparation}.

Finally, we discuss the cost for implementing the operator $V_d[\wh{S}_m]$.
Since each $\wh{S}_m^{[j]}$ contains a single query to $O_H$ and $O_C$ via $S_m$ [See Eq. (\ref{def:m-step-transducer})] and $\wh{S}_m$ [See Eq. (\ref{eq:S_Gamma_m_hat})], $V_d[\wh{S}_m]$ seems to require $d$ queries to them.
We can avoid this problem owing to the operations inserted in $\wh{S}_m$, as shown in the following lemma.

\begin{lemma}[Compression of oracles]\label{lem:compression_oracles}

The operator $V_d[\wh{S}_m]$ for $d=d_Hd_C$ can be implemented by $2d/d_H$ queries to the block-encoding $U_H$, $2d/d_C$ queries to the block-encoding $U_C$, a single query to $P_\mr{clock}$, and a single query to $P_\mr{clock}^\dagger$.
\end{lemma}

The construction of the operator $V_d[\wh{S}_m]$ for decoupling the query complexities is motivated by recent developments in weighted query complexities \cite{low2026multivariatequantumsignalprocessing,an2026transducerbasedlinearcombinationunitaries}.
We provide the proof of the above lemma in Appendix \ref{appex:hat_compression}, including the explicit representation of $V_d[\wh{S}_m]$ by the oracles $O_H$ and $O_C$ in Eq. (\ref{eq:oracle-decomposition}).
While we use this lemma for the efficient implementation by $O_H$ and $O_C$, we use the expression Eq. (\ref{eq:imple_wo_catalyst_hat}) with which we can analyze the error in parallel to the standard formulation discussed in Appendix \ref{appex:implementation-without-catalyst}.

\section{Algorithm and query complexity for block-encoding of linear ODE evolution}\label{sec:block-query-complexity}

In this section, we describe our algorithm for constructing the block-encoding of the non-unitary time-evolution operator $e^{-At}$ within an error $\varepsilon$.
Namely, we construct a unitary $V'$ such that
\begin{equation}\label{eq:block_encoding_evolution}
    \norm{P'^\dagger V' P' - e^{-At}} \leq \varepsilon
\end{equation}
with some isometry $P'$, and evaluate how many queries to the block-encodings $U_H$ and $U_C$ suffice to construct $V'$.
Our algorithm achieves the optimal query complexities.
The preparation of the block-encoding is easier than the state preparation defined by Eq. (\ref{eq:state_prep}) in that it does not require the amplitude amplification depending on the inverse norm ratio $u_t = \norm{\ket{\psi(0)}}/\norm{\ket{\psi(t)}}$.
We will extend the discussion here to the state preparation in Section \ref{sec:state_preparation}.

We begin with the outline of the algorithm using a linear combination of unitaries (LCU) in Section \ref{subsec:outline_block_encoding}.
In Section \ref{subsec:bounding_lcu_error}, we concentrate on evaluating the error bound when the LCU is applied, while a part of the detailed calculation is in Appendix \ref{appex:loss_inequality}.
Finally, we determine the query complexities in the block-encodings $U_H$ and $U_C$ based on the above error bound in Section \ref{subsec:query_complexity_block_encoding}.

\subsection{Algorithm outline and LCU}\label{subsec:outline_block_encoding}

We first discuss the implementation by the operator $V_d[\wh{S}_m]$ constructed in Section \ref{sec:multi-step-cayley-separate}.
While it has query complexities with preferable dependencies on $\alpha_H$, $\alpha_C$, and $t$, they are polynomially large in $1/\varepsilon$.
We then construct the algorithm with LCU and show its outline, which can improve the error dependency.

We first show that the operator $V_d[\wh{S}_m]$ by Eq. (\ref{eq:imple_wo_catalyst_hat}) suffices to construct the block-encoding of $e^{-At}$.
As discussed at the end of Section \ref{sec:multi-step-cayley-separate}, it can approximately reproduce its public map $V_m$, whose restriction to the system space reproduces $(V_{\frac{\tau}2 A})^m$.
Combining Lemma \ref{lem:m-step-tansducer-hat} and the error representation by Eq. (\ref{eq:V_d_hat_error}), we obtain
\begin{equation}
\begin{split}
    & \norm{P_{\mr{pub},d}^\dagger V_d[\wh{S}_m] P_{\mr{pub},d} - V_m}\\
    &\quad \leq \frac{2\|\wh{\Gamma}_m\|^2}d  
    \leq 2 \left( \frac{\alpha_Ht}{d_C} + \frac{\alpha_C^2t/r_c + 2r_c}{d_H}\right),
\end{split}
\end{equation}
Since the Cayley transformation $V_{\frac{\tau}2A}$ approximates the single-step evolution $e^{-A\tau}$ within an error $\order{\|A\|^3\tau^3}$ as shown in Eq. (\ref{eq:Cayley_error}), we have the $m$-step error bounded by $\|e^{-At}-(V_{\frac{\tau}2A})^m\| \in \order{\|A\|^3t^3/m^2}$.
As a result, when we choose the number $m$ by $m \in \order{(\alpha_Ht+\alpha_C^2t)^{3/2}/\varepsilon^{1/2}}$ and set 
\begin{equation}\label{eq:d_H_d_C_ratio}
    d_H \in \Theta \left(\frac{\alpha_C^2t/r_c+r_c}{\varepsilon}\right), \quad d_C \in \Theta \left( \frac{\alpha_Ht}{\varepsilon}\right),
\end{equation}
the operator $V_d[\wh{S}_m]$ can be the block-encoding of the target evolution $e^{-At}$ within the error as in Eq. (\ref{eq:block_encoding_evolution}).
The transducer implementation $V_d[\wh{S}_m]$ can be implemented by $2d_C=2d/d_H$ queries to $U_H$ and $2d_H=2d/d_C$ queries to $U_C$ regardless of the choice of $m$ according to Lemma \ref{lem:compression_oracles}.
We determine the free parameter $r_c$ so that the cost can be minimized, i.e., we set $r_c \in \Theta (\alpha_C\sqrt{t})$.
This implies the numbers of queries,
\begin{equation}
    Q_H \in \order{\frac{\alpha_Ht}{\varepsilon}}, \quad Q_C \in \order{\frac{\alpha_C\sqrt{t}}{\varepsilon}}
\end{equation}
respectively for $U_H$ and $U_C$.
We obtain the scaling $\alpha_H t$ like the optimal Hamiltonian simulation for $U_H$ and the square-root time dependence $\alpha_C\sqrt{t}$ for $U_C$, which implies fast forwarding.
On the other hand, they have polynomial dependence on the inverse error $1/\varepsilon$.

To achieve logarithmic dependence on $1/\varepsilon$ and resolve the above problem, we introduce the linear combination of $V_d[\wh{S}_m]$ defined by Eq. (\ref{eq:imple_wo_catalyst_hat}) as follows,
\begin{equation}\label{eq:V_q_LCU}
    V_Q^\mr{LCU} [\wh{S}_m] = \sum_{q=0}^Q \lambda_q \left( \frac{Q+q}{Q} V_{Q+q}[\wh{S}_m] - \frac{q}{Q} V_q[\wh{S}_m]\right),
\end{equation}
where each $\lambda_q \in \bbR$ denotes some constant.
It can control the error in Eq. (\ref{eq:V_d_hat_error}) as follows.

\begin{lemma}[Block-encoding by LCU]\label{lem:block_encoding_by_LCU}

Suppose that the coefficients $\{\lambda_q\}$ satisfy the relations,
\begin{equation}\label{eq:LCU_coefficients}
    \sum_{q=0}^Q \lambda_q = 1, \quad \sum_{q=0}^Q |\lambda_q| \left( \frac{Q+q}Q + \frac{q}Q\right) = \Lambda.
\end{equation}
The linear combination $V_Q^\mr{LCU} [\wh{S}_m]$ defined by Eq. (\ref{eq:V_q_LCU}) is an approximate block-encoding of the $m$-step Cayley transformation $(V_{\frac{\tau}2A})^m$ with an error bounded by
\begin{equation}\label{eq:V_Q_LCU_error}
    \norm{P_{\mr{pub},d}^\dagger V_Q^\mr{LCU} [\wh{S}_m] P_{\mr{pub},d} - V_m} \leq \frac{2\|\wh{\Gamma}_m\|^2}{Q} \|\Phi_Q(\wh{D}_m)\|,
\end{equation}
where $\wh{D}_m$ is given by Eq. (\ref{eq:S_m_hat_block}), and the function $\Phi_Q$ denotes a polynomial with a degree at most $Q$ defined by
\begin{equation}
    \Phi_Q(x) = \sum_{q=0}^Q \lambda_q x^q.
\end{equation}
In addition, a $(\Lambda,\order{\log Q})$-block-encoding of $V_Q^\mr{LCU} [\wh{S}_m]$ can be implemented by $\order{Q/d_H}$ queries to $U_H$ and $\order{Q/d_C}$ queries to $U_C$. 
\end{lemma}

\begin{proof}
The assumption $\sum_q\lambda_q=1$ implies
\begin{equation}
    V_m = \sum_{q=0}^Q \lambda_q \left( \frac{Q+q}{Q} V_m - \frac{q}{Q} V_m\right).
\end{equation}
Using the error representation by Eq. (\ref{eq:V_d_hat_error}) and its restriction to the subspace $\calH_S$ based on Lemma \ref{lem:cayley-transformation-on-system}, we obtain
\begin{equation}
\begin{split}
    &P_{\mr{pub},d}^\dagger V_Q^\mr{LCU} [\wh{S}_m] P_{\mr{pub},d} - V_m \\
    &= -\sum_{q=0}^{Q}  \frac{\lambda_q}{Q}   V_m \wh{\Gamma}_m^\dagger (I-\wh{D}_m^{Q+q}) \wh{\Gamma}_m  \\
    &\qquad + \sum_{q=0}^{Q}  \frac{\lambda_q}{Q}  V_m \wh{\Gamma}_m^\dagger (I-\wh{D}_m^{q}) \wh{\Gamma}_m \\
    &= - \frac1Q  V_m \wh{\Gamma}_m^\dagger (I-\wh{D}_m^Q) \Phi_Q(\wh{D}_m) \wh{\Gamma}_m.
\end{split}
\end{equation}
Using the contractivity of $\wh{D}_m$, we obtain the error bound, Eq. (\ref{eq:V_Q_LCU_error}).

The implementation of $V_Q^\mr{LCU}[\wh{S}_m]$ is based on the standard one for LCU \cite{Berry_2015}, using $\order{\log Q}$ ancilla qubits.
Coherent access to $V_q[\wh{S}_m]$ for different $q$ from $0$ to $2Q$ can be implemented by a common sequence $\wh{S}_m^{[2Q-1]} \cdots \wh{S}_m^{[0]}$: different $q$, replacing the operator $P_\mr{clock}$ in Eq. (\ref{eq:imple_wo_catalyst_hat}) by $P_q$ such that $P_q \ket{0}_{2Q} = \frac1{\sqrt{q}} \sum_{q'=0}^{q-1} \ket{q'}_{2Q}$ for $q \geq 1$.
Using the compression by Lemma \ref{lem:compression_oracles}, the operator $V_Q^\mr{LCU}[\wh{S}_m]$ can be implemented by $\order{Q/d_H}$ queries to $U_H$ and $\order{Q/d_C}$ queries to $U_C$.

\end{proof}

The above lemma shows how we implement the block-encoding of $e^{-At}$ as well by setting a sufficiently large step number $m$.
Note that the query complexities are independent of $m$ as in Lemma \ref{lem:compression_oracles}, and thus, they are characterized by the number $Q$ such that the error in Eq. (\ref{eq:V_Q_LCU_error}) can be bounded by $\order{\varepsilon}$.
The remaining problem to complete the algorithm is to construct a suitable polynomial $\Phi_Q(\wh{D}_m)$ such that the norm $\|\Phi_Q(\wh{D}_m)\|$ decays fast enough to achieve logarithmic dependency on $1/\varepsilon$ while retaining the constraint on the coefficients by Eq. (\ref{eq:LCU_coefficients}).

\subsection{Error bound for the implementation with LCU}\label{subsec:bounding_lcu_error}

In this section, we construct a polynomial $\Phi_Q(\wh{D}_m)$ to complete the algorithm achieving the logarithmic dependency on $1/\varepsilon$.
More specifically, we have to find a polynomial $\Phi_Q(x)=\sum_{q=0}^Q \lambda_q x^q$ such that $\|\Phi_Q(\wh{D}_m)\|$ decays sufficiently rapidly to make the error of the LCU [See Eq. (\ref{eq:V_Q_LCU_error})] small.
We also demand that the summation of the absolute values of the coefficients in LCU can be bounded by a constant for amplitude amplification.
The usage of LCU in transducer-based algorithms itself is common \cite{chen2026timedependenthamiltoniansimulationoptimal,chen2026gateefficientimplementationqueryoptimaltimedependent,wang2026queryoptimalquantumsimulationlindblad}, but the construction of such a polynomial is nontrivial.
This is because it depends on the problems, i.e., the structures of the private block, which is equal to $\wh{D}_m$ defined by Eq. (\ref{eq:S_m_hat_block}) in our case.
We construct a suitable polynomial for the dissipative linear ODE and show its upper bound as follows.

\begin{lemma}[Polynomial for LCU]\label{lem:poly_norm_bound}

For given integers $d_H,d_C,q_H,q_C \in \bbN$, choose the coefficients $\{\lambda_q\}_{q=0}^Q$ with $Q=2d_H q_H + 2d_Cq_C$ so that 
\begin{equation}\label{eq:poly_LCU}
    \Phi_Q(x) \coloneq \sum_{q=0}^Q \lambda_q x^q = \left( \frac{1+x^{2d_H}}2\right)^{q_H} \left( \frac{1+x^{2d_C}}2\right)^{q_C}
\end{equation}
can be satisfied.
Then, we have the relations,
\begin{equation}\label{eq:poly_coefficients}
    \sum_{q=0}^Q \lambda_q = 1, \quad \sum_{q=0}^Q |\lambda_q| \left( \frac{Q+q}Q + \frac{q}Q \right) = 2.
\end{equation}
In addition, the norm of the polynomial $\Phi_Q(\wh{D}_m)$ can be bounded by
\begin{equation}\label{eq:poly_bound}
    \norm{\Phi_Q(\wh{D}_m)} \leq \rho^{-m+1} \sqrt{\left(1+\beta_H^{-1}\right)^{-q_H}+\left( 1+\beta_C^{-1}\right)^{-q_C}}
\end{equation}
for any $\rho \in (0,1)$, where $\beta_H$ and $\beta_C$ are quantities dependent on $\rho$ defined by
\begin{equation}\label{eq:beta_coefficients}
    \beta_H = \frac{\alpha_H \tau}2 \,  \frac{1+\rho}{1-\rho}, \quad \beta_C = \max \left\{ \frac{\alpha_C^2 \tau}{2r_c} \, \frac{1+\rho}{1-\rho}, r_c \right\}.
\end{equation}
\end{lemma}

We prove this lemma in the rest of this section since it is one of our central technical contributions.
However, it is rather technical, and thus, readers who are only interested in the outline of the derivation can skip this part.

It is relatively easy to confirm Eq. (\ref{eq:poly_coefficients}) from Eq. (\ref{eq:poly_LCU}), as we will discuss later.
Let us concentrate on evaluating the upper bound on the polynomial $\|\Phi_Q(\wh{D}_m)\|$.
We begin with the private block $D_m$ of the $m$-step Cayley transducer $S_m$ defined as
\begin{equation}\label{eq:S_m_block}
    S_m = \begin{pmatrix}
        \ast & \ast \\
        \ast & D_m
    \end{pmatrix}.
\end{equation}
It is related to the operator $\wh{D}_m$ by
\begin{equation}\label{eq:D_m_hat_relation}
    \wh{D}_m = C_\mr{shift} (W_{HC,0} D_m W_{HC,0}^\dagger + I - W_{HC,0} W_{HC,0}^\dagger)
\end{equation}
with $W_{HC,0} = W_{H,0} \oplus W_{C,0}$, which comes from Eqs. (\ref{eq:S_Gamma_m_hat}) and (\ref{eq:hat_W_0}).
We first prove the following inequality on $D_m$.

\begin{lemma}\label{lem:loss-inequality-step2}
For a given $\rho \in (0,1)$, we consider a matrix $M$ on the space $\calH_\mr{priv}^m$ [Eq. (\ref{eq:H_pub_priv_m})], defined by
\begin{equation}
    M = \left(\sum_{j=0}^{m-1} \rho^j \ket{j}\bra{j} \otimes I_{H} \right) \oplus \left( \sum_{j=0}^{m-1} \rho^j \ket{j}\bra{j} \otimes I_{C}\right).
\end{equation}
For any vector $\ket{r} \in \calH_\mr{priv}^m$, the following inequalities are satisfied:
\begin{equation}\label{eq:loss_HC}
\begin{aligned}    
    & \norm{(I_m \otimes \Pi_H)(I_m \otimes \ii O - M D_m M^{-1})\ket{r}}^2 \\
    &\qquad \qquad \leq \beta_H \left( \norm{\ket{r}}^2 - \norm{MD_m M^{-1} \ket{r}}^2 \right), \\
    & \norm{(I_m \otimes \Pi_C)(I_m \otimes \ii O - M D_m M^{-1})\ket{r}}^2 \\
    &\qquad \qquad \leq \beta_C \left( \norm{\ket{r}}^2 - \norm{MD_m M^{-1} \ket{r}}^2 \right),
\end{aligned}
\end{equation}
where $O=O_H \oplus O_C$ is defined by Eq. (\ref{eq:oracle-decomposition}), and $\Pi_H$ and $\Pi_C$ are projections from $\calH_H \oplus \calH_C$ to $\calH_H$ and $\calH_C$ respectively.
The coefficients $\beta_H$ and $\beta_C$ are defined by Eq. (\ref{eq:beta_coefficients}).
\end{lemma}

\begin{proof}
We denote $\ket{r} \in \calH_\mr{priv}^m = \bbC^m \otimes (\calH_H \oplus \calH_C)$ as $\ket{r}=\sum_{j=0}^{m-1} \ket{j} \ket{r_j}$ with $\ket{r_j} \in \calH_H \oplus \calH_C$.
In order to evaluate $M D_m M^{-1} \ket{r}$, we consider how the transducer $S_m$ transforms the state $0 \oplus (M^{-1} \ket{r})$.
We consider the $m'$-step operator $S_{m'} = R_{m'-1} \cdots R_0 (I \oplus (I_m \otimes O))$ on the space $\calH^m$ and recursively compute it by setting
\begin{equation}
\begin{split}
    &S_{m'} (0 \oplus M^{-1}\ket{r}) \\
    &=  \ket{s^{(m')}} \oplus \sum_{j=0}^{m-1} \ket{j} \ket{e_j^{(m')}} \oplus \sum_{j=0}^{m-1} \ket{j}\ket{r_j^{(m')}},
\end{split}
\end{equation}
where $\ket{s^{(m')}} \in \calH_S$, $\ket{e_j^{(m')}} \in \calH_E$, and $\ket{r_j^{(m')}} \in \calH_H \oplus \calH_C$.
We have $\ket{s^{(0)}}=0$ and $\ket{e_j^{(0)}} = 0$ for every $j$, and $\sum_{j=0}^{m-1} \ket{j} \ket{r_j^{(0)}} = (I_m \otimes O) M^{-1}\ket{r}$.
Since $D_m$ denotes the block matrix in the private space as in Eq. (\ref{eq:S_m_block}), we have the relation, $D_m M^{-1} \ket{r} = \sum_{j=0}^{m-1} \ket{j}\ket{r_j^{(m)}}$ and hence we obtain
\begin{equation}\label{eq:D_m_private_output}
\norm{MD_mM^{-1}\ket{r}}^2 = \sum_{j=0}^{m-1} \rho^{2j} \|\ket{r_j^{(m)}}\|^2.
\end{equation}
From the definition of the transducer $S_m$, we have a recursive relation 
\begin{equation}
\begin{split}
    & \ket{s^{(m'+1)}} \oplus \sum_{j=0}^{m-1} \ket{j} \ket{e_j^{(m'+1)}} \oplus \sum_{j=0}^{m-1} \ket{j}\ket{r_j^{(m'+1)}} \\
    &= R_{m'} \left( \ket{s^{(m')}} \oplus \sum_{j=0}^{m-1} \ket{j} \ket{e_j^{(m')}} \oplus \sum_{j=0}^{m-1} \ket{j}\ket{r_j^{(m')}}\right). 
\end{split}
\end{equation}
Since the operator $R_{m'}$, which is defined by Eq. (\ref{eq:m_step_R_j}), nontrivially transforms only $\ket{s^{(m')}}$, $\ket{e_{m'}^{(m')}}=0$, and $\ket{r_{m'}^{(m')}}=\rho^{-m'}O\ket{r_{m'}}$, we have
\begin{equation}\label{eq:R_action_m_step}
\begin{split}
    & \ket{s^{(m'+1)}} \oplus \ket{e_{m'}^{(m'+1)}} \oplus \ket{r_{m'}^{(m'+1)}} \\
    &= R \left( \ket{s^{(m')}} \oplus 0 \oplus \rho^{-m'}O\ket{r_{m'}} \right).
\end{split}
\end{equation}
We also have $\ket{e_j^{(m')}} = \ket{e_j^{(j+1)}}$ and $\ket{r_j^{(m')}} = \ket{r_j^{(j+1)}}$ for any $j$, $m'$ such that $j+1 \leq m' \leq m$, since they are invariant under the operations, $R_{j+1},\cdots,R_{m-1}$.
From the unitarity of $R$ and $O$, both sides of Eq. (\ref{eq:R_action_m_step}) share the same norm, which leads to the relation,
\begin{equation}\label{eq:norm_preserve}
\begin{split}
    & \norm{\ket{r_{m'}}}^2 - \rho^{2m'}  \|\ket{r_{m'}^{(m)}}\|^2 \\
    &= \rho^{2m'} \left( \|\ket{s^{(m'+1)}}\|^2 - \|\ket{s^{(m')}}\|^2+ \|\ket{e_{m'}^{(m)}}\|^2 \right).
\end{split}
\end{equation}
We calculate the summation over $m'=0,\cdots,m-1$, and the left-hand side is equal to $\norm{\ket{r}}^2-\norm{MD_mM^{-1}\ket{r}}^2$ due to Eq. (\ref{eq:D_m_private_output}).
We obtain the relation,
\begin{equation}\label{eq:loss_MDM}
\begin{split}
    & \norm{\ket{r}}^2 -\norm{MD_mM^{-1}\ket{r}}^2 \\
    &= \sum_{m'=0}^{m-1} \rho^{2m'} \norm{\ket{s^{(m'+1)}}}^2 - \rho^2 \sum_{m'=1}^{m-1} \rho^{2(m'-1)} \norm{\ket{s^{(m')}}}^2 \\
    & \qquad \qquad + \sum_{m'=0}^{m-1} \rho^{2m'} \norm{\ket{e_{m'}^{(m)}}}^2\\
    &\geq (1-\rho^2) \sum_{m'=0}^{m-1} \rho^{2m'} \norm{\ket{s^{(m'+1)}}}^2 +\sum_{m'=0}^{m-1} \rho^{2m'} \norm{\ket{e_{m'}^{(m)}}}^2.
\end{split}
\end{equation}

We next consider the left-hand sides of Eq. (\ref{eq:loss_HC}).
We substitute the elements of $R$ by Eq. (\ref{eq:F_and_R}) into Eq. (\ref{eq:R_action_m_step}).
This leads to the relations,
\begin{equation}
\begin{split}
    & \ket{s^{(j+1)}} \oplus \ket{e_j^{(m)}}\\
    &\quad = (2\tilde{F}-I) (\ket{s^{(j)}} \oplus 0)- 2\ii \tilde{F} F^\dagger \rho^{-j} O \ket{r_j}, \\
    & \ket{r_j^{(m)}} = 2F\tilde{F}(\ket
{s^{(j)}} \oplus 0) +\ii (1-2F \tilde{F} F^\dagger) \rho^{-j} O \ket{r_j}.
    \end{split}
\end{equation}
Multiplying by $F$ from the left and adding $F(\ket{s^{(j)}} \oplus 0)$ to the first equation, we arrive at
\begin{equation}
\begin{split}
    & F((\ket{s^{(j+1)}}+\ket{s^{(j)}})\oplus \ket{e_j^{(m)}}) \\
    &= 2F\tilde{F}(\ket{s^{(j)}} \oplus 0) -2iF \tilde{F} F^\dagger \rho^{-j} O \ket{r_j} \\
    &= \ket{r_j^{(m)}} - \ii \rho^{-j} O \ket{r_j}.
\end{split}
\end{equation}
This leads to the relation,
\begin{equation}
\begin{split}
   &(I_m \otimes \ii O-MD_m M^{-1})\ket{r} \\
   &= - \sum_{j=0}^{m-1} \rho^j \ket{j} F((\ket{s^{(j+1)}}+\ket{s^{(j)}})\oplus \ket{e_j^{(m)}}).
\end{split}
\end{equation}
We multiply by the projections $(I_m \otimes \Pi_H)$ or $(I_m \otimes \Pi_C)$ from the left.
In the former case, we have the relation $\Pi_H F = \begin{pmatrix}
    \sqrt{\alpha_H \tau/2} \ket{+} \otimes P_H & 0
\end{pmatrix}$, owing to Eq. (\ref{eq:F_and_R}).
We use the relation $\norm{\ket{x}+\ket{y}}^2 \leq (1+\rho)\norm{\ket{x}}^2 + (1+\rho^{-1}) \norm{\ket{y}}^2$ for $\rho >0$, which immediately follows from the Cauchy-Schwarz inequality, and this results in 
\begin{equation}
\begin{split}
    & \norm{(I_m \otimes \Pi_H)(I_m \otimes \ii O-MD_m M^{-1})\ket{r}}^2 \\
    &= \frac{\alpha_H \tau}{2}\sum_{j=0}^{m-1} \rho^{2j} \norm{\ket{s^{(j+1)}}+\ket{s^{(j)}}}^2 \\
    &\leq \frac{\alpha_H \tau}{2}\sum_{j=0}^{m-1} \rho^{2j} \left\{ (1+\rho) \norm{\ket{s^{(j+1)}}}^2 + (1+\rho^{-1}) \norm{\ket{s^{(j)}}}^2\right\} \\
    &\leq \frac{\alpha_H \tau}{2} \{(1+\rho)+\rho^2(1+\rho^{-1})\} \sum_{j=0}^{m-1} \rho^{2j} \norm{\ket{s^{(j+1)}}}^2 \\
    &\leq \beta_H \left( \norm{\ket{r}}^2-\norm{MD_mM^{-1}\ket{r}}^2\right).
\end{split}
\end{equation}
We use Eq. (\ref{eq:loss_MDM}) in the last inequality, and this completes the proof of Eq. (\ref{eq:loss_HC}) for the Hamiltonian part $H$.
The counterpart for the projection $\Pi_C$ is straightforward.
We use the relation, $\Pi_C F = \begin{pmatrix}
    \alpha_C \sqrt{\tau/ (2r_c)} \ket{0} \otimes P_C & \sqrt{r_c} \ket{1} \otimes P_C
\end{pmatrix}$, and the two components are orthogonal.
We obtain an upper bound,
\begin{equation}
\begin{split}
    &\norm{(I_m \otimes \Pi_C)(I_m \otimes iO-MD_m M^{-1})\ket{r}}^2 \\
    &= \frac{\alpha_C^2\tau}{2r_c} \sum_{j=0}^{m-1} \rho^{2j} \norm{\ket{s^{(j+1)}}+\ket{s^{(j)}}}^2 + r_c \sum_{j=0}^{m-1} \rho^{2j} \norm{\ket{e_j^{(m)}}}^2 \\
    &\leq \beta_C \left[ (1-\rho^2) \sum_{j=0}^{m-1} \rho^{2j} \norm{\ket{s^{(j+1)}}}^2 +\sum_{j=0}^{m-1} \rho^{2j} \norm{\ket{e_{j}^{(m)}}}^2 \right].
\end{split}
\end{equation}
We again use the relation in Eq. (\ref{eq:loss_MDM}), which leads to the second inequality in Eq. (\ref{eq:loss_HC}).
This completes the proof of Lemma \ref{lem:loss-inequality-step2}.
\end{proof}

Lemma \ref{lem:loss-inequality-step2} essentially comes from the unitarity of the transducer, which preserves the norm, as we calculate in Eq. (\ref{eq:norm_preserve}).
The matrix $M$ with the free parameter $\rho$ is introduced just for the proof, and it will be fixed later.
The private block $\wh{D}_m$ of the transducer $\wh{S}_m$ is related to the private block $D_m$ of the transducer $S_m$ by Eq. (\ref{eq:D_m_hat_relation}).
We can prove inequalities similar to those in Lemma \ref{lem:loss-inequality-step2} also for $\wh{D}_m$, as described in the following corollary.

\begin{corollary} \label{lem:loss-step3-transducer}
For a given $\rho \in (0,1)$, we consider a matrix $\wh{M}$ on the space $\wh{\calH}_\mr{priv}^m$ [Eq. (\ref{eq:transducer-space-m-separate})], defined by
\begin{equation}\label{eq:hat_M}
\begin{aligned}
    \wh{M} &= \left[ I_{d_H} \otimes \left( \sum_{j=0}^{m-1} \rho^j \ket{j}\bra{j} \right) \otimes I_{H} \right] \\
    &\qquad\oplus \left[ I_{d_C} \otimes \left( \sum_{j=0}^{m-1} \rho^j \ket{j}\bra{j} \right) \otimes I_{C} \right].
\end{aligned}
\end{equation}
For any vector $\ket{\hat{r}} \in \wh{\calH}_\mr{priv}^m$, the following inequalities are satisfied:
\begin{equation}\label{eq:loss_inequality_hat}
\begin{aligned}    
    & \norm{\wh{\Pi}_H (\ii \wh{O}_H - \wh{M} (\wh{D}_m)^{d_H}  \wh{M}^{-1})\ket{\hat{r}}}^2 \\
    &\qquad \leq \beta_H \left( \norm{\ket{\wh{r}}}^2 - \|\wh{M}(\wh{D}_m)^{d_H} \wh{M}^{-1} \ket{\wh{r}}\|^2 \right), \\
    & \norm{\wh{\Pi}_C(\ii \wh{O}_C - \wh{M} (\wh{D}_m)^{d_C} \wh{M}^{-1})\ket{\hat{r}}}^2 \\
    &\qquad \leq \beta_C \left( \norm{\ket{\hat{r}}}^2 - \|\wh{M}(\wh{D}_m)^{d_C} \wh{M}^{-1} \ket{\hat{r}}\|^2 \right),
\end{aligned}
\end{equation}
where $\wh{O}_H$ and $\wh{O}_C$ are respectively defined by 
\begin{equation}
\begin{aligned}
    \wh{O}_H &=  (I_{d_H} \otimes I_m \otimes O_H) \oplus (I_{d_C} \otimes I_m \otimes I_{C}), \\
    \wh{O}_C &= (I_{d_H} \otimes I_m \otimes I_H) \oplus (I_{d_C} \otimes I_m \otimes O_C).
\end{aligned}
\end{equation}
The operators $\wh{\Pi}_H$ and $\wh{\Pi}_C$ are projections given by $\wh{\Pi}_H = (I_{d_H} \otimes I_m \otimes I_H) \oplus 0$ and $\wh{\Pi}_C = 0 \oplus (I_{d_C} \otimes I_m \otimes I_C)$.
\end{corollary}

The above corollary is a counterpart of Lemma \ref{lem:loss-inequality-step2} for $\wh{D}_m$, and follows from Lemma \ref{lem:loss-inequality-step2} using the relation in Eq. (\ref{eq:D_m_hat_relation}).
We provide its detailed proof in Appendix \ref{appex:loss_inequality}, and proceed to the proof of Lemma \ref{lem:poly_norm_bound}, which is the central result in this section, as follows.

\textit{Proof of Lemma \ref{lem:poly_norm_bound}.}
We first prove Eq. (\ref{eq:LCU_coefficients}), which is related to the coefficients $\{\lambda_q\}$.
The summation of the coefficients for the polynomial $\Phi_Q(x)=\sum_q \lambda_q x^q$ is given by $\Phi_Q(1)=\sum_q \lambda_q$.
It is easy to check $\Phi_Q(1)=1$ from Eq. (\ref{eq:poly_LCU}).
Since each $\lambda_q$ is non-negative by definition, the weighted summation in Eq. (\ref{eq:LCU_coefficients}) is calculated as
\begin{equation}
\begin{split}
\sum_{q=0}^Q |\lambda_q| \left( \frac{Q+q}Q + \frac{q}Q \right) &= \sum_{q=0}^{Q} \lambda_q + \frac2Q \sum_{q=0}^Q q \lambda_q \\
&= 1 + \frac2Q \Phi'(1). 
\end{split}
\end{equation}
Since we have $\Phi'(1)=d_Hq_H+d_Cq_C=Q/2$, we complete the proof of Eq. (\ref{eq:poly_coefficients}).

We next consider the upper bound on the norm, $\|\Phi_Q(\wh{D}_m)\|$.
We define the matrix $\wh{M}$ by Eq. (\ref{eq:hat_M}), introducing a free parameter $\rho \in (0,1)$.
Since we have the relation,
\begin{equation}\label{eq:poly_bound_by_M}
\begin{split}
    \|\Phi_Q(\wh{D}_m)\| &\leq \|\wh{M}^{-1}\| \|\Phi_Q(\wh{M}\wh{D}_m \wh{M}^{-1})\| \|\wh{M}\| \\
    &= \rho^{-(m-1)} \|\Phi_Q(\wh{M}\wh{D}_m \wh{M}^{-1})\|,
\end{split}
\end{equation}
we evaluate the norm $\|\Phi_Q(\wh{M}\wh{D}_m \wh{M}^{-1})\|$ instead.
We denote the polynomial $\Phi_Q(x)$ in Eq. (\ref{eq:poly_LCU}) as $\Phi_{q_H,q_C}(x)$, explicitly writing the integers $q_H$ and $q_C$.
We first focus on the simplest matrix polynomial $\Phi_{1,0}(\wh{M}\wh{D}_m \wh{M}^{-1})= \wh{M}\{1+(\wh{D}_m)^{2d_H}\} \wh{M}^{-1}/2$.
Using the relation $(\ii \wh{O}_H)^2 = - I$, we have
\begin{equation}
\begin{aligned}
    &\Phi_{1,0}(\wh{M}\wh{D}_m \wh{M}^{-1}) \\
    &= \frac12 \{ \wh{M} (\wh{D}_m)^{d_H} \wh{M}^{-1} - \ii \wh{O}_H \} \wh{M} (\wh{D}_m)^{d_H} \wh{M}^{-1}  \\
    &\qquad+ \frac12 \ii \wh{O}_H \{ \wh{M} (\wh{D}_m)^{d_H} \wh{M}^{-1} - \ii \wh{O}_H\}.
\end{aligned}
\end{equation}
Since $\wh{\Pi}_H$ commutes with $\wh{O}_H$ by their definitions, we obtain
\begin{equation}
\begin{aligned}
    &\norm{\wh{\Pi}_H \Phi_{1,0}(\wh{M}\wh{D}_m \wh{M}^{-1})\ket{\hat{r}}}^2 \\
    &\leq \frac12 \norm{\wh{\Pi}_H (\wh{M} (\wh{D}_m)^{d_H} \wh{M}^{-1} - \ii \wh{O}_H)\wh{M} (\wh{D}_m)^{d_H} \wh{M}^{-1} \ket{\hat{r}}}^2 \\
    &\qquad + \frac12 \norm{\wh{\Pi}_H \{ \wh{M} (\wh{D}_m)^{d_H} \wh{M}^{-1} - \ii \wh{O}_H\} \ket{\hat{r}}}^2,
\end{aligned}
\end{equation}
for any state $\ket{\hat{r}} \in \wh{\calH}_\mr{priv}^m$.
We use the relation $\norm{\ket{u}+\ket{v}}^2 \leq 2\norm{\ket{u}}^2 + 2\norm{\ket{v}}^2$ for any vectors $\ket{u}, \ket{v}$ in the above.
We next apply Corollary \ref{lem:loss-step3-transducer} for $ \wh{M} (\wh{D}_m)^{d_H} \wh{M}^{-1} \ket{\hat{r}}$ and $\ket{\hat{r}}$ to the two terms in the right-hand side.
This leads to the relation,
\begin{equation}
\begin{split}
    &\norm{\wh{\Pi}_H \Phi_{1,0}(\wh{M}\wh{D}_m \wh{M}^{-1})\ket{\hat{r}}}^2 \\
    &\quad \leq \frac{\beta_H}2 \left( \norm{\ket{\hat{r}}}^2  - \norm{\wh{M}(\wh{D}_m)^{2d_H} \wh{M}^{-1} \ket{\hat{r}}}^2\right) \\
    &\quad \leq \beta_H \left( \norm{\ket{\hat{r}}}^2-\norm{ \Phi_{1,0}(\wh{M}\wh{D}_m \wh{M}^{-1})\ket{\hat{r}}}^2\right),
\end{split}
\end{equation}
where we again use the relation $\norm{\ket{u}+\ket{v}}^2 \leq 2\norm{\ket{u}}^2 + 2\norm{\ket{v}}^2$ for the last line to evaluate $\| \Phi_{1,0}(\wh{M}\wh{D}_m \wh{M}^{-1})\ket{\hat{r}} \|^2$.
The same calculation holds for $\wh{\Pi}_C \Phi_{0,1}(\wh{M}\wh{D}_m \wh{M}^{-1})\ket{\hat{r}}$.
As a result, the inequality,
\begin{equation}
\begin{aligned}
    &\norm{\wh{\Pi}_C \Phi_{0,1}(\wh{M}\wh{D}_m \wh{M}^{-1})\ket{\hat{r}}}^2 \\
    &\quad \leq \beta_C \left( \norm{\ket{\hat{r}}}^2 - \norm{\Phi_{0,1}(\wh{M}\wh{D}_m \wh{M}^{-1})\ket{\hat{r}}}^2\right),
\end{aligned}
\end{equation}
is also satisfied.

We next consider generic integers $q_H$ and $q_C$.
We use the relation $\wh{\Pi}_H + \wh{\Pi}_C = I$, and then we employ Eq. (\ref{eq:loss_HC}) with the input states $\Phi_{q_H-1,q_C}(\wh{M}\wh{D}_m \wh{M}^{-1})\ket{\hat{r}}$ and $\Phi_{q_H,q_C-1}(\wh{M}\wh{D}_m \wh{M}^{-1})\ket{\hat{r}}$. 
Let $\phi_{q_H,q_C}$ denote the quantity $\| \Phi_{q_H,q_C}(\wh{M}\wh{D}_m\wh{M}^{-1})\ket{\hat{r}}\|^2$.
The above calculation leads to the inequality,
\begin{equation}
\begin{aligned}
    \phi_{q_H,q_C} &\leq \beta_H (\phi_{q_H-1,q_C}- \phi_{q_H,q_C}) \\
    & \qquad + \beta_C (\phi_{q_H,q_C-1}-\phi_{q_H,q_C}).
\end{aligned}
\end{equation}
This is equivalent to the recursive relation $\phi_{q_H,q_C} \leq (\beta_H \phi_{q_H-1,q_C}+ \beta_C \phi_{q_H,q_C-1})/(1+\beta_H+\beta_C)$, which is valid for $q_H,q_C \geq 1$.
We also have the initial conditions $\phi_{q_H,0} \leq \norm{\ket{\hat{r}}}^2$ and $\phi_{0,q_C} \leq \norm{\ket{\hat{r}}}^2$ owing to the relations $\|\wh{M}(\wh{D}_m)^{d_H} \wh{M}^{-1} \ket{\hat{r}}\| \leq \|\ket{\hat{r}}\|$ and $\|\wh{M}(\wh{D}_m)^{d_C} \wh{M}^{-1} \ket{\hat{r}}\| \leq \|\ket{\hat{r}}\|$, which come from Eq. (\ref{eq:loss_inequality_hat}).
We can prove by induction that they lead to the inequality, $\phi_{q_H,q_C} \leq [(1+\beta_H^{-1})^{-q_H}+(1+\beta_C^{-1})^{-q_C}] \norm{\ket{\hat{r}}}^2$, for $q_H, q_C \geq 0$.
This means that the operator norm of $\Phi_Q(\wh{M}\wh{D}_m \wh{M}^{-1})$ is bounded by
\begin{equation}
\norm{\Phi_Q(\wh{M}\wh{D}_m \wh{M}^{-1})} \leq \sqrt{\left( 1+ \beta_H^{-1}\right)^{-q_H} + \left( 1+ \beta_C^{-1}\right)^{-q_C}}.
\end{equation}
Finally, combining this relation with Eq. (\ref{eq:poly_bound_by_M}), we complete the proof of Eq. (\ref{eq:poly_bound}).

\subsection{Query complexity of block-encoding}\label{subsec:query_complexity_block_encoding}
In this section, we give the query complexities for constructing the block-encoding of $e^{-At}$.
As we discussed for Lemma \ref{lem:block_encoding_by_LCU} in Section \ref{subsec:outline_block_encoding}, it can be realized by the linear combination, $V_Q^\mr{LCU}[\wh{S}_m]$, defined by Eq. (\ref{eq:V_q_LCU}), with amplitude amplification.
The remaining task for determining the query complexities is to guarantee the error $\varepsilon$ based on the error bound by Lemma \ref{lem:poly_norm_bound} in Section \ref{subsec:bounding_lcu_error}, which results in the following theorem.

\begin{theorem}[Query complexities for block-encoding] \label{theorem:main_block_encoding}
Suppose $\varepsilon \in (0,1/10)$.
We assume access to an $(\alpha_H, a)$-block-encoding $U_H$ of $H$ and a $(\alpha_C, a)$-block-encoding $U_C$ of $C$. 
Then, a $(1,a')$-block-encoding of $e^{-At}$ within an error $\varepsilon$ as in Eq. (\ref{eq:block_encoding_evolution}) can be implemented by an algorithm with the query complexities $Q_H$ of $U_H$ and $Q_C$ of $U_C$ given by
\begin{equation}\label{eq:queries_block_encoding_evolution}
\begin{aligned}
    Q_H &\in \mathcal{O}\left(\alpha_Ht + \frac{\log(1/\varepsilon)}{\log(e + \frac{\log(1/\varepsilon)}{\alpha_H t})}
    \right), \\
    Q_C &\in \mathcal{O} \left(\alpha_C\sqrt{t\log(1/\varepsilon)} + \frac{\log(1/\varepsilon)}{\log(e + \frac{\log(1/\varepsilon)}{\alpha_C^2 t})}
    \right).
\end{aligned}
\end{equation}
The number of ancilla qubits $a'$ can be $a' \in a+\order{\log(\alpha_Ht)+\log(\alpha_C\sqrt{t})+\log(1/\varepsilon)}$. 
\end{theorem}
\begin{proof}
The algorithm is constructed in Section \ref{subsec:outline_block_encoding}.
To guarantee the error $\varepsilon$ as in Eq. (\ref{eq:block_encoding_evolution}), it is sufficient to satisfy
\begin{equation}\label{eq:cayley_tr_demand}
    \norm{(V_{\frac{\tau}2 A})^m - e^{-At}} \leq \frac{\varepsilon}2
\end{equation}
and
\begin{equation}\label{eq:lcu_error_demand}
    \norm{P_{\mr{pub},d}^\dagger V_Q^\mr{LCU} [\wh{S}_m] P_{\mr{pub},d} - V_m} \leq \frac{\varepsilon}4.
\end{equation}
The latter requirement comes from the amplitude amplification $V_Q^\mr{LCU} [\wh{S}_m]$.
By Lemma \ref{lem:poly_norm_bound}, we can implement a block-encoding of $V_Q^\mr{LCU}[\wh{S}_m]$ with normalization factor $\Lambda=2$.
Since the target public map $V_m$ is unitary, a single round of oblivious amplitude amplification \cite{Berry_2015} triples the query complexity and at most doubles the approximation error.
Restricting the resulting block to the system subspace and using Eq. (\ref{eq:V_m_restriction}), we obtain a block-encoding of $e^{-At}$ with error at most $\varepsilon/2+2\times \varepsilon/4 =\varepsilon$.

The first condition in Eq. (\ref{eq:cayley_tr_demand}) can be easily satisfied based on Lemma \ref{lem:cayley-transformation-error}, giving the error bound of the Cayley transformation.
It is sufficient to demand $(\|A\|t)^3/(12m^2) \leq \varepsilon/2$, which yields the relation,
\begin{equation}\label{eq:m_demand}
    m \geq \sqrt{\frac{(\|A\|t)^3}{6\varepsilon}}.
\end{equation}
The second condition in Eq. (\ref{eq:lcu_error_demand}) can be discussed based on Lemma \ref{lem:block_encoding_by_LCU} and Lemma \ref{lem:poly_norm_bound}, which respectively give the error bounds of the transducer-based approach with LCU and the polynomial used in it.
It is sufficient to choose the parameters so that
\begin{equation}\label{eq:norm_bound_demand}
    \frac{2\|\wh{\Gamma}_m\|^2}Q\rho^{-m+1} \sqrt{\left(1+\beta_H^{-1}\right)^{-q_H}+\left( 1+\beta_C^{-1}\right)^{-q_C}} \leq \frac{\varepsilon}4
\end{equation}
can be satisfied.
Let us first set $m$ by
\begin{equation}
    m = \left\lceil \max \left\{ \sqrt{\frac{(\alpha_Ht+\alpha_C^2t)^3}{6\varepsilon}}, \frac{L_\varepsilon^2}{4}\right\} \right\rceil, \quad L_\varepsilon = \log (1/\varepsilon),
\end{equation}
which automatically satisfies Eq. (\ref{eq:m_demand}) due to the relation $\norm{A} \leq \alpha_H + \alpha_C^2$.
Since it implies $0 < L_\varepsilon/(2m) < 1$ for $\varepsilon \in (0,1/10)$, we can choose the free parameter $\rho \in (0,1)$ in Lemma \ref{lem:poly_norm_bound} by 
\begin{equation}\label{eq:rho_choice}
    \rho = \frac{1 - L_\varepsilon/(2m)}{1+L_\varepsilon/(2m)}.
\end{equation}
This leads to an upper bound on $\rho^{-m+1}$, appearing in Eq. (\ref{eq:norm_bound_demand}), as follows,
\begin{equation}\label{eq:rho_m-1}
\begin{split}
    \rho^{-m+1} &\leq \exp\left[ (m-1) \frac{L_\varepsilon/m}{1-L_\varepsilon^2/(2m)^2}\right] \\
    &\leq e^{L_\varepsilon} = \frac1{\varepsilon}.
\end{split}
\end{equation}
We use $(1-x)/(1+x) \geq \exp (-2x/(1-x^2))$ ($x \in (0,1)$) for the first inequality and $0 < L_\varepsilon^2/(2m)^2 \leq 1/m$ for the second inequality.
Substituting Eq. (\ref{eq:rho_choice}) into the expressions of $\beta_H$ and $\beta_C$ by Eq. (\ref{eq:beta_coefficients}), we also obtain
\begin{equation}\label{eq:beta_result}
    \beta_H = \frac{\alpha_Ht}{L_\varepsilon}, \quad \beta_C = \max \left\{ \frac{\alpha_C^2t}{L_\varepsilon r_c}, r_c\right\},
\end{equation}
where we use $t=m\tau$.

We next give the choice of the integers $q_H$ and $q_C$ sufficient to satisfy Eq. (\ref{eq:norm_bound_demand}) by
\begin{equation}\label{eq:q_H_q_C_choice}
    q_H = \left\lceil \frac{\log (8/\varepsilon^4)}{\log (1+\beta_H^{-1})}\right\rceil, \quad q_C = \left\lceil \frac{\log (8/\varepsilon^4)}{\log (1+\beta_C^{-1})}\right\rceil,
\end{equation}
which can be confirmed as follows.
The above choice immediately implies the relations, $(1+\beta_H^{-1})^{-q_H} \leq \varepsilon^4/8$ and $(1+\beta_C^{-1})^{-q_C} \leq \varepsilon^4/8$.
Combining them with Eq. (\ref{eq:rho_m-1}) results in
\begin{equation}
\begin{split}
    [\text{l.h.s. of Eq. (\ref{eq:norm_bound_demand})}] \leq \frac{\|\wh{\Gamma}_m\|^2}Q \varepsilon \leq \frac{d_H\beta_H L_\varepsilon + d_C\beta_C L_\varepsilon}{d_Hq_H+d_Cq_C} \varepsilon.
\end{split}
\end{equation}
For the second inequality, we use the upper bound on $\|\wh{\Gamma}_m\|^2$ by Eq. (\ref{eq:Gamma_m_hat_bound}) and the degree $Q = 2 d_Hq_H+2d_Cq_C \geq 2q_H+2q_C$ for $d_H,d_C \in \bbN$.
Using $\log (1+x) \leq x$ for $x >0$, the choice by Eq. (\ref{eq:q_H_q_C_choice}) also implies $q_H \geq \beta_H \log (8/\varepsilon^4) \geq 4\beta_HL_\varepsilon$ and $q_C \geq 4\beta_CL_\varepsilon$.
As a result, the inequality Eq. (\ref{eq:norm_bound_demand}) is satisfied under the choice by Eq. (\ref{eq:q_H_q_C_choice}).

Let us determine the query complexities $Q_H$ and $Q_C$ by setting the integers $d_H$ and $d_C$.
We control the ratio of $d_H$ to $d_C$ depending on the relation between $\alpha_Ht$ and $\alpha_C^2t/r_c+r_c$, as we do for the protocol without LCU in Eq. (\ref{eq:d_H_d_C_ratio}).
To be precise, we set them by
\begin{equation}
    d_H = \left\lceil \frac{q_H+q_C}{q_H}\right\rceil, \quad d_C = \left\lceil \frac{q_H+q_C}{q_C}\right\rceil.
\end{equation}
The query complexity in the block-encoding $U_H$ amounts to $\order{Q/d_H}$ according to Lemma \ref{lem:block_encoding_by_LCU}, which leads to the scaling,
\begin{equation}\label{eq:query-complexity-naive}
\begin{split}
    Q_H &\in \order{\frac{d_Hq_H+q_Cd_C}{d_H}} \subset \order{\frac{L_\varepsilon}{\log(1+\beta_H^{-1})}}.
\end{split}
\end{equation}
The same calculation also applies to $Q_C$, resulting in $Q_C \in \mcl{O}(L_\varepsilon/\log(1+\beta_C^{-1}))$.
To evaluate their dependency on the parameters, we use the relation,
\begin{equation}
    \frac12 \leq \left( \frac1{x^s} + \frac1{\log (e+x)}\right) \log (1+x^s) \leq 2,
\end{equation}
for any $x >0$ and $s \in \{1/2,1\}$, which is confirmed by some elementary calculation as shown in Appendix \ref{appex:query-rewriting}.
This leads to $Q_H \in \mcl{O}(\beta_HL_\varepsilon+L_\varepsilon/\log(e+\beta_H^{-1}))$, which completes the proof of the scaling for $Q_H$ in Eq. (\ref{eq:queries_block_encoding_evolution}) by substituting $\beta_H=\alpha_Ht/L_\varepsilon$ [Eq. (\ref{eq:beta_result})].
Similarly, we also have the scaling $Q_C \in \mcl{O}(\beta_CL_\varepsilon+L_\varepsilon/\log(e+\beta_C^{-1}))$.
We then determine the free parameter $r_c$ by
\begin{equation}
    r_c = \alpha_C\sqrt{\frac{t}{\log(1/\varepsilon)}},
\end{equation}
so that the factor $\beta_C$ by Eq. (\ref{eq:beta_result}) can be minimized.
This proves the query complexity $Q_C$ given by Eq. (\ref{eq:queries_block_encoding_evolution}).

We finally discuss the number of ancilla qubits $a'$.
We first need $a$ qubits for the block-encodings $U_H$ and $U_C$.
In the transducer approach, we use $\order{\log m + \log d_H + \log d_C}$ additional qubits to reproduce the Hilbert space $\wh{\calH}_\mr{pub}^m \oplus \wh{\calH}_\mr{priv}^m$ given by Eq. (\ref{eq:transducer-space-m-separate}).
The number of ancilla qubits to implement the LCU is given by $\order{\log Q} = \order{\log(d_Hq_H+d_Cq_C)}$ according to Lemma \ref{lem:block_encoding_by_LCU}.
Therefore, the number of ancilla qubits in total amounts to
\begin{equation}
\begin{split}
    a' &\in a + \order{\log m + \log d_H + \log d_C + \log q_H + \log q_C} \\
    &\subset a + \order{\log(\alpha_Ht)+\log(\alpha_C\sqrt{t})+\log(1/\varepsilon)}.
\end{split}
\end{equation}
This completes the proof of Theorem \ref{theorem:main_block_encoding}.
\end{proof}

\section{Query complexity of state preparation with amplitude amplification}\label{sec:state_preparation}
In this section, we provide an algorithm for the solution state preparation, which uses the block-encoding circuit of the transducer $\wh{S}_m$ in Theorem~\ref{theorem:main_block_encoding}. We first describe our algorithm and then claim the result as a theorem.

\subsection{Algorithm}
We describe the algorithm to prepare the solution state of a linear ODE. This algorithm gradually decreases the error of the induced public map of the transducer implementation $V_q[\wh{S}_m]$ by adding a compensation term and applying amplitude amplification. Repeating these two processes enables us to use block-encodings that require a larger number of queries less frequently. 
Define the operators $X_q$ and $G$ as
\begin{equation}
    X_q = \frac{1}{\sqrt{q}} \wh{\Gamma}_m J_S, \quad G = \frac{1}{q} \sum_{j=0}^{q-1} \wh{D}_m^j,
\end{equation}
where $J_S: \mcl{H}_{S} \to \wh{\mcl{H}}^m_{\text{pub}}$ is an embedding map, i.e., $J_S\ket{s} = \ket{s}\oplus 0$ for $\ket{s} \in \calH_S$.  
Our algorithm uses several additional block-encodings, whose basic ingredient is the following block-encoding obtained by the transducer implementation $V_q[\wh{S}_m]$.
\begin{lemma} \label{lem:state-prep-transducer-block-enc}
    With the transducer implementation $V_q[\wh{S}_m]$, the following block-encoding can be obtained.
    \begin{equation} \label{eq:ut-block-from-transducer-implemntation}
\begin{aligned}
    &(\bra{0}_\text{clock} \otimes J_S^\dagger \oplus I_\text{priv})V_q[\wh{S}_m](\ket{0}_\text{clock} \otimes J_S \oplus I_\text{priv}) \\ &= \begin{pmatrix}
        J_S^\dagger \widetilde{V}_q J_S & Y_q \\  (I - \wh{D}_m^q) X_q & \widehat{D}_m^q
    \end{pmatrix},
\end{aligned}
\end{equation}
where $\widetilde{V}_q$ denotes the block of $V_q[\wh{S}_m]$ from $\ket{0}_{\text{clock}}\otimes \hat{\calH}_{\text{pub}}^m$ to itself, $\wh{D}_m = \wh{S}_m|_{\wh{\mcl{H}}_\text{priv}^m}$ is the private block and the operator $Y_q$ satisfies $\|Y_q\| \le 1$.
\end{lemma}
\begin{proof}
    Let $\widetilde{V}_q$ denote the induced public map of $V_q[\wh{S}_m]$ when the initial public environment state and the initial private state are set to $0$. 
For $q\geq 1$, the block-matrix representation of $V_q[\widehat{S}_m]: \mathbb{C}^q \otimes \widehat{\mcl{H}}^m_{\text{pub}} \oplus \wh{\mcl{H}}_{\text{priv}}^m \to \mathbb{C}^q \otimes \widehat{\mcl{H}}^m_{\text{pub}} \oplus \wh{\mcl{H}}_{\text{priv}}^m$ is given by 
\begin{equation}
    V_q[\widehat{S}_m] = \begin{pmatrix}
        T & * \\
        * & \widehat{D}_m^q
    \end{pmatrix}, 
\end{equation}
where the public block $T$ satisfies
\begin{equation}
    \quad (\bra{0}_\text{clock} \otimes I_S) J_S^\dagger TJ_S (\ket{0}_\text{clock} \otimes I_S) = J_S^\dagger \widetilde{V}_q J_S.
\end{equation}
It holds because the public-to-public block is the induced public operator $\widetilde{V}_q$ by definition and the private-to-private block can be determined by calculating the output of the input state where the input public state is $0 \in \mathbb{C}^q \otimes \wh{\mcl{H}}_m$. Since $V_q[\widehat{S}_m]$ is equivalent to the composition of $\widehat{S}_m$, with different clock states at each step, the private block does not have back action from the public state, and thus the private block is just $\widehat{D}_m^q$. A more direct derivation is also possible by following the calculation in Appendix~\ref{appex:implementation-without-catalyst}.  

We can further determine the explicit form of the left-bottom block by restricting the public space to the public system $\mcl{H}_S$ and selecting the clock register $\ket{0}_\text{clock}$. 
We use the standard property of the transducer~\cite{Belovs_2024}:
\begin{equation}
    V_q[\widehat{S}_m] \begin{pmatrix}
        \ket{0}_{\text{clock}} \otimes \ket{u} \\
        \wh{\Gamma}_m \ket{u} / \sqrt{q}
    \end{pmatrix}
    = \begin{pmatrix}
        \ket{0}_{\text{clock}} \otimes \wh{V}_m \ket{u} \\
        \wh{\Gamma}_m \ket{u} / \sqrt{q}
    \end{pmatrix},
\end{equation}
for any public input state $\ket{u} \in \wh{\mcl{H}}_{\text{pub}}^m$ where $\wh{V}_m = V_m$ is the ideal public map of the transducer $\widehat{S}_m$ or $S_m$. 
Since $J_S\ket{u}$ is also a public state, we have 
\begin{equation}
    V_q[\widehat{S}_m] \begin{pmatrix}
        \ket{0}_{\text{clock}} \otimes J_S\ket{u} \\
        X_q \ket{u}
    \end{pmatrix}
    = \begin{pmatrix}
        \ket{0}_{\text{clock}} \otimes \wh{V}_m J_S \ket{u} \\
        X_q \ket{u}
    \end{pmatrix}.
\end{equation}
Applying $(\bra{0}_\text{clock} \otimes J_S^\dagger) \oplus I_\text{priv}$ from the left gives
\begin{equation} \label{eq:ut-block-matrices}
\begin{aligned}
    &\begin{pmatrix}
        \bra{0}_\text{clock} \otimes J_S^\dagger T J_S & * \\ * & \widehat{D}_m^q
    \end{pmatrix} \begin{pmatrix}
        \ket{0}_{\text{clock}} \otimes \ket{u} \\ X_q \ket{u} 
    \end{pmatrix} \\
    &= \begin{pmatrix}
        J_S^\dagger \widetilde{V}_q J_S & * \\ * & \widehat{D}_m^q
    \end{pmatrix} \begin{pmatrix}
        \ket{u} \\ X_q \ket{u} 
    \end{pmatrix} = \begin{pmatrix}
        J_S^\dagger \widehat{V}_m J_S \ket{u} \\
        X_q \ket{u}
    \end{pmatrix},
\end{aligned}
\end{equation}
for any $\ket{u}$. In particular, let us denote the left-bottom block $*$ as $B_L$ in the second equation above; then the following relation holds. 
\begin{equation}
    B_L \ket{u} + \widehat{D}_m^q X_q \ket{u} = X_q \ket{u},
\end{equation}
which leads to
\begin{equation}
    B_L = \frac{1}{\sqrt{q}} (I - \wh{D}_m^q) \wh{\Gamma}_m J_S.
\end{equation}
We can thus prepare the following block
\begin{equation}
\begin{aligned}
    &(\bra{0}_\text{clock} \otimes J_S^\dagger \oplus I_\text{priv})V_q[\wh{S}_m](\ket{0}_\text{clock} \otimes J_S \oplus I_\text{priv}) \\ &= \begin{pmatrix}
        J_S^\dagger \widetilde{V}_q J_S & Y_q \\  (I - \wh{D}_m^q) X_q & \widehat{D}_m^q
    \end{pmatrix},
\end{aligned}
\end{equation}
from the transducer implementation $V_q[\wh{S}_m]$. Since the above operator is embedded into a unitary, $Y_q$ is an operator satisfying $\|Y_q\| \leq 1$.
\end{proof}

With the block-encoding as shown in Lemma~\ref{lem:state-prep-transducer-block-enc}, by definition of the transducer, its action with the catalytic state gives
\begin{equation}
\begin{aligned}
    \begin{pmatrix}
        J_S^\dagger \widetilde{V}_q J_S & Y_q \\  (I - \wh{D}_m^q) X_q & \widehat{D}_m^q
    \end{pmatrix} \begin{pmatrix}
        \ket{u} \\ X_q \ket{u} 
    \end{pmatrix} = \begin{pmatrix}
        J_S^\dagger \widehat{V}_m J_S \ket{u} \\
        X_q \ket{u}
    \end{pmatrix}
\end{aligned},
\end{equation}
which leads to
\begin{equation}
    J_S^\dagger \widetilde{V}_q J_S + Y_q X_q = J_S^\dagger \widehat{V}_m J_S = J_S^\dagger V_m J_S = \big(V_{\frac{\tau}{2}A}\big)^m.
\end{equation}
It implies that we can apply the ideal operator $J_S^\dagger \wh{V}_m J_S$ if we can additionally add the error term $Y_qX_q$ to the transducer implementation. Since we cannot directly perform $Y_qX_q$, we set our goal to perform it by LCU
\begin{equation} \label{eq:ut-task-goal}
\begin{aligned}
    &J_S^\dagger \widetilde{V}_q J_S + \sum_{j=0}^{p-1} Y_qG^j(I-G)X_q + Y_q G^p\widetilde{X}_q,
\end{aligned}
\end{equation}
where $\widetilde{X}_q$ is an approximate implementation of $X_q$. 
By telescoping, it is equal to
\begin{equation}
\begin{aligned}
    &J_S^\dagger \widetilde{V}_q J_S + Y_q X_q - Y_q G^p (X_q - \widetilde{X}_q) \\
    &= J_S^\dagger \wh{V}_m J_S - Y_q G^p (X_q - \widetilde{X}_q).
\end{aligned}
\end{equation}
Here, since $\|G\| \le 1/16$ holds because $16G$ can be prepared as a block-encoding as Lemma~\ref{lem:ut-component-block-encodings} below shows and $X_q - \widetilde{X}_q$ can be made small enough using $V_q^{\text{LCU}}[\wh{S}_m]$ constructed in Theorem~\ref{theorem:main_block_encoding}, the error term $Y_q G^p (X_q - \widetilde{X}_q)$ can be made small enough.

The outline of the algorithm explained above requires several additional block-encodings.
Based on the block-encoding obtained in Lemma~\ref{lem:state-prep-transducer-block-enc} and the block-encoding $V_q^{\text{LCU}}[\wh{S}_m]$ constructed in Theorem~\ref{theorem:main_block_encoding} with parameters set as
\begin{equation} 
\label{eq:ut-parameters-setting}
\begin{aligned}
 r_c&=\max\{1,\alpha_C\sqrt{t}\},\qquad
 q= d_Hd_C \left\lceil 2^{16}\frac{\max\{{\alpha_H t,r_c\}}}{d_Hd_C}\right\rceil,\\
 d_H&=\left\lceil\frac{r_c}{\max\{1,\alpha_H t\}}\right\rceil,
\quad d_C=\left\lceil\frac{\alpha_H t}{r_c}\right\rceil,
\end{aligned}
\end{equation} 
we claim the following.
\begin{lemma} \label{lem:ut-component-block-encodings}
    With the block-encoding in Eq.~\eqref{eq:ut-block-from-transducer-implemntation} whose parameters are set as in Eq.~\eqref{eq:ut-parameters-setting} and $\mcl{O}(q/d_H)$ queries to oracle $U_H$ and $\mcl{O}(q/d_C)$ queries to $U_C$, one can construct block-encodings of the following operators with normalization factor $1$:
    \begin{equation}
    \begin{aligned}
        &Y_q, \quad (I-G)X_q, 
        \quad 16G.
    \end{aligned}
    \end{equation}
    With the additional help of the block-encoding $V_Q^\text{LCU}[\wh{S}_m]$ whose parameters are also set as in Theorem~\ref{theorem:main_block_encoding}, $\mcl{O}(Q_H)$ queries to $U_H$ and $\mcl{O}(Q_C)$ queries to $U_C$,
    one can construct a block-encoding of $\widetilde{X}_q$ with normalization factor $1$ that satisfies
    \begin{equation}
        \|X_q - \widetilde{X}_q\| \le \frac{\varepsilon}{8},
    \end{equation}
    for the algorithm accuracy $\varepsilon >0$, where $Q_H$ and $Q_C$ denote the query bounds in Theorem~\ref{theorem:main_block_encoding} at precision $\varepsilon/8$. 
\end{lemma}
We defer the proof, including the derivations of each query cost for constructing them, to Appendix~\ref{appex:ut-block-encodings}. The outline of the construction and query costs for these block-encodings are summarized in Table~\ref{tab:correction-queries}. 

\begin{table*}[t]
\caption{Block-encodings for the incremental and final corrections.
Each block has normalization factor one. Query counts are per use,
up to constant factors, and include controlled and inverse calls.
$Q_H$ and $Q_C$ are the query bounds of Theorem~\ref{theorem:main_block_encoding}
at precision $\varepsilon/8$. None of the listed blocks queries $U_\psi$.}
\label{tab:correction-queries}
\small
\setlength{\tabcolsep}{4pt}
\renewcommand{\arraystretch}{1.3}
\begin{ruledtabular}
\begin{tabular}{l p{0.43\textwidth} c c}
Encoded block & Construction & $U_H$ queries & $U_C$ queries \\
\hline
$Y_q$
& \raggedright Select the block of $V_q[\widehat S_m]$ from the
private input to the system output with the clock in $\ket{0}_\text{clock}$.
& $\mcl{O}(q/d_H)$ & $\mcl{O}(q/d_C)$ \\[3pt]

$16G$
& \raggedright Construct unitary dilations based on the inequality in Lemma~\ref{lem:loss-inequality-step2}. Combine their sum by LCU and apply $(I+\mathrm{i}\widehat O_H)/2$ on the left to obtain
$32\widehat\Pi_H G$. Average this block by LCU with $32\widehat\Pi_C G$ obtained analogously.
& $\mcl{O}(q/d_H)$ & $\mcl{O}(q/d_C)$ \\[3pt]

$(I-G)X_q$
& \raggedright Combine the system-to-private blocks of
$V_q[\widehat S_m]$ by LCU with weights
$\sqrt{j/q}/q$ for $1\leq j<q$.
& $\mcl{O}(q/d_H)$ & $\mcl{O}(q/d_C)$ \\[3pt]

$\widetilde X_q$
& \raggedright Reconstruct the system and environment midpoints
using the LCU of Theorem~\ref{theorem:main_block_encoding} before amplification.
Combine the three terms of $F$ by LCU, including the oracle
phases and uniform superpositions over the private copies.
& $\mcl{O}(Q_H)$ & $\mcl{O}(Q_C)$ \\[3pt]
\hline
$Y_q(16G)^j(I-G)X_q$
& \raggedright \emph{Incremental error compensation.} Apply $(I-G)X_q$,
then $j$ copies of $16G$, followed by $Y_q$.
& $\mcl{O}((j+2)q/d_H)$ & $\mcl{O}((j+2)q/d_C)$ \\[3pt]

$Y_q(16G)^j\widetilde X_q$
& \raggedright \emph{Final error compensation.} Apply $\widetilde X_q$,
then $j$ copies of $16G$, followed by $Y_q$.
& $\mcl{O}((j+1)q/d_H+Q_H)$ & $\mcl{O}((j+1)q/d_C+Q_C)$ \\
\end{tabular}
\end{ruledtabular}
\end{table*}

Assuming that the block-encodings listed in Lemma~\ref{lem:ut-component-block-encodings} are available, we can verify the algorithm by following how the state will change while performing error compensation and amplitude amplification. We summarize the result as a lemma.

\begin{lemma} \label{lem:state-prep-correction-and-amp}
    Starting with the initial state given by
    \begin{equation}
    \frac{1}{8} \begin{pmatrix}
        \ket{\psi(0)} \\ \ket{\psi(0)}
    \end{pmatrix} \oplus \ket{\text{failure}},
    \end{equation}
    where $\ket{\text{failure}}$ denotes the unnormalized component flagged as failure, alternating applications of the error compensation operator
    \begin{equation} \label{eq:ut-error-correction-operator}
    \frac{1}{1+4^{-j}} \begin{pmatrix}
        I & 4^{-j} Y_q (16G)^j (I - G) X_q \\
        0 & I/4
    \end{pmatrix},
    \end{equation}
    and one round of amplitude amplification for $j=0,\dots,p-1$ lead to the state
    \begin{equation} \label{eq:ut-state-before-final-correction}
        \frac{1}{8} \prod_{j=1}^p \frac{3-4p_j}{1+4^{-(j-1)}} \begin{pmatrix}
        (J_S^\dagger \wh{V}_m J_S -Y_q G^pX_q)\ket{\psi(0)} \\ 
        (1/4)^p\ket{\psi(0)}
    \end{pmatrix},
    \end{equation}
    as the success state, where $p_j$ denotes the success probability of immediately before the $j$th amplitude amplification and $\hat{V}_m=V_m$ is the public map of $\hat{S}_m$. The initial state preparation uses the oracle $U_\psi$ once, and the error compensation operator can be constructed with the block-encodings $Y_q$, $16G$ and $(I - G)X_q$ listed in Lemma~\ref{lem:ut-component-block-encodings}.
\end{lemma}
\begin{proof}
With the transducer implementation $V_q[\widehat{S}_m]$, we can apply the induced public action to the first register as follows.
\begin{equation}
    \frac{1}{8}\begin{pmatrix}
        J_S^\dagger \widetilde{V}_q J_S \ket{\psi(0)} \\ \ket{\psi(0)} 
    \end{pmatrix} \oplus \ket{\text{failure}}.
\end{equation}
We apply the block matrix given in Eq.~\eqref{eq:ut-error-correction-operator}, which is prepared by LCU of the block encodings
\begin{equation}
    \begin{pmatrix}
        I & \\ & I/4
    \end{pmatrix}, \quad \begin{pmatrix}
        0 & Y_q (16G)^j (I - G) X_q \\
        0 & 0
    \end{pmatrix},
\end{equation}
for $j=0$ to obtain
\begin{equation}
\begin{aligned}
    &\frac{1}{2} \begin{pmatrix}
        I & Y_q (I-G) X_q \\
        0 & I/4
    \end{pmatrix} \frac{1}{8}\begin{pmatrix}
        J_S^\dagger \widetilde{V}_q J_S \ket{\psi(0)} \\ \ket{\psi(0)} 
    \end{pmatrix} \\
    &= \frac{1}{16} \begin{pmatrix}
        (J_S^\dagger \widetilde{V}_q J_S + Y_q(I-G)X_q) \ket{\psi(0)} \\
        (1/4)\ket{\psi(0)}
    \end{pmatrix} \\
    &= \frac{1}{16} \begin{pmatrix}
        (J_S^\dagger \wh{V}_m J_S - Y_qGX_q) \ket{\psi(0)} \\
        (1/4)\ket{\psi(0)}
    \end{pmatrix}
\end{aligned}
\end{equation}
as the success state. Let us denote the success probability $p_1$ as
\begin{equation}
    p_1 = \norm{\frac{1}{16} \begin{pmatrix}
        (J_S^\dagger \wh{V}_m J_S - Y_qGX_q) \ket{\psi(0)} \\
        (1/4)\ket{\psi(0)}
    \end{pmatrix}}^2.
\end{equation}
Applying amplitude amplification once, we obtain the success state
\begin{equation}
    \frac{3-4p_1}{16} \begin{pmatrix}
        (J_S^\dagger \wh{V}_m J_S - Y_qGX_q) \ket{\psi(0)} \\
        (1/4)\ket{\psi(0)}
    \end{pmatrix}.
\end{equation}
Repeating this process for $j=1,\dots,p$, we have as the success state
\begin{equation}
\begin{aligned}
    &\frac{1}{8}\prod_{j=1}^p \frac{3-4p_{j}}{1+4^{-(j-1)}} \\ &\times \begin{pmatrix}
        (J_S^\dagger \widetilde{V}_q J_S + \sum_{j=0}^{p-1} Y_q 4^{-2j}(16G)^j(I-G)X_q \ket{\psi(0)}) \\
        (1/4)^p \ket{\psi(0)}
    \end{pmatrix} \\
    &= \frac{1}{8} \prod_{j=1}^p \frac{3-4p_j}{1+4^{-(j-1)}} \begin{pmatrix}
        (J_S^\dagger \wh{V}_m J_S -Y_q G^pX_q)\ket{\psi(0)} \\ 
        (1/4)^p\ket{\psi(0)}
    \end{pmatrix}.
\end{aligned}
\end{equation}
\end{proof}
We set $p$ so that the resulting amplitude is $\Theta(u_t)$.
The final step for our algorithm is to apply the compensation to the remaining term $Y_q G^p X_q$ in Eq.~\eqref{eq:ut-state-before-final-correction}.
\begin{lemma} \label{lem:ut-final-state}
    With the success state given by Eq.~\eqref{eq:ut-state-before-final-correction} as constructed in Lemma~\ref{lem:state-prep-correction-and-amp}, we can obtain the following state
    \begin{equation}
    \begin{aligned}
        &\frac{1}{8(1+4^{-p})} \left(\prod_{j=1}^p \frac{3-4p_j}{1+4^{-(j-1)}}\right) \\
    &\qquad \times(J_S^\dagger \wh{V}_m J_S - Y_q G^p(X_q - \widetilde{X}_q)) \ket{\psi(0)},
    \end{aligned}
    \end{equation}
    by applying an operator that can be constructed with a combination of block-encodings $Y_q$, $16G$ and $\widetilde{X}_q$ in Lemma~\ref{lem:ut-component-block-encodings}.
\end{lemma}
\begin{proof}
Prepare the block-encoding of the following block matrix
\begin{equation}
    \frac{1}{1+4^{-p}} \begin{pmatrix}
        I & 4^{-p} Y_q(16G)^{p} \widetilde{X}_q
    \end{pmatrix},
\end{equation}
which is obtained by the LCU of the following block-encodings:
\begin{equation}
    \begin{pmatrix}
        I & 0
    \end{pmatrix}, \quad \begin{pmatrix}
        0 & Y_q(16G)^{p} \widetilde{X}_q
    \end{pmatrix}.
\end{equation}
Applying it to the state~\eqref{eq:ut-state-before-final-correction}, which is constructed in Lemma~\ref{lem:state-prep-correction-and-amp}, gives
\begin{equation}
\begin{aligned}
    &\frac{1}{1+4^{-p}} \begin{pmatrix}
        I & 4^{-p} Y_q(16G)^{p} \widetilde{X}_q
    \end{pmatrix} \\
    &\times \frac{1}{8} \prod_{j=1}^p \frac{3-4p_j}{1+4^{-(j-1)}} \begin{pmatrix}
        (J_S^\dagger \wh{V}_m J_S -Y_q G^pX_q)\ket{\psi(0)} \\ 
        4^{-p}\ket{\psi(0)}
    \end{pmatrix} \\
    &= \frac{1}{8(1+4^{-p})} \left(\prod_{j=1}^p \frac{3-4p_j}{1+4^{-(j-1)}}\right) \\
    &\qquad \times(J_S^\dagger \wh{V}_m J_S - Y_q G^p(X_q - \widetilde{X}_q)) \ket{\psi(0)}.
\end{aligned}
\end{equation}
\end{proof}
With this algorithm for state preparation, we claim the following theorem about the query complexity.

\begin{theorem}[Query complexities for state preparation] \label{thm:ut-solution}
Let $U_H$ and $U_C$ be the block-encodings in
Theorem~\ref{theorem:main_block_encoding}, with $\alpha_H,\alpha_C>0$, and let
$U_\psi\ket{0}=\ket{\psi(0)}$. For $t>0$, suppose that the inverse norm ratio $u_t$ is given.
For $0<\varepsilon\leq 1/(2u_t)$, the algorithm prepares,  flagging success with probability
at least $2/3$, a normalized state $\ket{\psi'}$ satisfying
\begin{equation}\label{eq:ut-target}
  \left\|\ket{\psi'}-\frac{\ket{\psi(t)}}{\norm{\ket{\psi(t)}}}\right\|
  \leq \frac{\varepsilon}{\norm{\ket{\psi(t)}}}
\end{equation}
up to a global phase, where
\begin{equation}\label{eq:ut-range}
  \ket{\psi(t)}=e^{-At}\ket{\psi(0)},\qquad
  u_t=\frac{1}{\norm{\ket{\psi(t)}}} .
\end{equation}
With $L_\varepsilon=\log(1/\varepsilon)$, the worst-case query
complexities of $U_H$, $U_C$, and $U_\psi$ simultaneously satisfy
\begin{equation}\label{eq:ut-queries}
\begin{aligned}
 Q_H &\in \mathcal{O}\!\left(
 u_t\alpha_H t
 +\frac{L_\varepsilon}{\log(e+\frac{L_\varepsilon}{\alpha_H t})}
 \right),\\
 Q_C &\in \mathcal{O}\!\left(
 u_t\alpha_C\sqrt{t}+\alpha_C\sqrt{tL_\varepsilon}
 +\frac{L_\varepsilon}{\log(e+\frac{L_\varepsilon}{\alpha_C^2t})}
 \right),\\
 Q_\psi &\in \mathcal{O}(u_t).
\end{aligned}
\end{equation}
\end{theorem}

\begin{proof}
We first show our algorithm can provide the state with allowable error. Then, we show that our algorithm succeeds with probability at least $2/3$ with a constant number of executions. Finally, we bound the query cost for our algorithm.

Let $J_S\ket{s}=\ket{s}\oplus 0$ embed the system into the public
space. Use the same $\tau=t/m$ throughout, with $m$ large enough
for Theorem~\ref{theorem:main_block_encoding} at precision $\varepsilon/8$.
In particular, by Lemma~\ref{lem:cayley-transformation-error},
\begin{equation} \label{eq:ut-algorithm-error}
 \norm{J_S^\dagger \wh{V}_m J_S-e^{-At}}
 \leq \frac{t^3(\alpha_H+\alpha_C^2)^3}{12m^2}
 \leq \frac{\varepsilon}{8}.
\end{equation}
We can choose $r_c,d_H,d_C$ separately for the two implementations.
Indeed, $F^\dagger O F=J_\tau$ is independent of $r_c$, and the
additional copies of the private space leave $V_m$ unchanged.
Regarding $\widetilde{X}_q$, which is an approximate implementation of $X_q$, we can in particular prepare a block-encoding of $\widetilde{X}_q$ such that
\begin{equation}
    \|X_q - \widetilde{X}_q\| \le \frac{\varepsilon}{8},
\end{equation}
by the LCU-based transducer implementation for $V_q[\wh{S}_m]$ in Theorem~\ref{theorem:main_block_encoding}, whose construction is proved in detail in Appendix~\ref{appex:ut-block-encodings}. By telescoping, it is equal to
\begin{equation}
\begin{aligned}
    &J_S^\dagger \widetilde{V}_q J_S + Y_q X_q - Y_q G^p (X_q - \widetilde{X}_q) \\
    &= J_S^\dagger \wh{V}_m J_S - Y_q G^p (X_q - \widetilde{X}_q).
\end{aligned}
\end{equation}
Once we can perform the above operation, its error is
\begin{equation} \label{eq:ut-implementation-error}
\begin{aligned}
    &\|J_S^\dagger \wh{V}_m J_S - (J_S^\dagger \widetilde{V}_q J_S + Y_q X_q - Y_q G^p (X_q - \widetilde{X}_q))\| \\
    &= \| Y_q G^p (X_q - \widetilde{X}_q)\|
    \le \frac{\varepsilon}{8} \|Y_q\|\|G\|^p \leq \frac{\varepsilon}{8} 16^{-p} \\
    & \leq \frac{\varepsilon}{8} .
\end{aligned}
\end{equation}
We use the fact that $\|G\|<1/16$ holds since a block-encoding of $16G$ with normalization factor $1$ can be constructed. Thus, exponential error suppression is possible with respect to $p$, leading to optimal query complexity. Although we can construct Eq.~\eqref{eq:ut-task-goal} by LCU of $J_S^\dagger \wh{V}_m J_S$ and $\{Y_qG^j(I-G)X_q\}_{j=0}^{q-1}$, we can show that it does not achieve the optimal query complexity. We instead repeat adding $Y_qG^j(I-G)X_q$ by LCU and performing amplitude amplification alternately.
From the two inequalities~\eqref{eq:ut-algorithm-error} and~\eqref{eq:ut-implementation-error}, the total error is 
\begin{equation}
\begin{aligned}
    &\|e^{-At} - (J_S^\dagger \wh{V}_mJ_S - Y_q G^p (X_q - \widetilde{X}_q))\| \\
    &\le \frac{\varepsilon}{8} + \frac{\varepsilon}{8} = \frac{\varepsilon}{4}.
\end{aligned}
\end{equation}
Let us denote the unnormalized solution state by
\begin{equation}
    \ket{\widetilde{\psi}(t)}
    = \left(J_S^\dagger \wh{V}_m J_S
    - Y_q G^p (X_q - \widetilde{X}_q)\right)
    \ket{\psi(0)}.
\end{equation}
The above error bound implies
\begin{equation}
    \norm{\ket{\widetilde{\psi}(t)}-\ket{\psi(t)}}
    \leq \frac{\varepsilon}{4}.
\end{equation}
Since $\varepsilon\leq 1/(2u_t)$, we have
$\norm{\ket{\widetilde{\psi}(t)}}>0$.
Upon success, our algorithm gives the normalized state
$\ket{\psi'}=\ket{\widetilde{\psi}(t)}/
\norm{\ket{\widetilde{\psi}(t)}}$
up to a global phase.
By the triangle inequality and the reverse triangle inequality,
we obtain
\begin{equation}
\begin{aligned}
    &\left\|\ket{\psi'}
    -\frac{\ket{\psi(t)}}{\norm{\ket{\psi(t)}}}\right\| \\
    &\leq
    \frac{\left|\norm{\ket{\widetilde{\psi}(t)}}
    -\norm{\ket{\psi(t)}}\right|}
    {\norm{\ket{\psi(t)}}}
    +\frac{\norm{\ket{\widetilde{\psi}(t)}-\ket{\psi(t)}}}
    {\norm{\ket{\psi(t)}}} \\
    &\leq
    \frac{2\norm{\ket{\widetilde{\psi}(t)}-\ket{\psi(t)}}}
    {\norm{\ket{\psi(t)}}} \\
    &\leq \frac{\varepsilon}{2\norm{\ket{\psi(t)}}},
\end{aligned}
\end{equation}
which satisfies Eq.~\eqref{eq:ut-target}.

Next, we bound the total success probability of our algorithm. During amplitude amplification, take
\begin{equation} 
\begin{aligned}
 r_c&=\max\{1,\alpha_C\sqrt{t}\},\qquad
 q= d_Hd_C \left\lceil 2^{16}\frac{\max\{{\alpha_H t,r_c\}}}{d_Hd_C}\right\rceil,\\
 d_H&=\left\lceil\frac{r_c}{\max\{1,\alpha_H t\}}\right\rceil,
\quad d_C=\left\lceil\frac{\alpha_H t}{r_c}\right\rceil .
\end{aligned}
\end{equation}
By the bound on the catalyst map of $\widehat{S}_m$ from Lemma~\ref{lem:m-step-tansducer-hat},
\begin{equation}
\begin{aligned}
 q\norm{X_q}^2
 &\leq d_H\alpha_H t
       +d_C\left(\frac{\alpha_C^2t}{r_c}+2r_c\right)\\
 &\leq 8\max\{\alpha_H t,r_c\}\leq q/64^2,
\end{aligned}
\end{equation}
or
\begin{equation} \label{eq:ut-proof-Xq-bound}
    \|X_q\| \le 64^{-1}.
\end{equation}

We set the iteration number $p$ of the error compensation and amplitude amplification as 
\begin{equation} \label{eq:ut-iteration-number}
    p = \lfloor \log_3(u_t) \rfloor.
\end{equation}
As Lemma~\ref{lem:ut-final-state} shows, our algorithm gives the state
\begin{equation}
\begin{aligned}
    &\frac{1}{8(1+4^{-p})} \left(\prod_{j=1}^p \frac{3-4p_j}{1+4^{-(j-1)}}\right) \\
    &\qquad \times(J_S^\dagger \wh{V}_m J_S - Y_q G^p(X_q - \widetilde{X}_q)) \ket{\psi(0)},
\end{aligned}
\end{equation}
as the success state. The total success probability $P_\text{success}$ is given by the squared norm of this success state.
Observe that by the reverse triangle inequality, 
\begin{equation}
\begin{aligned}
    &\|(J_S^\dagger \wh{V}_m J_S - Y_q G^j (X_q - \widetilde{X}_q)) \ket{\psi(0)}\| \\
    &\ge \|e^{-At}\ket{\psi(0)}\| - (\|e^{-At} - J_S^\dagger \wh{V}_m J_S\| \\
    &\qquad + \|Y_q G^j (X_q - \widetilde{X}_q)\|) \\
    &\ge 1/u_t - \left( \varepsilon/8 + 16^{-j}\frac{\varepsilon}{8}\right) \\
    &\ge 1/u_t - \frac{\varepsilon}{4}
    \ge \frac{7}{8u_t} ,
\end{aligned}
\end{equation}
where we used the assumption that $\varepsilon < 1/(2u_t)$ in the last inequality.
Therefore, the total success probability $P_\text{success}$ can be lower-bounded as
\begin{equation} \label{eq:ut-total-success-prob-first-bound}
\begin{aligned}
    P_\text{success} 
    &\ge \left[ \frac{3^p}{8} \frac{\prod_{j=1}^p \left(1-\frac{4}{3}p_j\right)}{\prod_{j=0}^p(1 + 4^{-j})} \right]^2 \left(\frac{7}{8u_t}\right)^2.
\end{aligned}
\end{equation}
Here, since $1 + x \le e^x$, we have
\begin{equation} \label{eq:ut-success-normalization-bound}
    \prod_{j=0}^p (1 + 4^{-j}) \le \prod_{j=0}^p  \exp(4^{-j}) = \exp(\sum_{j=0}^p 4^{-j}) \le e^{4/3}.
\end{equation}
On the other hand, by Weierstrass' product inequality, we obtain
\begin{equation} \label{eq:ut-final-state-numerator}
    \prod_{j=1}^p \left(1 - \frac{4}{3} p_j \right) \ge 1 - \frac{4}{3} \sum_{j=1}^p p_j. 
\end{equation}
To bound the sum of the success probabilities $p_j$, we use
\begin{equation}
\begin{aligned}
    &\|(J_S^\dagger \wh{V}_m J_S - Y_q G^j X_q) \ket{\psi(0)}\| \\
    &\le \|e^{-At}\ket{\psi(0)}\| + \|e^{-At} - J_S^\dagger \wh{V}_m J_S\| + \|Y_q G^j X_q\| \\
    &\le 1/u_t + \varepsilon/8 + 16^{-j}/64
    \le 2/u_t + 16^{-j}/64,
\end{aligned}
\end{equation}
and thus, by Lemma~\ref{lem:state-prep-correction-and-amp}, we have
\begin{equation}
\begin{aligned}
    p_j &= \left[\frac{1}{8} \frac{\prod_{k=1}^{j-1} \left(3 - 4p_k\right)}{\prod_{k=0}^{j-1}(1+4^{-k})} \right]^2 \\  &\qquad \times \norm{\begin{pmatrix}
        (J_S^\dagger \wh{V}_m J_S - Y_q G^j X_q) \ket{\psi(0)} \\
        4^{-j} \ket{\psi(0)}
    \end{pmatrix}}^2 \\
    &\le \frac{9^{j-1}}{64} [(2/u_t + 16^{-j}/64)^2 + 16^{-j}], 
\end{aligned}
\end{equation}
where we used the inequality $|3 - 4p_k| \le 3$ because $0\le p_k \le 1$ and $1 + 4^{-k} \ge 1$.
Using the inequality $(x + y)^2 \le 2x^2 + 2y^2$, we have 
\begin{equation}
\begin{aligned}
    p_j &\le \frac{9^{j-1}}{64} \left( \frac{8}{u_t^2} + 2\times 16^{-2j} / 64^2 + 16^{-j} \right) \\
    &\le \frac{9^{j-1}}{64} \left( \frac{8}{u_t^2} + 2\cdot 16^{-j} \right)
\end{aligned}
\end{equation}
Therefore,
\begin{equation} \label{eq:ut-success-prob-sum-bound}
\begin{aligned}
    \sum_{j=1}^p p_j &\le \frac{1}{8u_t^2}\sum_{j=1}^p 9^{j-1} + \frac{1}{288} \sum_{j=1}^p \left(\frac{9}{16}\right)^j \\
    &\le \frac{1}{64} \frac{9^p}{u_t^2} + \frac{1}{288} \times \frac{9}{7} \\
    &\le \frac{1}{64} + \frac{1}{224} < \frac{1}{32},
\end{aligned}
\end{equation}
where we used the inequality $u_t/3 < 3^p \le u_t$, which follows from Eq.~\eqref{eq:ut-iteration-number}. Finally, by inequalities~\eqref{eq:ut-final-state-numerator},~\eqref{eq:ut-success-normalization-bound} and~\eqref{eq:ut-success-prob-sum-bound}, the lower bound of the total success probability in~\eqref{eq:ut-total-success-prob-first-bound} becomes
\begin{equation}
\begin{aligned}
    P_\text{success} &\ge \left(\frac{3^p}{8} \frac{23}{24} e^{-4/3}\right)^2 \left(\frac{7}{8u_t}\right)^2 
    \ge \left(\frac{161e^{-4/3}}{3 \times 1536} \right)^2. 
\end{aligned}
\end{equation}
Hence, the total success probability is lower-bounded by a constant regardless of the parameters in this algorithm. 
This shows that a constant number of independent executions of the algorithm yields a solution state with probability at least $2/3$.

We finally bound the query cost. As claimed in Lemma~\ref{lem:state-prep-correction-and-amp}, the initial state preparation uses $\mcl{O}(1)$ queries to $U_\psi$. We then apply single $V_q[\wh{S}_m]$ to the initial state, which uses $\mcl{O}(q/d_H)$ queries to $U_H$ and $\mcl{O}(q/d_C)$ queries to $U_C$.
At each iteration step $j$, the compensation operator in Lemma~\ref{lem:state-prep-correction-and-amp} requires implementation of $Y_q(16G)^{j-1}(I-G)X_q$, which uses, by Lemma~\ref{lem:ut-component-block-encodings},
\begin{equation}
    \mcl{O}(q/d_H + (j-1)q/d_H + q/d_H)
    = \mcl{O}(jq/d_H)
\end{equation}
queries to $U_H$. Similarly, it uses
\begin{equation}
    \mcl{O}(q/d_C + (j-1)q/d_C + q/d_C)
    = \mcl{O}(jq/d_C)
\end{equation}
queries to $U_C$. 
The amplitude amplification at step $j$ uses three queries to the entire circuit constructed up to that step for this algorithm. Therefore, it uses $3^j$ times the transducer implementation, $\mcl{O}(3^j)$ times the correction operator at step $k=1$, $\mcl{O}(3^{j-1})$ times the correction operator at step $k=2$ and so on. The query cost for $U_H$ can be given by 
\begin{equation}
    \mcl{O}\left(3^j q/d_H + \sum_{k=1}^j 3^{j-k+1} kq/d_H\right)
    = \mcl{O}(3^jq/d_H).
\end{equation}
Similarly, the query cost of $U_C$ is given by
\begin{equation}
    \mcl{O}(3^jq/d_C).
\end{equation}
Regarding the query cost to $U_\psi$, the amplitude amplification at step $j$ consumes 
\begin{equation}
    \mcl{O}(3^j)
\end{equation}
queries of $U_\psi$. 
Iterating this procedure for $j=1,\dots,p=\lfloor \log_3(u_t)\rfloor$, we end with a single application of a block-encoding of $Y_q(16G)^p \widetilde{X}_q$, which requires $\mcl{O}((p+1)q/d_H + Q_H)$ and $\mcl{O}((p+1)q/d_C + Q_C)$ queries to $U_H$ and $U_C$, respectively, as claimed in Lemma~\ref{lem:ut-component-block-encodings}.
Consequently, the total query cost of $U_H$ is given by
\begin{equation} \label{eq:ut-U_H-query}
    \mcl{O}\left( \sum_{j=1}^p 3^jq/d_H + (p+1)q/d_H + Q_H\right) = \mcl{O}(u_tq/d_H + Q_H).
\end{equation}
Similarly, the total query cost of $U_C$ is given by
\begin{equation} \label{eq:ut-U_C-query}
    \mcl{O}\left( \sum_{j=1}^p 3^jq/d_C + (p+1)q/d_C + Q_C \right) = \mcl{O}(u_tq/d_C + Q_C),
\end{equation}
and the total query cost of $U_\psi$ is given by
\begin{equation} 
    \mcl{O}\left( \sum_{j=1}^p 3^j \right) = \mcl{O}(u_t),
\end{equation}
where we used the assumption $p = \lfloor \log_3 (u_t) \rfloor$, i.e., $3^p \le u_t$.
By the parameters as set in Eq.~\eqref{eq:ut-parameters-setting}, we obtain 
\begin{equation}
    \mcl{O}(q/d_H) = \mcl{O}(\max\{\alpha_Ht, r_c\}/d_H) = \mcl{O}(\alpha_Ht),
\end{equation}
and 
\begin{equation}
    \mcl{O}(q/d_C) = \mcl{O}(r_c) = \mcl{O}(\alpha_C \sqrt{t}).
\end{equation}
Substituting them into the query complexities~\eqref{eq:ut-U_H-query} and~\eqref{eq:ut-U_C-query}, we can obtain the claimed query complexity for this theorem, which concludes the proof.
\end{proof}

Theorem~\ref{thm:ut-solution} shows that the contribution of the inverse norm ratio
$u_t$ to the query complexities can be decoupled from that of
the accuracy $\varepsilon$ while retaining the fast-forwarding
of the dissipative dynamics.
As we show in the next section, the resulting query complexities
are optimal for each of the three oracles under appropriate
conditions.

We also remark that the knowledge of an upper bound $U \geq u_t$
is sufficient for our algorithm.
By gradually increasing the number of amplitude amplification
steps up to $\lfloor\log_3 U\rfloor$ and applying the final
correction upon the first success, a similar argument yields
the query complexities in Eq.~(165) with $u_t$ replaced by $U$.
In particular, if $U \in \mathcal{O}(u_t)$, the optimal query
complexities are retained.

\subsection{Lower bound}\label{subsec:lower_bound}

We give separate lower bounds for the query complexities in Eqs.~\eqref{eq:queries_block_encoding_evolution} and~\eqref{eq:ut-queries}.
The system dimension is unrestricted.
When we count queries to one oracle, the other oracles are free.
Each controlled or inverse call counts once.

\begin{theorem}[Query lower bounds]\label{thm:lb-block}\label{thm:lb-state}
For $0<\varepsilon<1/10$, the block-encoding in Theorem~\ref{theorem:main_block_encoding} requires
\begin{align}
 Q_H&\in\Omega\left(\alpha_Ht+\frac{L_\varepsilon}{\log(e+L_\varepsilon/(\alpha_Ht))}\right),\nonumber\\
 Q_C&\in\Omega\left(\alpha_C\sqrt{tL_\varepsilon}+\frac{L_\varepsilon}{\log(e+L_\varepsilon/(\alpha_C^2t))}\right).
 \label{eq:lb-propagator}
\end{align}
The first bound holds for $\alpha_Ht\ge1/2$ and the second for $\alpha_C^2t\ge1/2$.
These bounds also hold at any fixed known normalization factor of the block-encoding of $e^{-At}$ if the error is measured after rescaling.

For the normalized solution in Theorem~\ref{thm:ut-solution}, suppose $0<\varepsilon\le\min\{u_t-1,1/(2u_t)\}$ and $\min\{\alpha_Ht,\alpha_C^2t\}$ is at least a sufficiently large constant times $\log u_t$.
The algorithm must flag success with probability at least $2/3$ and satisfy Eq.~\eqref{eq:ut-target} up to a global phase on every success.
Under these state preparation assumptions alone, the worst-case expected query counts satisfy both Eq.~\eqref{eq:lb-propagator} and
\begin{align}
 Q_H&\in\Omega\left(u_t(1+\alpha_Ht)\right),\nonumber\\
 Q_C&\in\Omega\left(u_t(1+\alpha_C\sqrt t)\right),\qquad Q_\psi\in\Omega(u_t).
 \label{eq:lb-state}
\end{align}
This holds even when the value of $u_t$ is given exactly.
\end{theorem}

For each evolution oracle, the maximum of the two lower bounds agrees with the sum in Eq.~\eqref{eq:ut-queries} up to a constant factor.
For large $u_t$, the time terms absorb the additive $u_t$ in Eq.~\eqref{eq:lb-state}.
For bounded $u_t$ the fractions in Eq.~\eqref{eq:lb-propagator} do so since both $\alpha_Ht$ and $\alpha_C^2t$ are $\Omega(\varepsilon)$.

\begin{proof}
We first vary one oracle at a time while keeping the final norm exactly $1/u_t$.
Changing a sign in the oracle reverses the sign of a norm-one observable's mean on every success.
Thus no successful run can omit that oracle.

A constant bias and oracle distance $\delta$ force $\Omega(1/\delta)$ expected queries on each input.
Cap the queries at a large multiple of the first input's expectation.
By Markov's inequality, success still has probability above $1/2$, hence at least $1/2$ after a sufficiently late time cutoff.
Report zero on failure or timeout~\cite[proof of Lemma~7.5]{Berry_2026_root_sparsity}.
Even if the second input always times out, a constant gap remains.
Defer measurements using at most one controlled call in each direction per round and apply the hybrid bound~\cite[arXiv v1, Eq.~(71)]{Gily_n_2019}.
For blocks of sufficiently small norm we can choose exact encodings whose distance is at most a constant times the block distance~\cite[arXiv v1, proof of Lemma~23]{Gily_n_2019}.

\smallskip\noindent\textit{Initial state.}
Use rotations $U_\psi$ with sines $\pm1/(\sqrt{2}u_t)$ and distance $\sqrt{2}/u_t$~\cite[App.~C]{Shang_2024_Lindbladian}.
With $H=0$, attenuating $\ket{0}$ alone by $(2u_t^2-1)^{-1/2}$ gives $(\ket{0}\pm\ket{1})/(\sqrt{2}u_t)$.
This is feasible since $\tfrac12\log(2u_t^2-1)\le2\log u_t$.
Since $u_t\varepsilon\le1/2$, the squared overlap with the target $X$ eigenstate exceeds $2/3$ on success.

\smallskip\noindent\textit{Bounded $u_t$.}
For bounded $u_t$, the precision argument below also gives the time terms in Eq.~\eqref{eq:lb-state} whenever its test applies.
We still need one query to each oracle on every success, even as $u_t$ tends to one.

Give two qubits independent signs and targets $c\ket{0}\pm s\ket{1}$, where $s=u_t\varepsilon$ and $c=\sqrt{1-s^2}$.
Dropping the signed amplitude and normalizing costs $\sqrt{2-2c}>s$.
To see why even an entangled output must reveal both signs, bound each target projector by $c^2I\pm csX$ on its qubit.
On success, its expectation is at least the full squared overlap, hence at least $(1-s^2/2)^2=c^2+s^4/4$.
Thus $\pm\langle X\rangle\ge s^3/(4c)>0$.

From $\ket{00}$ use $tH=\pm(\arcsin s)Y$ on the first qubit.
On the second, the target fixes the first column of the attenuation.
Here $s=\varepsilon+(u_t-1)\varepsilon\le3(u_t-1)/2$.
To keep the largest eigenvalue below one, lower the free diagonal entry by $s$ before rescaling,
\begin{align}
 e^{-tC^\dagger C}&=\frac{1}{u_t}
 \begin{pmatrix}c&\pm s\\ \pm s&c-s\end{pmatrix}.
 \label{eq:lb-qubit}
\end{align}
The unscaled eigenvalues $c+(-1\pm\sqrt{5})s/2$ stay positive up to $s=1/2$ and are at most $1+2s/3\le u_t$.
Both differ from one by $O(s)$.
Taking $\sqrt{t}\,C$ as the positive square root of the negative logarithm gives $t\norm{C}^2=O(\log u_t)$, as for $t\norm{H}$.
For $\varepsilon=\Omega(1)$ the bias is constant and the block distances are $O(1/(\alpha_Ht))$ and $O(1/(\alpha_C\sqrt{t}))$, giving both bounds in full.

\smallskip\noindent\textit{Large $u_t$.}
To obtain a factor of $u_t$, we want a change of order $1/u_t$ in $tH$ or $\sqrt{t}\,C$ to reverse the relative sign in
$\ket{r}=(\sigma\ket{p}+\nu\ket{q})/\sqrt{2}$, where $\sigma,\nu=\pm1$.
Couple the input $\ket{b}$ to $\ket{p}$ through $-\ii tH$ and to $\ket{q}$ through $-tC^\dagger C$ with amplitudes $\sigma x,\nu x$.
The returns from $\ket{r}$ cancel since skew-Hermiticity reverses the first sign and Hermiticity preserves the second.
To vary a single entry of $\sqrt{t}\,C$, realize the second coupling through the square
$|\langle b|\psi\rangle-\nu x\langle q|\psi\rangle|^2$ in $t\norm{C\ket{\psi}}^2$.
Give $\ket{p}$ the same loss $x^2$ as $\ket{q}$ to preserve $\ket{r}$.

The square requires the source block $A_0$ of $tA$ to satisfy $(A_0+A_0^\dagger)/2\ge\ket{b}\bra{b}$.
Writing $\ket{\psi(vt)}=e^{-vA_0}\ket{b}+a(v)\ket{r}$ gives
\begin{align}\label{eq:lb-coupling}
 a'&=\sqrt{2}x\bra{b}e^{-vA_0}\ket{b}-x^2a,\qquad a(0)=0 .
\end{align}
For $a(1)$ of order $x$, the source should overlap with $\ket{b}$ for constant time yet nearly vanish by $v=1$.
A single site decaying to $u_t^{-2}$ has lifetime $1/(2\log u_t)$.

Take $\ket{b}$ uniform on a chain of $k$ sites orthogonal to the outputs.
Let $S$ shift right and annihilate the last site.
Each shift loses $1/k$ of overlap until the chain empties.
Choose $A_0=I+2k(I-S)$ to supply the required loss and average $k$ shifts by $v=1/2$.
Indeed $e^{-vA_0}=e^{-v}\bbE S^K$ for $K$ Poisson of mean $2kv$.
Thus
\begin{align}\label{eq:lb-overlap}
 \bra{b}e^{-vA_0}\ket{b}&=e^{-v}\bbE(1-K/k)_+\ge e^{-v}(1-2v)_+ .
\end{align}
For $0\le x\le1$, Eq.~\eqref{eq:lb-coupling} gives $a\ge0$ and $(e^va)'\ge\sqrt{2}x(1-2v)_+$.
The triangle has area $1/4$, so $a(1)\ge\sqrt{2}x/(4e)$.
At $v=1$, $S^k=0$ gives
\begin{align}\label{eq:lb-output}
 e\norm{e^{-A_0}\ket{b}}&\le\Pr(K<k)\le 2^k\bbE 2^{-K}=(2/e)^k .
\end{align}
Take the least $k$ making this at most $u_t^{-2}$, so $k=\Theta(\log u_t)$.
The final norm is continuous in $x$ and independent of the signs.
For sufficiently large $u_t$ it starts below $1/u_t$ at $x=0$ and reaches $1/u_t$ by $x=2\sqrt{2}e/u_t$.
On success, the component orthogonal to $\ket{r}$ has norm at most $u_t\varepsilon+1/(eu_t)$, so the squared overlap exceeds $2/3$.

Extend chain operators by zero.
Split $A_0$ and subtract the $\ket{b}\bra{b}$ already in the square to obtain
\begin{align}
 -\ii tH_\sigma&=k(S-S^\dagger)+\sigma x(\ket{p}\bra{b}-\ket{b}\bra{p}),\label{eq:lb-generator}\\
 \sqrt{t}\,C_\nu&=\sqrt{\tfrac{A_0+A_0^\dagger}{2}-\ket{b}\bra{b}}\nonumber\\
 &\quad{}+x\ket{p}\bra{p}+\ket{q}(\bra{b}-\nu x\bra{q}).\nonumber
\end{align}
On the chain $(A_0+A_0^\dagger)/2\ge I\ge\ket{b}\bra{b}$.
The orthogonal ranges in $C_\nu$ give $tA\ket{r}=x^2\ket{r}$ and Eq.~\eqref{eq:lb-coupling}.

Since $t\norm{H_\sigma}\le2k+x$ and $t\norm{C_\nu}^2\le4k+3$, the scale assumption makes both encoded blocks sufficiently small.
Flipping either sign reverses the eigenvalue $\sigma\nu$ of $\ket{r}$ under the swap of $\ket{p}$ and $\ket{q}$.
It changes only one block, by $2x/(\alpha_Ht)$ or $2x/(\alpha_C\sqrt{t})$.
This forces $\Omega(u_t\alpha_Ht)$ and $\Omega(u_t\alpha_C\sqrt{t})$ queries on each of the four inputs.

\smallskip\noindent\textit{Precision.}
To prove Eq.~\eqref{eq:lb-propagator} we hide $k$ independent uniform signs $\sigma_j$ in bit flips~\cite[Theorem~7.6]{Berry_2026_root_sparsity}.
Each query is affine in the signs while one amplitude carries their product $\sigma$.

Set $P_j=(I-\sigma_j X_j)/2$ with $X_j$ flipping bit $j$.
Project a separate index register onto $k^{-1/2}\sum_{j=1}^k\ket{j}$ with $\Pi$.
We suppress this uniform index state in the kets below.
On the range of $\Pi$ let $tH$ or $tC^\dagger C$ equal $\varphi\sum_jP_j$, with the other zero.
The projectors commute, so each bit evolves by $I+(\lambda-1)P_j$ with $\lambda=e^{-\ii\varphi}$ or $e^{-\varphi}$, respectively.
All output magnitudes from $\ket{0^k}$ are independent of the signs and
\begin{align}
 \bra{1^k}e^{-tA}\ket{0^k}&=\sigma\left(\tfrac{1-\lambda}2\right)^k .
 \label{eq:lb-signals}
\end{align}

For $P=\bigoplus_jP_j$, the compression $\Pi P\Pi$ acts there as $\sum_jP_j/k$.
Since $(P\Pi)^\dagger P\Pi=\Pi P\Pi$, take
\begin{align}
 \begin{array}{c|cc}
 \text{encoded block}&B&\beta\\ \hline
 H/\alpha_H=\beta\Pi P\Pi&\alpha_Ht& k\varphi/B\\
 C/\alpha_C=\beta P\Pi&\alpha_C^2t&\sqrt{k\varphi/B}
 \end{array}
 \label{eq:lb-rhoH}
\end{align}
Set $\varphi=\min\{1,B/k\}$ so that $\beta\le1$.
Rotate an ancilla by $\arcsin\beta$ on the range of $P$, then flip it to encode $\beta P$.
Omitting the rotation gives a fixed oracle.
The difference is linear in $P$ with norm at most $2\beta$, also under controls, inverses and composition with encodings of $\Pi$ on fresh ancillas.

\smallskip\noindent\textit{Reading the sign.}
We seek $f$ with $|\bbE[\sigma f]|=\Omega(\varepsilon)$.
For the block-encoding, use the encoded amplitude.
If Eq.~\eqref{eq:lb-signals} has magnitude at least $\sqrt{\varepsilon}/2$, the correlation is at least $(\sqrt{\varepsilon}/2-\varepsilon)$ divided by the normalization.

For the state, we need a signal twice the error, or $2\varepsilon$ before normalization.
Give $\ket{0^k}$ input amplitude $\sqrt{\varepsilon}$ and require transition magnitude at least $2\sqrt{\varepsilon}$.
Put the rest on a reference level with $H=0$ and $C\in[0,\alpha_C]$.
Its encoding is a fixed direct summand of the oracle.
The test weight $\varepsilon$ shifts either endpoint of the squared norm range $[e^{-2\alpha_C^2t},1]$ by at most $\varepsilon$.
Thus a single choice gives squared norm $u_t^{-2}$ for all signs if
\begin{align}
 e^{-2\alpha_C^2t}+\varepsilon\le u_t^{-2}\le1-\varepsilon .
 \label{eq:lb-precision}
\end{align}
For $u_t\sqrt{\varepsilon}\le1/2$ the normalized reference amplitude exceeds $3/4$.
After correcting the known phase, measure $X$ on the reference and $\ket{1^k}$, assigning zero elsewhere.
The ideal mean has sign $\sigma$ and magnitude at least $3u_t\varepsilon$.
On success it changes by at most $2u_t\varepsilon$.
Using the largest cutoffs over all signs gives $\sigma f\ge u_t\varepsilon/2$ for the unconditional mean.

\smallskip\noindent\textit{Counting queries.}
Let $q$ count calls to the varying oracle after deferral, at most twice the query cap for the state.
The amplitude uses $q$ calls and the mean at most $2q$, counting bra and ket.
Expand each as the fixed call plus the difference.
Each difference raises the degree by at most one~\cite[Lemmas~4.1 and 4.2]{Beals2001}.
With fewer than $k$ differences, each monomial misses a sign and averages to zero against $\sigma$.
Stop at the $k$th difference to keep all remaining calls unitary.
Counting the possible positions gives
\begin{align}
 |\bbE[\sigma f]|&\le\binom{2q}{k}(2\beta)^k\le(4eq\beta/k)^k .
 \label{eq:lb-parity}
\end{align}

If one bit meets the transition threshold, take the largest $k$ that still meets it.
Each flip has magnitude $\Theta(\varphi)$ bounded by $1/2$, so its negative logarithm is $\Theta(\log(e+k/B))$.
The threshold is of order $\sqrt{\varepsilon}$ and fails at $k+1$, giving
\begin{align}
 L_\varepsilon&=\Theta(k\log(e+k/B)).
 \label{eq:lb-budget}
\end{align}
In either row of Eq.~\eqref{eq:lb-rhoH} we have $q=\Omega(k/\beta)$.
For $\beta=1$, nonzero correlation already forces $2q\ge k$.
For $\beta<1$ we have $k<B$, so Eq.~\eqref{eq:lb-budget} gives $k=\Theta(L_\varepsilon)$.
Taking $k$th roots in Eq.~\eqref{eq:lb-parity} now suffices since $\varepsilon^{1/k}=\Omega(1)$.

By Eq.~\eqref{eq:lb-rhoH}, $k/\beta$ equals $\max\{k,B\}$ for $H$ and $\max\{k,\sqrt{kB}\}$ for $C$.
Equation~\eqref{eq:lb-budget} gives $k=O(L_\varepsilon)$ and hence $k=\Omega(L_\varepsilon/\log(e+L_\varepsilon/B))$.
It also gives $BL_\varepsilon=O(Bk+k^2)$ since $\log(e+k/B)\le1+k/B$.
This proves both rates in Eq.~\eqref{eq:lb-propagator}.

\smallskip\noindent\textit{Range of the tests.}
For the block-encoding, both one-bit magnitudes exceed $\sqrt{1/10}/2$ at $B=1/2$ and increase up to $B=1$.
For any prescribed $u_t$, each rate holds for the state under Eq.~\eqref{eq:lb-precision} if $u_t\sqrt{\varepsilon}\le1/2$ and the corresponding one-bit magnitude is at least $2\sqrt{\varepsilon}$.
For bounded $u_t$, these rates supply the time terms in Eq.~\eqref{eq:lb-state} since $L_\varepsilon=\Omega(1)$.

Under the theorem's state assumptions, if $u_t\sqrt{\varepsilon}>1/2$, then $L_\varepsilon=O(1+\log u_t)$.
The chain suffices for large $u_t$ and the constant-accuracy qubit test for bounded $u_t$.
Otherwise $e^{-2\alpha_C^2t}\le u_t^{-4}$ leaves both margins in Eq.~\eqref{eq:lb-precision} at least $u_t^{-2}-u_t^{-4}$, which suffices since
\begin{align}
 \frac{\varepsilon}{u_t^{-2}-u_t^{-4}}&\le 2u_t^2\varepsilon+\frac{\varepsilon}{2(u_t-1)}\le1 .
\end{align}
If the one-bit test fails, $\min\{1,B\}=O(\sqrt{\varepsilon})$.
For $B\ge1$, this forces constant accuracy, already covered by the qubits.
For $B<1$ the scale assumption bounds $u_t$, $BL_\varepsilon=O(1)$ and $\log(e+L_\varepsilon/B)=\Omega(L_\varepsilon)$.
Thus, for $B<1$, one query on every success suffices for the claimed lower bound.
\end{proof}

\subsection{Comparison with prior works}\label{subsec:comparison}
Here, we compare our results with previous work on dissipative linear ODE solvers, as summarized in Table~\ref{tab:comparison}.
As discussed in Section~\ref{sec:intro}, a central open problem is whether one can achieve the query complexity in Eq.~(\ref{eq:intro-not-separate-opt-query}), improving upon that of the LCHS approach \cite{An_lchs_prep_2023,low2025optimalquantumsimulationlinear} in Eq.~(\ref{eq:intro-old-query}).
Our algorithm resolves this open problem by achieving the query complexities
$Q_H \in \order{u_t\alpha_H t+\log(1/\varepsilon)}$ and
$Q_C \in \mcl{O}(u_t\alpha_C\sqrt{t} + \alpha_C\sqrt{t\log(1/\varepsilon)}+\log(1/\varepsilon))$.
In particular, our algorithm decouples the contributions of the Hamiltonian $H$ and the dissipation operator $C$: $Q_H$ is independent of $\alpha_C$, while $Q_C$ is independent of $\alpha_H$.
Furthermore, $u_t$ no longer appears as an overall multiplicative factor.
In particular, the dependence on $u_t$ is completely decoupled from that on $1/\varepsilon$ in $Q_H$ and $Q_C$.
These query complexities are optimal, as established in Section~\ref{subsec:lower_bound}.

We also compare our results with prior work on fast-forwarding.
An et al.~\cite{An_2026-fast-forwarding} developed a fast-forwarding algorithm based on the truncated Dyson series, achieving a query complexity of $Q_A \in \tilde{\mcl{O}}(u_t\alpha_A\sqrt{t/\eta}(\log(1/\varepsilon))^2)$ for $\eta>0$.
Although their algorithm enables fast-forwarding even for the Hamiltonian contribution, it requires the dynamics to be strictly dissipative, i.e., $D=C^\dagger C\succeq\eta I$, and its complexity bound diverges as $\eta\to 0$.
Another related approach is the amplitude-driven amplitude-phase separation (APS) method~\cite{hu2026_amplitude_phase_sep}, which also achieves square-root scaling in $t$ for the dissipative contribution like Eq.~(\ref{eq:intro-not-separate-opt-query}).
Its query complexity is formulated in terms of a more involved oracle that coherently implements block encodings of $e^{-C^\dagger C\tau}$ for multiple values of $\tau$.
More recently, Gao and Ji~\cite{gao2026freereflectionQSP} achieved square-root scaling in time for time-dependent imaginary-time evolution under shifted oracle access.
Combined with the interaction picture, their result also yields square-root scaling in $t$ for the number of queries to $U_C$ in our setting.
However, a direct implementation incurs additional queries to $U_H$ for each invocation of the interaction-picture oracle.
As a result, our algorithm achieves fast-forwarding of the dissipative contribution while simultaneously attaining optimal individual query complexities for $U_H$ and $U_C$ under standard block-encoding access to $H$ and $C$.

\renewcommand{\arraystretch}{2.0}
\begin{table*}[t]
    \centering
    \begin{tabular}{ccccc}
        Algorithm & Condition & Oracle & Query complexity & State prep. \\ \hline\hline
        \begin{tabular}{c} QSVT (Hamiltonian simulation)~\cite{Gily_n_2019} \end{tabular} & $D=0$ & $U_H$ & $\alpha_H t + o(\log (1/\varepsilon))$ & 1  \\ 
        \begin{tabular}{c} QSVT (imaginary time evolution)~\cite{Gily_n_2019}  \end{tabular} & $H=0$, $D \geq 0$ & $U_D$ & $u_t[\alpha_D t + o(\log (1/\varepsilon))]$ & $u_t$ \\ 
         & $H=0$, $D=C^\dagger C$  & $U_C$ & $u_t[\alpha_C\sqrt{ t \log (1/\varepsilon)}+o(\log(1/\varepsilon))]$ & $u_t$  \\
        Time marching \cite{Fang_2023_time_marching} & --- & $U_A$ & $\Otilde{u_t (\alpha_At)^2 \log(1/\varepsilon)}$ & $u_t$ \\ 
        Schr\"odingerization \cite{jin2025schrodingerization} & $D \geq 0$ & $U_A$ & $u_t\alpha_A t [\log (1/\varepsilon)]^2$ & $u_t$  \\
        LCHS~\cite{An_2025} & $D \geq 0$ & $U_A$ & $u_t \alpha_A t \log^{1+\nu} (1/\varepsilon)$, $\nu >0$ & $u_t$ \\
        
        Optimal LCHS~\cite{low2025optimalquantumsimulationlinear} & $D \geq 0$ & $U_A$ & $u_t \alpha_A t \log (1/\varepsilon)$ & $u_t$ \\
        & $D = C^\dagger C$ & $U_H$, $U_C$ & $u_t [\alpha_H+(\alpha_C)^2]t \log (1/\varepsilon)$ & $u_t$ \\
        Fast-forwarded Dyson \cite{An_2026-fast-forwarding} & $D \geq \eta I$, $\eta > 0$ & $U_A$ & $\Otilde{u_t\alpha_A \sqrt{\frac{t}{\eta}}(\log (1/\varepsilon))^2} $ & $\Otilde{u_t\alpha_A \sqrt{\frac{t}{\eta}}(\log (1/\varepsilon))^2} $ \\
     
        \hline
        This work & $D=C^\dagger C$ & \begin{tabular}{c}
        $U_H$ \\ $U_C$
        \end{tabular} & \begin{tabular}{c}
              $u_t\alpha_H t + o(\log (1/\varepsilon))$ \\
             $u_t\alpha_C\sqrt{t} + \alpha_C \sqrt{t\log (1/\varepsilon)} + o(\log (1/\varepsilon))$
        \end{tabular} & $u_t$ \\ \hline
    \end{tabular}
    \caption{Comparison of query complexities for solving linear ODEs with generator $A=D+iH$, where
$D$ and $H$ are Hermitian.
We denote by $U_X$ a block-encoding of $X$ with normalization factor $\alpha_X$ and by $u_t=\|\ket{\psi(0)}\|/\|\ket{\psi(t)}\|$ the inverse norm ratio.
The last column gives the number of queries to the
initial-state preparation oracle.
We omit big-$\mcl{O}$ notation while we explicitly write big-$\tilde{\mcl{O}}$ for the scalings having polylogarithmic factors.}
    \label{tab:comparison}
\end{table*}

\section{Discussion and conclusion} \label{sec:conclusion}

In this paper, we establish optimal quantum algorithms for constructing the block-encoding of $e^{-At}$ and for preparing the time-evolved state $e^{-At} \ket{\psi(0)}$ to simulate a dissipative linear ODE.
We develop a transducer and a catalyst such that they can balance the weights of the Hamiltonian $H$ and the dissipative factor $C$.
As a result, our algorithms achieve the optimal additive query complexity of Hamiltonian simulation and also achieve the optimal square-root time scaling reflecting fast-forwarding.
In addition, the cost for $H$ and the one for the dissipative factor $C$ can be completely decoupled.
We also note that the contribution to the query complexity as the factor $u_t$ is decoupled from the error factor $1/\varepsilon$.
Our algorithm is also optimal regarding the initial state preparation oracle $U_\psi$. 
Our results will directly contribute to accelerating the simulation of various problems obeying linear ODEs. 

We give some possible future directions.
First, the extension to broader classes will be significant.
While we focus on the simplest linear ODE, Eq.~\eqref{eq:linear-ode}, it is natural to consider a linear ODE in the form of
\begin{equation}
    \dv{t} \ket{\psi(t)} = - A(t) \ket{\psi(t)} + \ket{b(t)},
\end{equation}
for a given vector $\ket{b(t)}$, where the time-dependent generator $A(t)$ is given by
\begin{equation}
    A(t) = C(t)^\dagger C(t) + \ii H(t), \quad H(t)^\dagger = H(t).
\end{equation}
The differences from our setup are the time-dependency and the presence of the vector $\ket{b(t)}$.
It would be interesting to explore whether we can simultaneously achieve the optimal query complexities in all the oracles, including the state preparation unitary for $\ket{b(t)}$.
Another direction is to extend our approach to open quantum dynamics.
For instance, the purely dissipative Lindbladian dynamics has recently been proven to be fast-forwardable, which can be associated with the quantum phase estimation \cite{shang2025fastforwardablelindbladiansimplyquantum}.
Our transducer construction will contribute to the cost reduction for more generic Lindbladian dynamics including coherent evolutions by separating the fast-forwardable parts.

\section*{Note added}
During the preparation of this manuscript, we have noticed independent works that overlap with our work \cite{li2026queryoptimalsimulationnonunitarydynamics,dong_an_2027}. Ref.~\cite{li2026queryoptimalsimulationnonunitarydynamics} separates the query complexities for constructing the block-encoding of $e^{-At}$. 
In contrast, our algorithm based on the transducer achieves the optimal separate query complexities both for the block-encoding of $e^{-At}$ and for the preparation of the evolved state $e^{-At} \ket{\psi(0)}$.
Ref. \cite{dong_an_2027} will appear on arXiv soon.

\section*{Acknowledgment}

K. M. is supported by JST PRESTO Grant No. JPMJPR235A and JSPS KAKENHI Grant No. JP24K16974.
Y. C. and S. T. were supported in part by a grant of access to OpenAI models through the ChatGPT for Academic Researchers program.
This work was supported by JST [Moonshot R\&D] [Grant Number JPMJMS256E] and JST [Moonshot R\&D] [Grant Number JPMJMS256J].
\bibliography{bibliography.bib}

\clearpage
\onecolumngrid
\appendix

\providecommand{\theHtheorem}{}
\renewcommand{\theHtheorem}{app.\thesection.\arabic{theorem}}
\renewcommand{\thetheorem}{\thesection\arabic{theorem}}
\setcounter{theorem}{0}

\section{Review of transducer} \label{appex:review-transducer}

In this appendix, we briefly review the basic aspects of the transducer approach \cite{Belovs_2024} for this paper to be self-contained.
We first provide the formal definition of the transducer as follows.

\begin{definition}[Transducer]\label{def:transducer}
    Let $\mathcal{H}_\text{pub}$ and $\mathcal{H}_\text{priv}$ be two Hilbert spaces called the public space and the private space, respectively. A unitary $S: \mathcal{H}_\text{pub} \oplus \mathcal{H}_\text{priv} \to \mathcal{H}_\text{pub} \oplus \mathcal{H}_\text{priv}$ is called a transducer of a unitary $V: \mathcal{H}_\text{pub} \to \mathcal{H}_\text{pub}$, which is called a public map, if there exists a linear map $\Gamma: \mathcal{H}_\text{pub} \to \mathcal{H}_\text{priv}$ called a catalyst map such that
    \begin{equation}
        S(\ket{\psi} \oplus \Gamma\ket{\psi}) = V\ket{\psi} \oplus \Gamma \ket{\psi}
    \end{equation}
    can be satisfied for any state $\ket{\psi} \in \calH_\mr{pub}$.
    The state $\Gamma \ket{\psi}$ is called a catalyst, which is not necessarily normalized.
\end{definition}

In the following appendices, we discuss how to implement a target unitary $V$ supposing that we have a transducer $S$ and a catalyst map $\Gamma$ satisfying the above definition.
In Appendix \ref{appex:implementation-without-catalyst}, we consider a protocol in which we use multiple queries to the transducer $S$.
This allows us to implement the target unitary $V$ without preparing the catalyst $\Gamma \ket{\psi}$, implying that minimizing the norm of the catalyst map $\norm{\Gamma}$ is essential to reduce the query complexity.
In Appendix \ref{appex:transducer_lcu}, we introduce a linear combination of unitaries (LCU) based on the above protocol.
It is needed to achieve polylogarithmic dependence on the accuracy, while we have to find a proper polynomial that can suppress the error.

\subsection{Implementation without catalyst}
\label{appex:implementation-without-catalyst}

In this appendix, we discuss how we can implement a target unitary $V$ by the transducer-based approach.
Suppose that we have a transducer $S$ and a catalyst map $\Gamma$ having the public map $V$, as shown in Def. \ref{def:transducer}.
If one could prepare the catalyst $\Gamma \ket{\psi}$, it would be possible to realize the target state $V\ket{\psi}$ on the public space.
However, it is difficult to prepare it directly on quantum circuits in general.
Let us consider the case of the Cayley transducer, which is used in the main text.
The catalyst map $\Gamma$ is given by $\Gamma = (I+\ii O) F (I+\ii J_\tau)^{-1} = (I+\ii O) F (I+V)/2$, considering the Cayley transformation $V=(I-\ii J_\tau)(I+\ii J_\tau)^{-1}$.
In addition to the fact that $\Gamma$ is not an isometry, it contains the public map $V$ itself, meaning that its implementation is at least as hard as that of the target unitary $V$.
Therefore, we have to avoid the preparation of the catalyst $\Gamma \ket{\psi}$.

A protocol without the catalyst can be organized by repeating the transducer $S$ as follows.
Let $q \in \bbN$ be the repetition number, and we consider the Hilbert space $(\calH_\mr{clock} \otimes \calH_\mr{pub}) \oplus \calH_\mr{priv}$ with $\calH_\mr{clock} = \bbC^q$.
We define unitary operators $S^{[j]}$ ($j=0,1,\cdots,q-1$) on this space by
\begin{equation}\label{eq:S_ctrl_W_j}
    S^{[j]} = W_j S W_j^\dagger + (I-W_j W_j^\dagger), \quad W_j = (\ket{j}_\mr{clock} \otimes I_\mr{pub}) \oplus I_\mr{priv},
\end{equation}
which can be implemented by a single query to the controlled operation of the transducer $S$.
We also define the operator $P_\mr{clock}$ on the space $\calH_\mr{clock}$ by a unitary operator such that
\begin{equation}
    P_\mr{clock} \ket{0}_\mr{clock} = \frac1{\sqrt{q}} \sum_{j=0}^{q-1} \ket{j}_\mr{clock}
\end{equation}
can be satisfied.
It can be composed of at most $\order{\log q}$ elementary gates.
We construct a unitary operator $V_q[S]$ on the Hilbert space $(\calH_\mr{clock} \otimes \calH_\mr{pub}) \oplus \calH_\mr{priv}$ by
\begin{equation}\label{eq:imple_wo_catalyst}
    V_q[S] = [(P_\mr{clock}^\dagger \otimes I_\mr{pub}) \oplus I_\mr{priv}] S^{[q-1]} \cdots S^{[1]} S^{[0]} [(P_\mr{clock} \otimes I_\mr{pub}) \oplus I_\mr{priv}].
\end{equation}
We prepare an initial state $\ket{0}_\mr{clock}\ket{\psi} \oplus 0$, in which the catalyst is not involved, and apply the unitary $V_q[S]$ to it.
Then, we project the state $V_q[S](\ket{0}_\mr{clock}\ket{\psi} \oplus 0)$ to the subspace spanned by $\ket{0}_\mr{clock} \otimes \calH_\mr{pub}$ by measurement and post-selection.
The following lemma shows that this protocol allows us to approximately reproduce the target state $V\ket{\psi}$, ensuring its error bound in terms of the repetition number $q$.

\begin{lemma}[Implementation without catalyst]\label{lem:imple_wo_catalyst}

Let $V_q[S]$ ($q \in \bbN$) be a unitary operator defined by Eq. (\ref{eq:imple_wo_catalyst}) based on the transducer $S$ and the catalyst map $\Gamma$ for the public map $V$.
With respect to the decomposition
$\calH_\mr{pub} \oplus \calH_\mr{priv}$,
we write the transducer $S$ in block form as
\begin{equation}\label{eq:private_block_transducer}
    S = \begin{pmatrix}
        \ast & \ast \\
        \ast & D
    \end{pmatrix},
\end{equation}
where $D$ denotes the private block of $S$.
Then, the unitary operator $V_q[S]$ satisfies the relation,
\begin{equation}\label{eq:error_wo_catalyst}
     ((\bra{0}_\mr{clock} \otimes I_\mr{pub}) \oplus 0) V_q[S](\ket{0}_\mr{clock} \ket{\psi} \oplus 0) - V\ket{\psi} = -\frac1q V \Gamma^\dagger (I_\mr{priv}-D^q) \Gamma \ket{\psi}
\end{equation}
for any normalized state $\ket{\psi} \in \calH_\mr{pub}$.
In addition, the norm of the above difference is bounded by
\begin{equation}
    \norm{[(\bra{0}_\mr{clock} \otimes I_\mr{pub}) \oplus 0] V_q[S][(\ket{0}_\mr{clock} \otimes I_\mr{pub}) \oplus 0] - V} \leq 2\frac{\norm{\Gamma }^2}q.
\end{equation}
\end{lemma}
\begin{proof}

We write the transducer $S$ in block form as
\begin{equation}
    S=\begin{pmatrix}
        A & B \\
        C & D
    \end{pmatrix}.
\end{equation}
Note that the operators $A$ and $C$ are distinguished from those in the main text (i.e., the generator of ODEs and the dissipative factor), and we use the above notation for brevity only in this proof.
We also abbreviate $\ket{j}_\mr{clock}$ to $\ket{j}$ here.
The block form of $S^{[j]}$ defined by Eq. (\ref{eq:S_ctrl_W_j}) is
\begin{equation}
\begin{split}
    S^{[j]} 
    = \begin{pmatrix}
        I + \ket{j}\bra{j} \otimes (A - I_\text{pub}) & \ket{j} \otimes B \\
        \bra{j} \otimes C & D
    \end{pmatrix}.
\end{split}
\end{equation}
We compute $V_q[S](\ket{0}_\mr{clock}\ket{\psi} \oplus 0)$ for a given state $\ket{\psi} \in \calH_\mr{pub}$ step by step.
First, the application of $S^{[0]}$  yields
\begin{eqnarray}
    S^{[0]} [(P_\mr{clock} \otimes I_\mr{pub}) \oplus I_\mr{priv}] \begin{pmatrix}
        \ket{0}_\mr{clock} \ket{\psi} \\
        0
    \end{pmatrix} 
    &=& \frac1{\sqrt{q}} \begin{pmatrix}
        \ket{0}A\ket{\psi} + \sum_{j=1}^{q-1} \ket{j}\ket{\psi} \\
        C\ket{\psi}
    \end{pmatrix}.
\end{eqnarray}
Similarly, applying $S^{[1]}$ to the above state yields
\begin{equation}
    S^{[1]} S^{[0]} [(P_\mr{clock} \otimes I_\mr{pub}) \oplus I_\mr{priv}] \begin{pmatrix}
        \ket{0}_\mr{clock} \ket{\psi} \\
        0
    \end{pmatrix} 
    =
    \frac1{\sqrt{q}} \begin{pmatrix}
        \ket{0}A\ket{\psi} + \ket{1}A\ket{\psi} + \sum_{j=2}^{q-1} \ket{j} \ket{\psi} + \ket{1} B C\ket{\psi} \\
        C \ket{\psi} + DC \ket{\psi}
    \end{pmatrix}.
\end{equation}
Repeating this calculation, we obtain the relation,
\begin{equation}
    S^{[q-1]} \cdots  S^{[0]} [(P_\mr{clock} \otimes I_\mr{pub}) \oplus I_\mr{priv}] \begin{pmatrix}
        \ket{0}_\mr{clock} \ket{\psi} \\
        0
    \end{pmatrix} = \frac1{\sqrt{q}} \begin{pmatrix}
        \sum_{j=0}^{q-1} \ket{j} A\ket{\psi} + \sum_{j=0}^{q-1} \ket{j} B \sum_{j'=0}^{j-1} D^{j'} C \ket{\psi}\\
        \sum_{j=0}^{q-1} D^j C \ket{\psi}
    \end{pmatrix}.
\end{equation}
As a result, the difference in Eq. (\ref{eq:error_wo_catalyst}) can be expressed in the following way,
\begin{equation}\label{eq:error_wo_catalyst_1}
    ((\bra{0}_\mr{clock} \otimes I_\mr{pub}) \oplus 0) V_q[S]((\ket{0}_\mr{clock} \otimes I_\mr{pub}) \oplus 0) - V = A - V + \frac1q B \sum_{j=0}^{q-1}\sum_{j'=0}^{j-1} D^{j'} C ,
\end{equation}
where we use the definition of $V_q[S]$ by Eq. (\ref{eq:imple_wo_catalyst}).

We next employ the relations among the block matrices of the transducer $S$.
Since $S(\ket{\psi} \oplus \Gamma \ket{\psi}) = (A+B\Gamma)\ket{\psi} \oplus (C+D\Gamma)\ket{\psi}$ should be equal to $V\ket{\psi}\oplus\Gamma \ket{\psi}$ for any $\ket{\psi}$, the relations,
\begin{equation}
    A + B\Gamma = V , \quad C +D \Gamma = \Gamma,
\end{equation}
should be satisfied.
Similarly, the relation $\ket{\psi} \oplus \Gamma \ket{\psi} = S^\dagger (V\ket{\psi} \oplus \Gamma \ket{\psi})$ yields the equations,
\begin{equation}
    A^\dagger V + C^\dagger \Gamma = I, \quad B^\dagger V + D^\dagger \Gamma = \Gamma.
\end{equation}
Substituting these relations into Eq. (\ref{eq:error_wo_catalyst_1}), we obtain
\begin{eqnarray}
    ((\bra{0}_\mr{clock} \otimes I_\mr{pub}) \oplus 0) V_q[S]((\ket{0}_\mr{clock} \otimes I_\mr{pub}) \oplus 0) - V &=& -B \Gamma + \frac1q B \sum_{j=0}^{q-1} \sum_{j'=0}^{j-1} D^{j'} (I-D)\Gamma \nonumber \\
    &=& - \frac1q V \Gamma^\dagger (I-D) \sum_{j=0}^{q-1} D^j\Gamma \nonumber \\
    &=& - \frac1q V \Gamma^\dagger (I-D^q) \Gamma,
\end{eqnarray}
which completes the proof of Eq. (\ref{eq:error_wo_catalyst}).
The norm of the above equation immediately follows from the unitarity of $V$.
Since $D$ is a block matrix of $S$, we have $\norm{D} \leq 1$.
This leads to an upper bound,
\begin{equation}
    \norm{[(\bra{0}_\mr{clock} \otimes I_\mr{pub}) \oplus 0] V_q[S][(\ket{0}_\mr{clock} \otimes I_\mr{pub}) \oplus 0] - V} \leq \frac1q \norm{\Gamma^\dagger} (1+\norm{D}^q) \norm{\Gamma} \leq 2\frac{\norm{\Gamma }^2}q.
\end{equation}
\end{proof}

The above lemma states that the protocol, in which we prepare $\ket{0}_\mr{clock}\ket{\psi}$, apply the unitary $V_q[S]$, and make a projection, allows us to reproduce the target state $\ket{0}_\mr{clock} V\ket{\psi} \oplus 0$.
The repetition number $q$, i.e., the number of queries to the transducer $S$, controls the intensity of the error by $\mcl{O}(\norm{\Gamma}^2/q)$.
As a result, the number of queries $q \in \mcl{O}(\norm{\Gamma}^2/\varepsilon)$ suffices to achieve an error smaller than $\varepsilon$.
This fact indicates the following two aspects of the transducer approach.
First, minimizing the norm of the catalyst map $\norm{\Gamma}$ leads to the reduction of the computational cost.
For the dissipative linear ODE in the main text, we construct the catalyst map $\Gamma$ in Lemma \ref{lem:single-step-transducer}, in which we introduce a free parameter $r_c$.
The parameter $r_c$ controls the norm of the catalyst map by Lemma \ref{lem:single-step-catalyst-bound} while keeping the roles of the transducer and the catalyst map.
Using the optimized value $r_c \in \mcl{O}(\alpha_C \sqrt{t \log (1/\varepsilon)})$ that minimizes the norm of the $m$-step catalyst $\Gamma_m$ [See Prop. \ref{prop:bound-catalyst}] leads to the square-root time dependence from fast-forwarding.
The second point is the necessity of improving the dependency on $1/\varepsilon$.
The number of queries $q \in \mcl{O}(\norm{\Gamma}^2/\varepsilon)$ is polynomially large and far from optimal.
We have to suppress the error in Lemma \ref{lem:imple_wo_catalyst}, which will be addressed by LCU in the appendix below.

\subsection{Linear combination of unitaries (LCU) for the transducer}\label{appex:transducer_lcu}

The unitary operator $V_q[S]$, which uses $q$ queries to the transducer $S$ by Eq. (\ref{eq:imple_wo_catalyst}), approximately implements the public map $V$.
However, the number of queries $q \in \mcl{O}(\norm{\Gamma}^2/\varepsilon)$ to achieve the error $\varepsilon$, predicted by Lemma \ref{lem:imple_wo_catalyst}, is still polynomially large in the inverse error $1/\varepsilon$.
A possible solution to it is a linear combination of the unitaries $\{ V_q[S] \}$ for different $q$, given by
\begin{equation}\label{eq:lcu_wo_catalyst}
    V^\mr{LCU}_Q [S] = \sum_{q=0}^Q \lambda_q \left( \frac{Q+q}{Q} V_{Q+q}[S] - \frac{q}{Q} V_q[S] \right), \quad \lambda_q \in \bbR, \quad Q \in \bbN.
\end{equation}
It can execute a polynomial transform of the error term while retaining the approximate implementation of the target unitary $V$ as follows.

\begin{lemma}[LCU for the transducer]

Let $S$ and $\Gamma$ be a transducer and a catalyst map for a target unitary $V$.
For the linear combination $V_Q^\mr{LCU}[S]$ given by Eq. (\ref{eq:lcu_wo_catalyst}), we define an operator $\widetilde{V}_Q^\mr{LCU}[S]$ by
\begin{equation}
    \widetilde{V}_Q^\mr{LCU}[S] = ((\bra{0}_\mr{clock} \otimes I_\mr{pub}) \oplus 0) V_Q^\mr{LCU}[S] ((\ket{0}_\mr{clock} \otimes I_\mr{pub}) \oplus 0).
\end{equation}
When the coefficients $\{\lambda_q\}$ in the linear combination satisfy the relation, $\sum_{q=0}^Q \lambda_q = 1$, it approximates the public map $V$ with an error bound,
\begin{equation}\label{eq:lcu_transducer_error_bound}
    \norm{\widetilde{V}_Q^\mr{LCU}[S] - V} \leq 2 \frac{\norm{\Gamma}^2}Q \norm{\Phi_Q(D)}, \quad \Phi_Q(D) = \sum_{q=0}^Q \lambda_q D^q,
\end{equation}
where $D$ denotes the private block of the transducer $S$ as Eq. (\ref{eq:private_block_transducer}).
\end{lemma}
\begin{proof}
When we have the relation $\sum_{q=0}^Q \lambda_q = 1$, it is easy to confirm
\begin{equation}
    V = \sum_{q=0}^Q \lambda_q V
    = \sum_{q=0}^Q \lambda_q \left(
        \frac{Q+q}{Q} V - \frac{q}{Q}V
    \right).
\end{equation}
Combining it with Lemma \ref{lem:imple_wo_catalyst}, we obtain
\begin{equation}
\begin{split}
    \widetilde{V}_\text{LCU}^Q[S] - V
    &= -\sum_{q=0}^Q \lambda_q \left(
        \frac{Q+q}{Q} \frac1{Q+q} V\Gamma^\dagger (I-D^{Q+q})\Gamma - \frac{q}{Q} \frac1{q} V\Gamma^\dagger (I-D^q)\Gamma
    \right) \\
    &= -\frac{1}{Q} V\Gamma^\dagger  (I - D^Q) \left(  \sum_{q=0}^Q \lambda_q  D^q \right) \Gamma.
\end{split}
\end{equation}
Using the relation $\norm{D} \leq 1$, we immediately arrive at the error bound in Eq. (\ref{eq:lcu_transducer_error_bound}), which completes the proof.
\end{proof}

The linear combination $\widetilde{V}_Q^\mr{LCU}[S]$ can be implemented on a quantum circuit with $\mcl{O}(Q \times \sum_{q=0}^Q |\lambda_q|)$ queries to the transducer $S$, where we take into account the overhead of the amplitude amplification.
Therefore, for achieving the optimal number of queries, it is essential to find a proper polynomial $\Phi_Q(D)$ such that the error proportional to $\Phi_Q(D)$ can exhibit an exponentially faster decay in terms of $Q$ while keeping the constant overhead $\sum_{q=0}^Q |\lambda_q| \in \order{1}$.
The existence and construction of such a polynomial depend on the problems.
For instance, in the case of Hamiltonian simulation, a polynomial $\Phi_Q(D) = [(I+D^2)/2]^Q$ is employed \cite{chen2026timedependenthamiltoniansimulationoptimal}.
Its norm shows a super-exponential decay $\norm{\Phi_Q(D)} \in \mcl{O}(\norm{\Gamma}^{2Q}/Q!)$, which is derived based on the internal structure of the private block $D$ of the transducer $S$.
For the dissipative linear ODE in the main text, we introduce a new type of polynomial containing the two orders $d_H, d_C \in \bbN$ as discussed in Section \ref{subsec:bounding_lcu_error}.
Using the property of the private block coming from the loss of the norm during the dissipative dynamics, we prove its exponential decay both in $d_H$ and $d_C$.
This leads to the simultaneous optimality in the Hamiltonian and the dissipative factor.

\section{Cayley transformation for the dissipative linear ODE} \label{appex:explicit-transducer}

In this appendix, we prove the error bound of the Cayley transformation.
As discussed in Section \ref{sec:transducer-construction-for-linear-ode}, we consider the Cayley transformation $V_{\ii J_\tau} = (I-\ii J_\tau)(I+\ii J_\tau)^{-1}$, where the operator $J_\tau$ is defined by Eq. (\ref{eq:J_tau}).
It is a unitary operator on the Hilbert space $\calH_S \oplus \calH_E$ and it reduces to the Cayley transformation $V_{A\tau/2}=(I-A\tau/2)(I+A\tau/2)^{-1}$ when it is restricted to the subspace $\calH_S$.
Here, we prove that $V_{A\tau/2}$ approximates the exact time evolution $e^{-A\tau}$ and derive its error bound as follows.

\begin{lemma} \label{lem:cayley-transformation-error}
    Let $A$ be a matrix given by $A = C^\dagger C + \ii H$, where $H$ is a Hermitian matrix.
    The approximation error of the Cayley transformation $V_{A \tau/2} = (I - A\tau/2)(I + A\tau/2)^{-1}$ to $e^{-A\tau}$ is bounded by
    \begin{equation}\label{eq:error_cayley}
        \|e^{-A\tau} - V_{A\tau / 2}\| \le \frac{\|A\|^3\tau^3}{12}.
    \end{equation}
\end{lemma}

\begin{proof}
Let $f(\tau)$ be the function defined by 
\begin{equation}
    f(\tau) = \left( I+\frac{A\tau}{2}\right)e^{-A\tau} - \left(I-\frac{A\tau}{2} \right).
\end{equation}
Applying Taylor's theorem, we obtain
\begin{eqnarray}
    f(\tau) &=& f(0) + f'(0) \tau + \frac{f''(0)}2 \tau^2 + \int_0^\tau \dd \tau' \frac{f'''(\tau')}2 (\tau - \tau')^2 \nonumber \\
    &=& \frac{A^3}{4} \int_0^\tau \dd \tau' (I-A\tau') (\tau - \tau')^2 e^{-A\tau'} \nonumber \\
    &=& \frac{A^3}2 \int_0^\tau \dd \tau' \, \tau' (\tau - \tau') e^{-A\tau'}
\end{eqnarray},
where we use $f(0)=f'(0)=f''(0)=0$ for the second equality and perform integration by parts for the third equality.
Since we have $\norm{e^{-A\tau'}} \leq 1$ for $\tau' \geq 0$, this leads to the inequality,
\begin{eqnarray}
    \norm{f(\tau)} \leq \frac{\norm{A}^3}2 \int_0^\tau \dd \tau' \, \tau' (\tau - \tau') = \frac1{12} (\norm{A}\tau)^3.
\end{eqnarray}
As a result, the difference $\norm{e^{-A\tau}-V_{A\tau/2}}$ can be bounded by $\norm{f(\tau)} \times \norm{(I+A\tau/2)^{-1}}$.
Since we have $(I+A^\dagger\tau/2)(I+A\tau/2) = I +  C^\dagger C \tau + A^\dagger A \tau^2/4 \geq I$ for $\tau \geq 0$, the norm of $(I+A\tau/2)^{-1}$ is bounded by $1$.
This completes the proof of Eq. (\ref{eq:error_cayley}).
\end{proof}

\section{Compression of the oracles in the implementation without the catalyst}\label{appex:hat_compression}

In this appendix, we prove Lemma \ref{lem:compression_oracles} in the main text.
It says that the operator $V_d[\wh{S}_m]$, which uses $d = d_Hd_C$ queries to the transducer $\wh{S}_m$, can be implemented by $2d_C=2d/d_H$ queries to the oracle $U_H$ and $2d_H=2d/d_C$ queries to $U_C$.
Since we have the oracles $O_H$ or $O_C$ given by Eq. (\ref{eq:oracle-decomposition}) can be implemented by two queries to $U_H$ or $U_C$, this statement is formally given by the following lemma.

\begin{lemma}[Formal version of Lemma \ref{lem:compression_oracles}]
The operator $V_d[\wh{S}_m]$ defined by Eq. (\ref{eq:imple_wo_catalyst_hat}) can be expressed in the following form for $d=d_Hd_C$:
\begin{equation}\label{eq:V_S_m_hat_compressed}
    V_d[\wh{S}_m] = [(P_\mr{clock}^\dagger \otimes I) \oplus I] \left( \prod_{d'=0}^{d-1} \left[ \wh{R}^{[d']} ( I \oplus \wh{O}_H)^{\delta_{d' \, \mr{mod} \, d_H , 0}} ( I \oplus\wh{O}_C)^{\delta_{d' \, \mr{mod} \, d_C, 0}}\right] \right) [(P_\mr{clock} \otimes I) \oplus I],
\end{equation}
where $\wh{R}^{[d']}$, $\wh{O}_H$, and $\wh{O}_C$ are defined by
\begin{equation}
\begin{aligned}
    \wh{R}^{[d']} = J_{d'} (R_{m-1} \cdots R_1 R_0) J_{d'}^\dagger + I - J_{d'}J_{d'}^\dagger, \quad
    J_{d'} = (\ket{d'}_d \otimes I) \oplus (\ket{d'}_{d_H} \otimes I) \oplus (\ket{d'}_{d_C} \otimes I)
\end{aligned}
\end{equation}
and
\begin{equation}
\begin{aligned}
    \wh{O}_H =  (I_{d_H} \otimes I_m \otimes O_H) \oplus (I_{d_C} \otimes I_m \otimes I_{C}), \quad
    \wh{O}_C = (I_{d_H} \otimes I_m \otimes I_H) \oplus (I_{d_C} \otimes I_m \otimes O_C).
\end{aligned}
\end{equation}
Namely, the quantum circuit $V_d[\wh{S}_m]$ can be implemented by $d_C$ queries to $O_H$ and $d_H$ queries to $O_C$, whose ratio becomes $d_C$ to $d_H$.
\end{lemma}

\begin{proof}
The operator $\wh{S}_m^{[d']}$ defined by Eq. (\ref{eq:S_m_hat_controlled}) is equivalent to
\begin{equation}\label{eq:S_m_hat_controlled_shift}
    \wh{S}_m^{[d']} = (I \oplus C_\mr{shift}^{d'+1}) \wh{R}^{[d']} [ I \oplus \wh{O}_{H,(\text{$d'$ mod. $d_H$})}] [ I \oplus \wh{O}_{C,(\text{$d'$ mod. $d_C$})}](I \oplus C_\mr{shift}^{-d'}),
\end{equation}
where the operators $\wh{O}_{H,j}$ and $\wh{O}_{C,k}$ are oracles nontrivially acting on the $j$th and $k$th copies, respectively defined by
\begin{eqnarray}
    \wh{O}_{H,j} &=& [\ket{j}\bra{j}_{d_H} \otimes I_m \otimes O_H + (I_{d_H}-\ket{j}\bra{j}_{d_H}) \otimes I_m \otimes I_{H} ]\oplus (I_{d_C} \otimes I_m \otimes I_{C}), \\
    \wh{O}_{C,k} &=& (I_{d_H} \otimes I_m \otimes I_{H}) \oplus [\ket{k}\bra{k}_{d_C} \otimes I_m \otimes O_C + (I_{d_C}-\ket{k}\bra{k}_{d_C} ) \otimes I_m \otimes I_{C} ].
\end{eqnarray}
It is easy to see the satisfaction of the relations,
\begin{equation}\label{eq:O_hat_relation}
    \wh{O}_H = \prod_{j=0}^{d_H-1} \wh{O}_{H,j}, \quad \wh{O}_C = \prod_{k=0}^{d_C-1} \wh{O}_{C,k}. 
\end{equation}
We also note that they have the commutation relations, $[\wh{O}_{H,j},\wh{O}_{C,k}]=0$, and
\begin{equation}\label{eq:commutation_hat}
\begin{split}
& [(I_d \otimes I_\mr{pub}) \oplus \wh{O}_{H,j}, \wh{R}^{[d']}] = 0, \quad \text{if $j \neq d'$ mod. $d_H$}, \\
& [(I_d \otimes I_\mr{pub}) \oplus \wh{O}_{C,k}, \wh{R}^{[d']}] = 0, \quad \text{if $k \neq d'$ mod. $d_C$}.
\end{split}
\end{equation}
Multiplying the relation Eq. (\ref{eq:S_m_hat_controlled_shift}) from $d'=0$ to $d'=d-1$, we obtain
\begin{equation} \label{eq:separate-transducer-implementation-appendix}
\begin{split}
    \wh{S}_m^{[d-1]} \cdots \wh{S}_m^{[0]} &= \prod_{d'=0}^{d-1} \left( \wh{R}^{[d']} [(I_d \otimes I_\mr{pub}) \oplus \wh{O}_{H,d'} ] [(I_d \otimes I_\mr{pub}) \oplus \wh{O}_{C,d'}] \right) \\
    &= \prod_{d'=0}^{d-1} \left[ \wh{R}^{[d']} \left( \prod_{j=0}^{d_H-1} [(I_d \otimes I_\mr{pub}) \oplus \wh{O}_{H,j}] \right)^{\delta_{\text{$d'$ mod. $d_H$}},0}\left( \prod_{k=0}^{d_C-1} [(I_d \otimes I_\mr{pub}) \oplus \wh{O}_{C,k}] \right)^{\delta_{\text{$d'$ mod. $d_C$}},0}\right] \\
    &= \prod_{d'=0}^{d-1} \left[ \wh{R}^{[d']} [I \oplus  \wh{O}_H]^{\delta_{d' \, \mr{mod} \, d_H , 0}} [I \oplus \wh{O}_C]^{\delta_{d' \, \mr{mod} \, d_C, 0}}\right],
\end{split}
\end{equation}
where we use $C_\mr{shift}^{d}=C_\mr{shift}^{d_Hd_C} = I$ and the commutation relation Eq. (\ref{eq:commutation_hat}) for the first line.
We finally use Eq. (\ref{eq:O_hat_relation}) for the second line.
This proves that the operator $V_d[\wh{S}_m]$ defined by Eq. (\ref{eq:imple_wo_catalyst_hat}) is equivalent to Eq. (\ref{eq:V_S_m_hat_compressed}).
\end{proof}

\section{Proof of Corollary~\ref{lem:loss-step3-transducer}}\label{appex:loss_inequality}

In this appendix, we prove Corollary \ref{lem:loss-step3-transducer} as follows.

\begin{proof}
Let us denote a given normalized vector $\ket{\hat{r}} \in \wh{\calH}_\mr{priv}^m$ by
\begin{equation}
    \ket{\hat{r}} = \left[ \sum_{j=0}^{d_H-1} \ket{j}_{d_H} \ket{r_{H,j}}\right] \oplus \left[ \sum_{k=0}^{d_C-1} \ket{k}_{d_C} \ket{r_{C,k}}\right], \quad 
    \ket{r_{H,j}} \in \bbC^m \otimes \calH_{H}, \quad \ket{r_{C,k}} \in \bbC^m \otimes \calH_{C}.
\end{equation}
The action of the operator $\wh{M} \wh{D}_m \wh{M}^{-1}$ on this state is calculated as follows,
\begin{equation}\label{eq:MDM_r_action}
\begin{split}
    \wh{M} \wh{D}_m \wh{M}^{-1} \ket{\hat{r}} &=  C_\mr{shift}(W_{HC,0}M D_m M^{-1} W_{HC,0}^\dagger + (I-W_{HC,0}W_{HC,0}^\dagger)) \ket{\hat{r}} \\
    &= \left[ \ket{d_H-1}_{d_H} (I_m \otimes \Pi_H) M D_m M^{-1}(\ket{r_{H,0}}\oplus \ket{r_{C,0}}) + \sum_{j=1}^{d_H-1} \ket{j-1}_{d_H} \ket{r_{H,j}} \right] \\
    & \qquad \oplus \left[ \ket{d_C-1}_{d_C} (I_m \otimes \Pi_C) M D_m M^{-1}(\ket{r_{H,0}}\oplus \ket{r_{C,0}}) + \sum_{k=1}^{d_C-1} \ket{k-1}_{d_C} \ket{r_{C,k}} \right],
\end{split}
\end{equation}
where $W_{HC,0} = W_{H,0} \oplus W_{C,0}$ is defined by Eq. (\ref{eq:W_HC_jk}). 
We define a state $\ket{r_{d'}} \in (\bbC^m \otimes \calH_{H}) \oplus (\bbC^m \otimes \calH_{C})$ by
\begin{equation}\label{eq:W_MDM_r}
    \ket{r_{d'}} = W_{HC,0}^\dagger \wh{M} (\wh{D}_m)^{d'} \wh{M}^{-1} \ket{\hat{r}} 
\end{equation}
for $d'=0,1,2, \cdots$.
We repeat the calculation in Eq. (\ref{eq:MDM_r_action}) to evaluate $\wh{M}(\wh{D}_m)^{d'} \wh{M}^{-1} \ket{\hat{r}}$ for $d'=0,1,\cdots,d_H-1$ or $d'=0,1,\cdots,d_C-1$.
This leads to the relations,
\begin{equation}
    \ket{r_{H,j}} = (I_m \otimes \Pi_H) \ket{r_j} \quad (j=0,1,\cdots,d_H-1), \quad
    \ket{r_{C,k}} = (I_m \otimes \Pi_C) \ket{r_k} \quad (k=0,1,\cdots,d_C-1).
\end{equation}
The state $\wh{\Pi}_H\wh{O}_H \ket{\hat{r}}$ can be expressed by
\begin{equation} \label{eq:Pi-O-r}
\begin{aligned}
    \wh{\Pi}_H\wh{O}_H \ket{\hat{r}} &= \wh{\Pi}_H\wh{O}_H \left(\left[ \sum_{d'=0}^{d_H-1} \ket{d'}_{d_H} (I_m \otimes \Pi_H) \ket{r_{d'}} \right] \oplus \left[ \sum_{d'=0}^{d_C-1} \ket{d'}_{d_C} (I_m \otimes \Pi_C) \ket{r_{d'}} \right]\right) \\
    &= \sum_{d'=0}^{d_H-1} \ket{d'}_{d_H} (I_m \otimes\Pi_H) (I_m \otimes O) \ket{r_{d'}} \oplus 0.
\end{aligned}
\end{equation}
When we repeat the calculation of Eq. (\ref{eq:MDM_r_action}) $d_H$ times, we obtain
\begin{equation} \label{eq:Pi-MDM-r}
\begin{aligned}
    \wh{\Pi}_H \wh{M}(\wh{D}_m)^{d_H} \wh{M}^{-1} \ket{\hat{r}} = \sum_{d'=0}^{d_H-1} \ket{d'}_{d_H} (I_m \otimes \Pi_H) M D_m M^{-1} \ket{r_{d'}} \oplus 0.
\end{aligned}
\end{equation}
Consequently, the left-hand side of Eq. (\ref{eq:loss_inequality_hat}) can be associated with its counterpart in Lemma \ref{lem:loss-inequality-step2} as
\begin{equation}
\begin{aligned}
    \norm{\wh{\Pi}_H(i\wh{O}_H - \wh{M} (\wh{D}_m)^{d_H} \wh{M}^{-1})\ket{\hat{r}}}^2 
    &= \sum_{d'=0}^{d_H-1} \norm{(I_m \otimes \Pi_H) M(I_m \otimes iO-D_m )M^{-1}\ket{r_{d'}}}^2 \\
    &\leq \beta_H \sum_{d'=0}^{d_H-1} \left( \norm{ \ket{r_{d'}}}^2 - \norm{M D_m M^{-1}\ket{r_{d'}}}^2\right),
\end{aligned}
\end{equation}
we use the relation $[M, I_m \otimes \ii O] = 0$.
We evaluate the squared norms $\| \ket{r_{d'}}\|^2$ and $\| M D_m M^{-1}\ket{r_{d'}}\|^2$.
Let $\wh{P}_0$ denote a projection defined by $\wh{P}_0 = W_{HC,0}W_{HC,0}^\dagger$.
Based on the definition of $\ket{r_{d'}}$ by Eq. (\ref{eq:W_MDM_r}), we obtain
\begin{equation}\label{eq:MDM_r_d_norm}
\begin{aligned}
     \norm{\wh{M}(\wh{D}_m)^{d'} \wh{M}^{-1}\ket{\hat{r}}}^2
     &= \norm{\wh{M}\wh{P}_0 (\wh{D}_m)^{d'} \wh{M}^{-1}\ket{\hat{r}}}^2  + \norm{(I -\wh{P}_0)\wh{M}(\wh{D}_m)^{d'} \wh{M}^{-1} \ket{\hat{r}}}^2 \\
     &= \norm{\ket{r_{d'}}}^2 +\norm{(I-\wh{P}_0)\wh{M}(\wh{D}_m)^{d'} \wh{M}^{-1} \ket{\hat{r}}}^2,
\end{aligned}
\end{equation}
where we use the commutation relation $[\wh{P}_0,\wh{M}]=0$.
On the other hand, we also have
\begin{equation}
\begin{aligned}
    \wh{M} (\wh{D}_m)^{d'+1} \wh{M}^{-1} \ket{\hat{r}} 
    &= \wh{M} \wh{D}_m \left\{ W_{HC,0} M^{-1}\ket{r_{d'}} + (I-\wh{P}_0) (\wh{D}_m)^{d'}\wh{M}^{-1} \ket{\hat{r}}\right\} \\
    &= C_\mr{shift} \left\{ W_{HC,0} M D_m M^{-1}\ket{r_{d'}}+ (I-\wh{P}_0) \wh{M}(\wh{D}_m)^{d'} \wh{M}^{-1}\ket{\hat{r}} \right\},
\end{aligned}
\end{equation}
where we use the commutation relation $[\wh{M},C_\mr{shift}]=0$.
Since the operator $ C_\mr{shift}$ is unitary and the two vectors in the above bracket are orthogonal, we obtain
\begin{equation}\label{eq:MDM_r_d+1_norm}
    \norm{\wh{M} (\wh{D}_m)^{d'+1} \wh{M}^{-1}\ket{\hat{r}}}^2 = \norm{M D_m M^{-1}\ket{r_{d'}}}^2 + \norm{(I -\wh{P}_0)\wh{M}(\wh{D}_m)^{d'} \wh{M}^{-1}\ket{\hat{r}}}^2.
\end{equation}
We obtain the difference,
\begin{equation}
    \norm{\ket{r_{d'}}}^2 - \norm{M D_m M^{-1}\ket{r_{d'}}}^2 =  \norm{\wh{M}(\wh{D}_m)^{d'} \wh{M}^{-1} \ket{\hat{r}}}^2 - \norm{\wh{M} (\wh{D}_m)^{d'+1} \wh{M}^{-1}\ket{\hat{r}}}^2,
\end{equation}
by subtracting Eq. (\ref{eq:MDM_r_d+1_norm}) from Eq. (\ref{eq:MDM_r_d_norm}).
Finally, this leads to the inequality,
\begin{equation}
\begin{split}
    \norm{\wh{\Pi}_H(\ii\wh{O}_H - \wh{M} (\wh{D}_m)^{d_H} \wh{M}^{-1})\ket{\hat{r}}}^2 &\leq \beta_H \sum_{d'=0}^{d_H-1} \left( \norm{\wh{M}(\wh{D}_m)^{d'} \wh{M}^{-1} \ket{\hat{r}}}^2 - \norm{\wh{M} (\wh{D}_m)^{d'+1} \wh{M}^{-1}\ket{\hat{r}}}^2 \right) \\
    &= \beta_H \left( \norm{\ket{\hat{r}}}^2 - \norm{\wh{M} (\wh{D}_m)^{d_H} \wh{M}^{-1}\ket{\hat{r}}}^2 \right),
\end{split}
\end{equation}
which completes the proof of the first relation in Eq. (\ref{eq:loss_inequality_hat}).
The second inequality in Eq. (\ref{eq:loss_inequality_hat}) follows from the same calculation. 
\end{proof}

\section{Query complexity rewriting} \label{appex:query-rewriting}

In Section~\ref{subsec:query_complexity_block_encoding}, we use the following lemma to derive the query bounds in Eq.~\eqref{eq:queries_block_encoding_evolution} from Eq.~\eqref{eq:query-complexity-naive} and the analogous bound for~$Q_C$.

\begin{lemma}

For any $y > 0$ and $s \in \{\frac12,1\}$,
\begin{equation}
  \frac12\left(\frac{1}{y^s}+\frac{1}{\log(e+y)}\right)
  \le \frac{1}{\log(1+y^s)}
  \le 2\left(\frac{1}{y^s}+\frac{1}{\log(e+y)}\right).
\end{equation}
is satisfied.
\end{lemma}
\begin{proof}
For the lower bound, observe that \(\log(1+y^s)\le y^s\) and
\(1+y^s\le 1+\max\{1,y\}\le e+y\). Thus the middle term is at least
the larger of \(1/y^s\) and \(1/\log(e+y)\), hence at least their average.
For the upper bound, if \(0<y\le1\), then
\(\log(1+y^s)\ge y^s/(1+y^s)\ge y^s/2\).
If \(y\ge1\), then
\begin{equation}
  e+y\le (1+\sqrt y)^2\le (1+y^s)^2,
\end{equation}
so \(\log(1+y^s)\ge \tfrac12\log(e+y)\).
These two cases prove the upper bound.
\end{proof}

\section{Construction of block-encodings in Lemma~\ref{lem:ut-component-block-encodings}}
\label{appex:ut-block-encodings}
In this section, we show how to implement the block-encodings listed in Lemma~\ref{lem:ut-component-block-encodings}, which are composed into $Y_qG^j(I-G)X_q$ and $Y_qG^j\widetilde{X}_q$ necessary for our algorithm in Sec.~\ref{sec:state_preparation}.
Each block-encoding exploits the block-encoding by transducer
\begin{equation}
\begin{aligned}
    (\bra{0}_\text{clock} \otimes J_S^\dagger \oplus \ket{0}_\text{priv})V_q[\wh{S}_m](\ket{0}_\text{clock} \otimes J_S \oplus I_\text{priv}) = \begin{pmatrix}
        J_S^\dagger \widetilde{V}_q J_S & Y_q \\  (I - \wh{D}_m^q) X_q & \widehat{D}_m^q
    \end{pmatrix}, \quad X_q = \frac{1}{\sqrt{q}}\wh{\Gamma}_m J_S, \quad \|Y_q\| \le 1
\end{aligned}
\end{equation}
Defining
\begin{equation}
    G = \frac{1}{q} \sum_{j=0}^{q-1} \wh{D}_m^j,
\end{equation}
we claim the following lemma.

\begin{lemma}[Restatement of Lemma~\ref{lem:ut-component-block-encodings}] 
    With the block-encoding in Eq.~\eqref{eq:ut-block-from-transducer-implemntation} and $\mcl{O}(q/d_H)$ queries to oracle $U_H$ and $\mcl{O}(q/d_C)$ queries to $U_C$, one can construct block-encodings of the following operators:
    \begin{equation}
    \begin{aligned}
        &Y_q, \quad (I-G)X_q, 
        \quad 16G.
    \end{aligned}
    \end{equation}
    Furthermore, with the help of the block-encoding $V_q[\wh{S}_m]$, $\mcl{O}(Q_H)$ queries to $U_H$ and $\mcl{O}(Q_C)$ queries to $U_C$,
    we can construct a block-encoding of an operator $\widetilde{X}_q$ that satisfies
    \begin{equation}
        \|X_q - \widetilde{X}_q\| \le \frac{\varepsilon}{8},
    \end{equation}
    where $Q_H$ and $Q_C$ denote the query bounds in Theorem~\ref{theorem:main_block_encoding} at precision $\varepsilon/8$. Note that the normalization factors of these block-encodings are all $1$.
\end{lemma}

\begin{proof}
Regarding $Y_q$, it can be obtained as the upper-right block of the transducer implementation. 
Its query costs are thus equal to those of $V_q[\wh{S}_m]$, which are $\mcl{O}(q/d_H)$ for $U_H$ and $\mcl{O}(q/d_C)$ for $U_C$.

Regarding $(I-G)X_q$, observe that
\begin{equation}
 (I-G)X_q=\frac{1}{q}\sum_{j=1}^{q-1}\sqrt{\frac{j}{q}}\, (I-\widehat{D}_m^j) X_j.
\end{equation}
This is an LCU of the lower-left blocks in Eq.~\eqref{eq:ut-block-from-transducer-implemntation}. The coefficients sum to less than one, so adding a zero block gives a normalization factor of one. We select $q$ coherently and use at most $N$ calls to $\widehat{S}_m$, controlling the calls on the chosen length. Since the transducer implementations $V_j[\wh{S}_m]$ required for $\wh{D}_m^j$ for $j=1,\dots,q$ share the oracles, the query costs for LCU are $\mcl{O}(q/d_H)$ for $U_H$ and $\mcl{O}(q/d_C)$ for $U_C$.

\textit{Proof of block-encoding of the operator $16G$.}
Regarding $16G$, we implement a block-encoding of $16G$ by LCU of $32\wh{\Pi}_H G$ and $32\wh{\Pi}_CG$.
We consider the case of $\wh{\Pi}_H G$. Observe that
\begin{equation} \label{eq:16G-first-decomp}
\begin{aligned} 
    32\wh{\Pi}_H G
    &= \frac{32}{q} \sum_{j=0}^{q-1} \wh{\Pi}_H \wh{D}_m^j
    = \frac{32}{q} \sum_{j=0}^{q/d_H-1} \sum_{k=0}^{d_H-1} \wh{\Pi}_H \wh{D}_m^{jd_H + k} 
    = \frac{32d_H}{q} \sum_{j=0}^{q/d_H-1} \wh{\Pi}_H \wh{D}_m^{jd_H} \times \frac{1}{d_H} \sum_{k=0}^{d_H-1} \wh{D}_m^k .
\end{aligned}
\end{equation}
A block-encoding of the second term can be prepared by LCU of $\{\wh{D}_m^k\}_{k=0}^{d_H-1}$. For the first term, we arrange it so that it can be embedded into a unitary: inserting $(I + \ii O)(I - \ii O)/2 = I$ gives
\begin{equation} \label{eq:16G-second-decomp}
\begin{aligned}
    \sum_{j=0}^{q/d_H-1} \wh{D}_m^{jd_H}
    &= \frac{(I+\ii \wh{O}_H)}{2} \sum_{j=0}^{q/d_H-1} (I - \ii \wh{O}_H)\wh{D}_m^{jd_H} \\
    &= \frac{(I+\ii \wh{O}_H)}{2}\big(
        I - \ii \wh{O}_H + \wh{D}_m^{d_H} 
        - \ii \wh{O}_H \wh{D}_m^{d_H} + \wh{D}_m^{2d_H} 
        \cdots - \ii \wh{O}_H \wh{D}_m^{(q/d_H-2)d_H} + \wh{D}_m^{(q/d_H-1)d_H} 
        - \ii \wh{O}_H \wh{D}_m^{(q/d_H-1)d_H}\big) \\
    &= \frac{(I+\ii \wh{O}_H)}{2}\bigg(I - \ii \wh{O}_H \wh{D}_m^{(q/d_H-1)d_H} 
    - \sum_{j=0}^{q/d_H-2} (\ii \wh{O}_H - \wh{D}_m^{d_H})\wh{D}_m^{jd_H}\bigg).
\end{aligned}
\end{equation}
Since a block-encoding of $(I + \ii \wh{O}_H)/2$ can be prepared by LCU of block-encodings of $I$ and $\wh{O}_H$, the only term whose block-encoding has not yet been constructed in the above equation is $\wh{\Pi}_H (\ii \wh{O}_H - \wh{D}_m^{d_H})$.
We construct it by embedding $\ii \wh{O}_H - \wh{D}_m$; the existence of such a unitary is ensured by the inequality in Lemma~\ref{lem:loss-inequality-step2}. For any $\ket{r}\in\mcl{H}^m_{\text{priv}}$, the inequality can be rewritten as
\begin{equation}
    \beta_H^{-1}\|(I_m \otimes \Pi_H) (I_m \otimes \ii O - MD_mM^{-1})\ket{r}\|^2 + \|MD_mM^{-1}\ket{r}\|^2 \le \|\ket{r}\|^2, 
\end{equation}
where $\beta_H, \beta_C$ are defined in Eq.~\eqref{eq:beta_coefficients}. This inequality means that the following operator
\begin{equation}
    \begin{pmatrix}
        MD_mM^{-1} \\
        \beta_H^{-1/2} (I_m \otimes \Pi_H) (I_m \otimes \ii O - MD_mM^{-1}) 
    \end{pmatrix},
\end{equation}
is a contractive operator. Thus, this operator can be embedded into a unitary operator by unitary dilation. From the definition of the $m$-step Cayley transducer $S_m$~\eqref{def:m-step-transducer} and the relation $[M, I_m\otimes O]=0$, it holds that
\begin{equation}
    MD_mM^{-1} = M(R_{m-1} R_{m-2} \cdots R_0)|_{\mcl{H}_\text{priv}^m} M^{-1} (I_m \otimes O).
\end{equation}
Therefore, we can separate the oracle $I_m \otimes \ii O$ from the contractive operator as follows.
\begin{equation}
\label{eq:16G-oracle-separate}
    \begin{pmatrix}
        MD_mM^{-1} \\
        \beta_H^{-1/2} (I_m \otimes \Pi_H) (I_m \otimes \ii O - MD_mM^{-1}) 
    \end{pmatrix} = \begin{pmatrix}
        -\ii M (R_{m-1} R_{m-2} \cdots R_0)|_{\mcl{H}_\text{priv}^m} M^{-1} \\
        \beta_H^{-1/2} (I_m \otimes \Pi_H) (I_{\text{priv}} + \ii M (R_{m-1} R_{m-2} \cdots R_0)|_{\mcl{H}_\text{priv}^m} M^{-1})
    \end{pmatrix} (I_m \otimes \ii O).
\end{equation}
With this decomposition, the left factor can be implemented as an explicit circuit because the operators $R_j$ and $M$ are known. This contractive operator can be extended to that of $\wh{D}_m$. 
The following operator
\begin{equation}
\begin{pmatrix}
    W_{HC,0} M D_m M^{-1}W_{HC,0}^\dagger + I-W_{HC,0}W_{HC,0}^\dagger \\
    W_{H,0} \beta_H^{-1/2}\Pi_H (I_m \otimes \ii O - MD_mM^{-1}) W_{HC,0}^\dagger
\end{pmatrix},
\end{equation}
is also contractive, where we denote $W_{H,j} = \ket{j}_{d_H} \otimes I_m \otimes I_H, W_{C,j} = \ket{j}_{d_C} \otimes I_m \otimes I_H$ and $W_{HC,0} = W_{H,0} \oplus W_{C,0}$. Therefore, we can construct the following contractive operator.
\begin{equation}
\begin{aligned}
    &\begin{pmatrix}
        C_\text{shift} & 0 \\ 0 & I
    \end{pmatrix} \begin{pmatrix}
    W_{HC,0} M D_m M^{-1}W_{HC,0}^\dagger + I-W_{HC,0}W_{HC,0}^\dagger \\
    W_{H,0} \beta_H^{-1/2} (I_m \otimes \Pi_H) (I_m \otimes \ii O - MD_mM^{-1}) W_{HC,0}^\dagger
\end{pmatrix} \\
    &= \begin{pmatrix}
        \wh{M} \wh{D}_m \wh{M}^{-1} \\  W_{H,0} \beta_H^{-1/2} (I_m \otimes \Pi_H) (I_m \otimes \ii O - MD_mM^{-1}) W_{HC,0}^\dagger
    \end{pmatrix},
\end{aligned}
\end{equation}
by Eq.~\eqref{eq:MDM_r_action}.
Similarly, performing another unitary dilation of the following contractive operator
\begin{equation}
    \begin{pmatrix}
        \wh{M}\wh{D}_m \wh{M}^{-1} & 0 \\
        W_{H,1} \beta_H^{-1/2} (I_m \otimes \Pi_H) (I_m \otimes \ii O - MD_mM^{-1}) W_{HC,0}^\dagger & I -  W_{H,1} W_{H,1}^\dagger
    \end{pmatrix},
\end{equation}
gives
\begin{equation}
\begin{aligned}
    &\begin{pmatrix}
        \wh{M}\wh{D}_m \wh{M}^{-1} & 0 \\
        W_{H,1} \beta_H^{-1/2} (I_m \otimes \Pi_H) (I_m \otimes \ii O - MD_mM^{-1}) W_{HC,0}^\dagger & I - W_{H,1} W_{H,1}^\dagger
    \end{pmatrix} \\ &\qquad\times \begin{pmatrix}
        \wh{M}\wh{D}_m \wh{M}^{-1} \\  W_{H,0} (\beta_H^{-1/2} (I_m \otimes \Pi_H) (I_m \otimes \ii O - MD_mM^{-1})) W_{H,0}^\dagger
    \end{pmatrix} \\
    &= \begin{pmatrix}
        \wh{M} \wh{D}_m^2 \wh{M}^{-1} \\
        W_{H,1} \beta_H^{-1/2}\Pi_H (I_m \otimes \ii O - MD_mM^{-1}) W_{H,0} \wh{M} \wh{D}_m \wh{M}^{-1} + W_{H,0} (\beta_H^{-1/2}\Pi_H (I_m \otimes \ii O - MD_mM^{-1})) W_{HC,0}^\dagger
    \end{pmatrix}
\end{aligned}
\end{equation}
At each step, the lower-left block writes the new component into the \(j\)th copy, which is orthogonal to all the previously recorded components. Repeating this procedure for $j=1$ to $j=d_H-1$, the following operator
\begin{equation} \label{eq:16G-one-cycle}
\begin{aligned}
    &\left[\prod_{j=1}^{d_H-1} \begin{pmatrix}
        \wh{M}\wh{D}_m \wh{M}^{-1} & 0 \\
        W_{H,j} \beta_H^{-1/2} (I_m \otimes \Pi_H) (I_m \otimes \ii O - MD_mM^{-1}) W_{HC,0}^\dagger & I - W_{H,j}W_{H,j}^\dagger
    \end{pmatrix}\right] \\
    &\qquad\times
    \begin{pmatrix}
        \wh{M}\wh{D}_m \wh{M}^{-1} \\  W_{H,0} (\beta_H^{-1/2} (I_m \otimes \Pi_H) (I_m \otimes \ii O - MD_mM^{-1})) W_{HC,0}^\dagger
    \end{pmatrix} \\
    &=\begin{pmatrix}
        \wh{M} \wh{D}_m^{d_H} \wh{M}^{-1} \\
        \sum_{j=0}^{d_H-1} W_{H,j} \beta_H^{-1/2} (I_m \otimes \Pi_H) (I_m \otimes \ii O - MD_mM^{-1}) W_{HC,0}^\dagger (\wh{M} \wh{D}_m \wh{M}^{-1})^j 
    \end{pmatrix} \\
    &= \begin{pmatrix}
        \wh{M}(\wh{D}_m)^{d_H} \wh{M}^{-1} \\
        \beta_H^{-1/2} \wh{\Pi}_H(\ii \wh{O}_H - \wh{M}(\wh{D}_m)^{d_H} \wh{M}^{-1})
    \end{pmatrix},
\end{aligned}
\end{equation}
can be constructed by products of unitary dilations of contractive operators. 

To prepare the component of the form $(\ii \wh{O}_H - \wh{D}_m^{d_H})\wh{D}_m^{jd_H}$, we can exploit a similar decomposition as follows.
\begin{equation} \label{eq:16G-multi-cycle}
\begin{aligned}
    &\left[\prod_{j=1}^{q/d_H-2} \begin{pmatrix}
        \wh{M}\wh{D}_m^{d_H} \wh{M}^{-1} & 0 \\
        \ket{j} \otimes \beta_H^{-1/2} \wh{\Pi}_H (\ii \wh{O}_H - \wh{M}(\wh{D}_m)^{d_H}\wh{M}^{-1}) & I - \ketbra{j}{j} \otimes I
    \end{pmatrix}\right] 
    \begin{pmatrix}
        \wh{M}(\wh{D}_m)^{d_H} \wh{M}^{-1} \\
        \ket{0} \otimes \beta_H^{-1/2} \wh{\Pi}_H(\ii \wh{O}_H - \wh{M}(\wh{D}_m)^{d_H} \wh{M}^{-1})
    \end{pmatrix} \\
    &=\begin{pmatrix}
        \wh{M} (\wh{D}_m)^{(q/d_H-1)d_H} \wh{M}^{-1} \\
        \sum_{j=0}^{q/d_H-2}  \ket{j} \otimes \beta_H^{-1/2} \wh{\Pi}_H (\ii \wh{O}_H - \wh{M} \wh{D}_m^{d_H} \wh{M}^{-1})
        \wh{M} \wh{D}_m^{jd_H} \wh{M}^{-1} 
    \end{pmatrix},
\end{aligned}
\end{equation}
where we use an additional register $\ket{j}$. The last equality follows from Eqs.~\eqref{eq:W_MDM_r},~\eqref{eq:Pi-O-r} and~\eqref{eq:Pi-MDM-r}.
Since $[\wh{M}, \wh{\Pi}_H]=0$, we can rewrite it as
\begin{equation}
    \wh{M} \begin{pmatrix}
        (\wh{D}_m)^{(q/d_H-1)d_H} \\
        \beta_H^{-1/2} \sum_{j=0}^{q/d_H-2}  \ket{j} \otimes  \wh{\Pi}_H (\ii \wh{O}_H - \wh{D}_m^{d_H})
        \wh{D}_m^{jd_H} 
    \end{pmatrix} \wh{M}^{-1}.
\end{equation}
We can apply unitary dilations of $\wh{M}/\|\wh{M}\|$ from the right and $\wh{M}^{-1} / \|\wh{M}^{-1}\|$ from the left to obtain
\begin{equation}
    \frac{1}{\|\wh{M}\|\|\wh{M}^{-1}\|} \begin{pmatrix}
        (\wh{D}_m)^{(q/d_H-1)d_H} \\
        \beta_H^{-1/2} \sum_{j=0}^{q/d_H-2}  \ket{j} \otimes  \wh{\Pi}_H (\ii \wh{O}_H - \wh{D}_m^{d_H})
        \wh{D}_m^{jd_H} 
    \end{pmatrix} .
\end{equation} 
Applying to the second block
\begin{equation}
    \bra{0} P = \frac{1}{\sqrt{q/d_H-1}} \sum_{j=0}^{q/d_H-2}\bra{j},
\end{equation}
we obtain
\begin{equation}
    \frac{1}{\|\wh{M}\|\|\wh{M}^{-1}\|\sqrt{\beta_H(q/d_H-1)}} \sum_{j=0}^{q/d_H-2} \wh{\Pi}_H(\ii \wh{O}_H - \wh{D}_m^{d_H})\wh{D}_m^{jd_H}  .  
\end{equation}
The normalization factor is the total sum of the coefficients of the following three operators
\begin{equation}
    \wh{\Pi}_H, \qquad \ii \wh{\Pi}_H \wh{O}_H \wh{D}_m^{(q/d_H-1)d_H}, 
    \qquad \frac{1}{\|\wh{M}\|\|\wh{M}^{-1}\|\sqrt{\beta_H(q/d_H-1)}} \sum_{j=0}^{q/d_H-2} \wh{\Pi}_H (\ii \wh{O}_H - \wh{D}_m^{d_H}) \wh{D}_m^{jd_H},
\end{equation}
to prepare a block-encoding of
\begin{equation}
    \frac{32d_H}{q} \sum_{j=0}^{q/d_H-1} \wh{\Pi}_H \wh{D}_m^{jd_H},
\end{equation}
by LCU is
\begin{equation}
    2 + \|\wh{M}\|\|\wh{M}^{-1}\|\sqrt{\beta_H(q/d_H-1)}.
\end{equation}
Therefore, we set the parameters so that
\begin{equation}
    \frac{32d_H}{q} 
    \le \bigg(2 + \|\wh{M}\|\|\wh{M}^{-1}\|\sqrt{\beta_H(q/d_H-1)}\bigg)^{-1}.
\end{equation}
Recall that $\|\wh{M}\|\|\wh{M}^{-1}\| = \rho^{-m+1}$ with $\rho \in (0,1)$. Taking $\rho = (2m-1)/(2m+1)$ gives 
\begin{equation}
    \|\wh{M}\|\|\wh{M}^{-1}\| = \left(\frac{2m+1}{2m-1}\right)^{m-1} \le e.
\end{equation}
Then substituting the other parameters set as in Eq.~\eqref{eq:ut-parameters-setting} yields 
\begin{equation}
\begin{aligned}
    \frac{32d_H}{q}
    \left(
    2+\|\widehat M\|\|\wh{M}^{-1}\|
    \sqrt{\beta_H(q/d_H-1)}
    \right) &\leq
    \frac{64d_H}{q}
    + 32e \sqrt{\frac{\beta_Hd_H}{q}} \leq
    \frac{64}{2^{15}}
    +\frac{32e}{\sqrt{2^{15}}} <1.
\end{aligned}
\end{equation}
Hence, the normalization factor becomes less than $1$, and suitable padding makes it possible for it to realize a block-encoding of $16G$ by LCU.
Similarly, we can prepare a block-encoding of $32\wh{\Pi}_CG$ and thus $16G$ by LCU of $32\wh{\Pi}_HG$ and $32\wh{\Pi}_CG$.

We next discuss the query costs of the above construction.
Recall that the oracle $I_m\otimes O$ can be factored out of the contractive operator as shown in Eq.~\eqref{eq:16G-oracle-separate}.
We choose a unitary dilation of the remaining
oracle-independent operator on the active private
subspaces, the newly assigned output subspace,
and a fresh auxiliary subspace at each step.
We extend this unitary by the identity on all the
remaining subspaces, including the previously
recorded components.
As in Appendix~\ref{appex:hat_compression}, we absorb the cyclic shifts into the choice of the active private subspaces.
Let $U^{[s]}$ denote the resulting oracle-independent unitary operator at the $s$th step.
By construction, it satisfies
\begin{align}
[U^{[s]},\widehat O_{H,j}] = 0
\quad (j\neq s\bmod d_H), \qquad  
[U^{[s]},\widehat O_{C,k}] = 0
\quad (k\neq s\bmod d_C),
\end{align}
where the oracles are extended by the identity
on the additional subspaces.
Hence, the same rearrangement of the oracle calls
as in Eq.~\eqref{eq:separate-transducer-implementation-appendix} is applicable to the entire sequence
of unitary dilations.
Since the number of steps is at most
$(d_H-1)+(q/d_H-1)d_H=q-1$, the query costs of $U_H$ and $U_C$ are $\mathcal{O}(q/d_H)$ and $\mathcal{O}(q/d_C)$, respectively, including the additional oracle calls in Eq.~\eqref{eq:16G-second-decomp}.


Note that the operator $\wh{M}$ is implemented as a circuit for preparing a block-encoding of $16G$ while it is only used as an analytical tool in Theorem~\ref{theorem:main_block_encoding}.

\textit{Proof of block-encoding of the operator $\widetilde{X}_q$.}
Regarding $\widetilde{X}_q$, we recall that, following the discussion in Lemma~\ref{lem:single-step-catalyst-bound} and Proposition~\ref{prop:bound-catalyst}, the following relation holds with respect to the catalyst map $\Gamma_m$ of the $m$-step transducer $S_m$:
\begin{equation}
    \Gamma_m \ket{u} = \sum_{j=0}^{m-1} \ket{j}_{H'} \otimes \Pi_H (I + \ii O)F \frac{I + V_{\ii J_\tau}}{2} \ket{u^{(j)}} \oplus \sum_{j=0}^{m-1} \ket{j}_{C'} \otimes \Pi_C (I + \ii O)F \frac{I + V_{\ii J\tau}}{2} \ket{u^{(j)}}.
\end{equation}
For the initial state $J_S\ket{u} = \ket{s}_S \oplus 0_E$, we have as in Eq,~\eqref{eq:midpoint-m-step-transducer},
\begin{equation} \label{eq:midpoint-m-step-transducer}
\begin{split}
    \begin{pmatrix}
    \ket{h_H^{(j)}} \\ \ket{h_C^{(j)}}
    \end{pmatrix} &=  \frac{I+V_{\ii J_\tau}}{2}(\ket{s^{(j)}}\oplus\ket{e_j}) 
    = \frac12 \begin{pmatrix}
        \ket{s^{(j)}} + \ket{s^{(j+1)}} \\
        \ket{e_j} + \ket{e_j'}
    \end{pmatrix} 
    = \begin{pmatrix}
        \frac{1}{2} (V_{SS}^{j} + V_{SS}^{j+1}) \ket{s} \\
        \frac{1}{2}V_{ES} V_{SS}^{j} \ket{s}
    \end{pmatrix},
\end{split}
\end{equation}
where we denote the public map $V$ of the single-step transducer $S$ as
\begin{equation}
    V = \begin{pmatrix}
        V_{SS} & V_{SE} \\ V_{ES} & V_{EE}
    \end{pmatrix}.
\end{equation}
Since the induced public map of the LCU-based transducer implementation $V_Q^\text{LCU}[\wh{S}_j]$ of $\wh{S}_j$ approximates $V_{SS}^j/2$ on the public system space as shown in Theorem~\ref{theorem:main_block_encoding}, we can approximate $X_q$, which can be expanded as
\begin{equation}
    X_q = \frac{1}{\sqrt{q}} \wh{\Gamma}_m J_S
    = \frac{1}{\sqrt{q}} \left[\sum_{j=0}^{d_H-1} \ket{j}_{d_H} \otimes \Gamma_{m,H} J_S \oplus \sum_{j=0}^{d_C-1} \ket{j}_{d_C} \otimes \Gamma_{m,C} J_S \right],
\end{equation}
with the block-encoding by transducer implementation. We recall that $\wh{\Gamma}_m$ is given in Lemma~\ref{lem:m-step-tansducer-hat} and the factor $1/2$ appearing in $V_{SS}^j/2$ is due to the LCU for reducing the transducer implementation error.

Let us first prepare the state
\begin{equation}
    \frac{1}{\sqrt{m}} \sum_{j=0}^{m-1} \ket{j} \otimes \ket{s}.
\end{equation}
We prepare a controlled block-encoding of
$V_{SS}^j/2$
for $j=0,\ldots,m$
by applying the LCU-based transducer implementation
in the proof of Theorem~\ref{theorem:main_block_encoding}
to the $j$-step Cayley transducer $\wh{S}_j$
before amplitude amplification.
Here, we fix the step size $\tau=t/m$
independently of $j$.
For $j=0$, we prepare a block-encoding of $I/2$.
In summary, controlled-$J_S^\dagger V_Q^\text{LCU}[\wh{S}_j]J_S$, i.e., controlled-$V_{SS}^j$ with approximation error $\varepsilon/8$ on this state gives
\begin{equation}
    \frac{1}{\sqrt{m}} \sum_{j=0}^{m-1} \ket{j} \otimes \frac{V_{SS}^j}{2} \ket{s},
\end{equation}
with approximation errors upper bounded by $\varepsilon/8$ too. Similarly, we can prepare
\begin{equation} 
    \frac{1}{\sqrt{m}} \sum_{j=0}^{m-1} \ket{j} \otimes \frac{{V}_{SS}^{j+1}}{2} \ket{s},
\end{equation}
with approximation error upper bounded by $\varepsilon/8$.
The LCU of these two operators gives
\begin{equation} \label{eq:Xq-H-state-prep}
    \frac{1}{2\sqrt{m}} \sum_{j=0}^{m-1} \ket{j} \otimes \ket{\tilde{h}_H^{(j)}}, \quad\text{s.t.}\quad 
    \left\|
    \frac1{2\sqrt m}
    \sum_{j=0}^{m-1} \ket{j} \otimes
    \left(
    \ket{h_H^{(j)}} -
    \ket{\tilde h_H^{(j)}}
    \right)
    \right\|
    \leq\frac{\varepsilon}{8}.
\end{equation}
whose approximation error can again be upper bounded by $\varepsilon/8$.
The same choice of the parameters in Theorem~\ref{theorem:main_block_encoding} is sufficient for all $1\leq j\leq m$.
Indeed, the upper bound on the norm of the catalyst map in Eq.~\eqref{eq:Gamma_m_hat_bound} does not increase when $t$ is replaced by $j\tau$.
Furthermore, $\beta_H$ and $\beta_C$ remain unchanged since $\tau$ is fixed, and $\rho^{-(j-1)}\leq\rho^{-(m-1)}$.
We can thus implement these block-encodings coherently by controlling the number of Cayley steps on the register $\ket{j}$, while sharing the oracle calls.

Regarding $\ket{h_C^{(j)}}$, by definition of the transducer $\wh{S}_m$, we have
\begin{equation}
    \wh{V}_m J_S\ket{s} = V_m J_S\ket{s} = \ket{s^{(m)}} \oplus \sum_{j=0}^{m-1} \ket{j} \otimes \ket{e_j'}
    = V_{SS}^m \ket{s} \oplus \sum_{j=0}^{m-1} \ket{j} \otimes V_{ES} V_{SS}^{j} \ket{s}.
\end{equation}
Therefore, by selecting the public environment component of the LCU-based transducer implementation
$V_Q^{\mathrm{LCU}}[\wh{S}_m]$
before amplitude amplification, we can prepare the state 
\begin{equation} \label{eq:Xq-C-state-prep}
    \sum_{j=0}^{m-1} \ket{j} \otimes \ket{\tilde{h}_C^{(j)}}, \quad\text{s.t.}\quad 
    \left\|
    \sum_{j=0}^{m-1} \ket{j} \otimes
    \left(
    \ket{h_C^{(j)}} -
    \ket{\tilde h_C^{(j)}}
    \right)
    \right\|
    \leq \frac{1}{2} \|\widetilde{V}_Q^\text{LCU}[\wh{S}_m] - V_m\|  \leq\frac{\varepsilon}{8}
\end{equation}
in the public environment space with approximation error upper-bounded by $\varepsilon/8$, 
where the factor $1/2$ is due to the LCU used in the implementation of $V_q^\text{LCU}[\wh{S}_m]$.
Rewriting $\Gamma_m J_S\ket{s}$, we have
\begin{equation}
\begin{aligned}
    \Gamma_mJ_S\ket{s} &= \sqrt{\frac{\alpha_H\tau}{2}} \sum_{j=0}^{m-1} \ket{j}_{H'} \otimes (I+\ii O_H) (\ket{+} \otimes P_H) \ket{h_H^{(j)}} \\
    &\qquad + \sum_{j=0}^{m-1} \ket{j}_{C'} \otimes (I + \ii O_C) \left(\sqrt\frac{\tau}{2r_c} \alpha_C (\ket{0}  \otimes P_C)\ket{h_H^{(j)}} + \sqrt{r_c} (\ket{1} \otimes P_C) \ket{h_C^{(j)}} \right).
\end{aligned}
\end{equation}
We want to approximate the state $X_q\ket{s}$ by the following state
\begin{equation}
\begin{aligned}
    \widetilde{X}_q\ket{s} &= 2\sqrt\frac{d_H\alpha_H m\tau}{q} \left(\frac{1}{\sqrt{d_H}} \sum_{a=0}^{d_H-1}  \ket{a}_{d_H}\right) \otimes \left[\left(I_{H'} \otimes \frac{I + \ii O_H}{\sqrt{2}}\right) (\ket{+} \otimes P_H))\right] \left(\frac{1}{2\sqrt{m}} \sum_{j=0}^{m-1} \ket{j}_{H'} \otimes  \ket{\tilde{h}_H^{(j)}}\right) \\
    &\qquad + 2\sqrt\frac{d_C \alpha_C^2 m\tau}{qr_c} \left(\frac{1}{\sqrt{d_C}} \sum_{a=0}^{d_C-1} \ket{a}_{d_C}\right) \otimes \left[\left(I_{C'} \otimes \frac{I + \ii O_C}{\sqrt{2}}\right)(\ket{0} \otimes P_C)\right] \left(\frac{1}{2\sqrt{m}} \sum_{j=0}^{m-1} \ket{j}_{C'} \otimes \ket{\tilde{h}_H^{(j)}}\right) \\
    &\qquad + 2\sqrt\frac{d_Cr_c}{2q} \left( \frac{1}{\sqrt{d_C}} \sum_{a=0}^{d_C-1} \ket{a}_{d_C} \right) \otimes \left[\left(I_{C'} \otimes \frac{I + \ii O_C}{\sqrt{2}}\right)(\ket{1} \otimes P_C) \right] \left(\sum_{j=0}^{m-1} \ket{j}_{C'} \otimes \ket{\tilde{h}_C^{(j)}}\right). 
\end{aligned}
\end{equation}
Since $\|I+\ii O_{H,C}\|^2 = 2$, all terms are decomposed into sequences of initial state preparations, unitaries, and state preparation with the transducer implementation $V_q[\wh{S}_m]$ as in Eq~\eqref{eq:Xq-H-state-prep} or~\eqref{eq:Xq-C-state-prep}. For large enough $q$, it holds that
\begin{equation}
    2\left( \sqrt\frac{d_H\alpha_H t}{q} + \sqrt\frac{d_C\alpha_C^2 t}{qr_c} + \sqrt\frac{d_Cr_c}{2q} \right) \le 1.
\end{equation}
This means that we can make the normalization factor of a block encoding of $\widetilde{X}_q$ equal to $1$ by adding a suitable block when applying the LCU. 

We bound the total approximation error of the transducer implementation $V_q[\wh{S}_m]$ with error within $\varepsilon$. 
Since the terms in the sum over $\ket{j}_{H'}, \ket{j}_{C'}$ are all orthogonal and have an approximation error upper bounded by $\varepsilon$, the total approximation error is upper bounded by the triangle inequality,
\begin{equation}
\begin{aligned}
    \|(X_q - \widetilde{X}_q)\ket{s}\|
    &\le 2\sqrt\frac{d_H\alpha_H m\tau}{q}   \left\|\frac{1}{2\sqrt{m}} \sum_{j=1}^m \ket{j}_{H'} \otimes (\ket{h_H^{(j)}} - \ket{\tilde{h}_H^{(j)}})\right\| \\
    &\qquad + 2\sqrt\frac{d_C \alpha_C^2 m\tau}{qr_c} 
    \left\|\frac{1}{2\sqrt{m}} \sum_{j=1}^m \ket{j}_{C'} \otimes (\ket{h_H^{(j)}} - \ket{\tilde{h}_H^{(j)}})\right\| 
    + 2\sqrt\frac{d_Cr_c}{2q}  \left\|\sum_{j=1}^m \ket{j}_{C'} \otimes (\ket{h^{(j)}_C} - \ket{\tilde{h}_C^{(j)}}\right\| \\
    &\le \frac{\varepsilon}{8}.
\end{aligned}
\end{equation}
Note that we can bound $\sum_{j=1}^m \ket{j}_{C'} \ket{\tilde{h}_C^{(j)}}$ as a whole because the transducer prepares a block-encoding of this sum itself. In our algorithm in Sec.~\ref{sec:state_preparation}, we choose the error as $\varepsilon/8$ with the total algorithm accuracy $\varepsilon$.

The preparations of both Eqs.~\eqref{eq:Xq-H-state-prep}
and~\eqref{eq:Xq-C-state-prep} require
$\mathcal{O}(Q_H)$ queries to $U_H$ and
$\mathcal{O}(Q_C)$ queries to $U_C$,
where $Q_H$ and $Q_C$ are given by
Theorem~\ref{theorem:main_block_encoding}
with accuracy $\varepsilon/8$.
Since we combine a constant number of these block-encodings by LCU and the additional oracle operations require only a constant number of queries, the total query complexities for constructing a block-encoding of $\widetilde X_q$ are
$\mathcal{O}(Q_H)$ and $\mathcal{O}(Q_C)$,
respectively.

\end{proof}

\end{document}